\documentclass[11pt,a4paper]{article}

\usepackage[margin=2cm]{geometry}
\usepackage{fontspec}
\usepackage{unicode-math}
\newfontfamily\fallbackfont{STIXTwoMath-Regular.otf}
\usepackage{xcolor}
\usepackage{newunicodechar}
\newunicodechar{₀}{\textsubscript{0}}
\newunicodechar{₁}{\textsubscript{1}}
\newunicodechar{₂}{\textsubscript{2}}
\newunicodechar{₃}{\textsubscript{3}}
\newunicodechar{₄}{\textsubscript{4}}
\newunicodechar{₅}{\textsubscript{5}}
\newunicodechar{₆}{\textsubscript{6}}
\newunicodechar{₇}{\textsubscript{7}}
\newunicodechar{₈}{\textsubscript{8}}
\newunicodechar{₉}{\textsubscript{9}}
\newunicodechar{⁰}{\textsuperscript{0}}
\newunicodechar{⁴}{\textsuperscript{4}}
\newunicodechar{⁵}{\textsuperscript{5}}
\newunicodechar{⁶}{\textsuperscript{6}}
\newunicodechar{⁷}{\textsuperscript{7}}
\newunicodechar{⁸}{\textsuperscript{8}}
\newunicodechar{⁹}{\textsuperscript{9}}
\newunicodechar{⁻}{\textsuperscript{\textminus}}
\newunicodechar{→}{\ensuremath{\rightarrow}}
\newunicodechar{∞}{\ensuremath{\infty}}
\newunicodechar{⟨}{\ensuremath{\langle}}
\newunicodechar{⟩}{\ensuremath{\rangle}}
\newunicodechar{√}{\ensuremath{\surd}}
\newunicodechar{∝}{\ensuremath{\propto}}
\newunicodechar{≤}{\ensuremath{\leq}}
\newunicodechar{≥}{\ensuremath{\geq}}
\newunicodechar{≲}{\ensuremath{\lesssim}}
\newunicodechar{≳}{\ensuremath{\gtrsim}}
\usepackage{graphicx}
\usepackage{longtable,booktabs,array,calc,needspace,placeins}
\usepackage{float}
\usepackage{etoolbox}
\usepackage[breakable,skins]{tcolorbox}
\usepackage[switch]{lineno}
\usepackage{titlesec}
\usepackage[hyphens]{url}
\usepackage{hyperref}
\hypersetup{colorlinks=false,pdfborder={0 0 1},citebordercolor={0 0.6 0},linkbordercolor={0 0.6 0},urlbordercolor={0 0.6 0},pdftitle={Configurational spread and machine-learning potential error in a defective calcium silicate hydrate}}
\titleformat{\section}{\large\bfseries}{}{0pt}{}
\titleformat{\subsection}{\normalsize\bfseries}{}{0pt}{}
\titleformat{\subsubsection}{\normalsize\itshape}{}{0pt}{}
\titlespacing*{\section}{0pt}{1.2em}{0.4em}
\titlespacing*{\subsection}{0pt}{0.9em}{0.3em}
\providecommand{\tightlist}{\setlength{\itemsep}{0pt}\setlength{\parskip}{0pt}}
\providecommand{\real}[1]{#1}

\AtBeginEnvironment{longtable}{\footnotesize\setlength{\tabcolsep}{3pt}}
\definecolor{mkcol}{RGB}{200,60,0}

\newcommand{\cl}[2]{\hyperlink{ref:#1}{\textcolor{blue}{#2}}}
\newtcolorbox{figph}{breakable,colback=black!3,colframe=black!45,boxrule=0.4pt,arc=1pt,left=4pt,right=4pt,top=3pt,bottom=3pt,fontupper=\itshape\small}
\newtcolorbox{draftnote}{colback=orange!6,colframe=orange!70!black,boxrule=0.6pt,arc=1pt,left=5pt,right=5pt,top=4pt,bottom=4pt,fontupper=\small}
\begin{document}

\begin{center}
{\Large\bfseries Configurational spread and machine-learning potential error in a defective calcium silicate hydrate\par}
\vspace{0.6em}
{\normalsize Seung Cho\textsuperscript{a}, David ChangMo Yang\textsuperscript{b}, Hyun Gyu Park\textsuperscript{b}, Seyoon Yoon\textsuperscript{c}, Chang Woo Myung\textsuperscript{b,d,e,*}, Jae Eun Oh\textsuperscript{a,*}\par}
\vspace{0.3em}
{\small \textsuperscript{a}Department of Civil, Urban, Earth, and Environmental Engineering, Ulsan National Institute of Science and Technology (UNIST), Ulsan 44919, Republic of Korea\\
\textsuperscript{b}Department of Energy Science, Sungkyunkwan University, Seobu-ro 2066, Suwon 16419, Republic of Korea\\
\textsuperscript{c}Department of Civil Engineering, Kyonggi University, Suwon 16227, Republic of Korea\\
\textsuperscript{d}Department of Energy, Sungkyunkwan University, Seobu-ro 2066, Suwon 16419, Republic of Korea\\
\textsuperscript{e}SKKU National Lab for Intelligent Energy Solution Technology (SIEST), Sungkyunkwan University, Seobu-ro 2066, Suwon 16419, Republic of Korea\\
\textsuperscript{*}Corresponding authors\par}
\end{center}
\vspace{0.4em}

\section{Abstract}
The error of machine-learning interatomic potentials (MLIPs) is rarely compared with the uncertainty from choosing the structure of a disordered material. Every bridging-vacancy configuration of tobermorite 9~Å, a calcium silicate hydrate, is computed with density functional theory (PBE-D3) at two fixed formulas, with hydrogens searched. Hydrogen orientation alone changes the bulk modulus $K$ of one configuration by 7.2~GPa. The spread of $K$ across configurations, 1.8 and 3.3~GPa, is comparable to the error of four MLIPs on the same structures (bias-removed root-mean-square error 0.7--4.2~GPa). The spread about halves in a 236-atom cell for three potentials and shrinks two- to eightfold if vacancies froze at 453~K. Fine-tuning on this system lowers the force error of all four MLIPs, but two lose 35--54~\% of $K$ and the shear modulus $G$ at small stress errors. Benchmarks should use identical enumerated structures, state the ensemble and test the elastic response after fine-tuning.

\section{\texorpdfstring{1. Introduction}{1. Introduction}}\label{introduction}

Machine-learning interatomic potentials (MLIPs) are models fitted to quantum-mechanical energies and forces. They reproduce
density functional theory (DFT) for many systems at a small fraction of its cost. Universal potentials trained on large DFT
databases are applied to materials outside their training data [\cl{batatia2025}{1}--\cl{willow2026}{3}].
The error of these potentials is usually measured against DFT on given structures. Tests of this kind have reported systematic
deviations such as a softening of the potential energy surface [\cl{deng2025}{4}]. The chemical formula, however, does not fix
the structure of many materials of practical interest. Vacancies, substitutions and hydrogens can be arranged in many ways at one
composition. A predicted property then depends on which arrangements are computed and how they are weighted, as in
site-occupancy-disorder calculations [\cl{graucrespo2007}{5}]. For such a material the error of a potential has to be judged
against this configurational uncertainty, yet the two are rarely measured on the same structures and on the same scale. Calcium
silicate hydrate is a clear case of practical importance.

Calcium silicate hydrate (C-S-H) is the main binding phase of hardened Portland cement [\cl{taylor1986}{6}--\cl{grangeon2013}{8}], and it has no single crystal structure [\cl{taylor1986}{6},\cl{kunhimohamed2018}{9}]. Its atomistic models
are therefore built from tobermorite, a layered calcium silicate hydrate mineral. Bridging silicate tetrahedra are removed, and the
interlayer water and calcium are adjusted [\cl{taylor1986}{6},\cl{kunhimohamed2018}{9}--\cl{geng2017}{11}]. Many studies build one
or a few such structures per composition and report the properties of those structures [\cl{pellenq2009}{12}--\cl{li2026}{15}].

A chemical formula does not fix such a model, because a given number of bridging vacancies can be placed in many ways. Here a
\emph{configuration} is one symmetry-distinct placement of the vacancies at a fixed formula. Structure generators produce many
configurations [\cl{kunhimohamed2018}{9},\cl{casar2024}{16},\cl{li2025}{17}], and the structures enter the training sets of
MLIPs [\cl{li2026}{15},\cl{chen2026}{18}]. How the configurations are weighted has mostly been assumed. Abdolhosseini Qomi et al. [\cl{qomi2014}{19}] concluded from an almost
constant harmonic free energy at a given Ca/Si that their structures are equally probable at equilibrium. Chiang and Chang [\cl{chiang2021}{20}]
treated models with the same Ca/Si and structural parameter as equivalent, the CASH-MLP curation does the same for structures that
share composition attributes [\cl{chen2026}{18}], and Tao et al. [\cl{tao2025}{21}] took structures of one composition to be thermodynamically
equivalent for practical purposes. A recent review names the many configurations frozen in metastable states as a limitation
beyond the accuracy of the potential itself [\cl{duqueredondo2026}{22}].

That properties differ among structures at the same Ca/Si is known [\cl{qomi2014}{19},\cl{kovacevic2015}{23}].
Wang et al. [\cl{wang2025}{24}] compared ten random defect distributions at Ca/Si 1.7 with a classical force field and concluded that the effect
on the elastic moduli is minimal. Their ten structures contained 148 to 160 water molecules, so the chemical formula was not fixed, and the differences were not compared with the error of the force field on the same structures. Cui et al. [\cl{cui2026}{25}] reported the mean and standard deviation of the moduli over nine equally weighted configurations per target composition, again with a classical force field and without a comparison with its error. Maul et al. [\cl{maul2026}{14}] computed elastic tensors of small defective C-S-H models with
DFT, one structure per composition, with explicitly placed hydrogens. Pegado et al. [\cl{pegado2014}{26}] computed DFT
energies of arrangements of two aluminium substitutions, or of one aluminium substitution and one vacancy, in a tobermorite layer.
With aluminium on bridging sites, arrangements of one composition differed by up to 10.0~kcal/mol (0.43~eV, or 17 $k_\mathrm{B}T$ at 300~K,
where $k_\mathrm{B}T$ is the thermal energy), and arrangements with aluminium on pairing sites lay up to 55~kcal/mol higher.
Potential accuracy has been benchmarked separately, on fixed structures. MLIPs were trained and compared on defect-free tobermorite 9, 11 and 14~Å [\cl{zhu2024}{27},\cl{zhu2025}{28}], the latter including elastic constants, and classical force fields were compared on one C-S-H model, where the treatment of the interlayer species changed the elastic constants [\cl{honorio2025}{29}]. To the authors\textquotesingle{} knowledge, two comparisons have not been made. The first sets the \emph{spread}, the
weighted standard deviation of a property over the configurations of one formula, against the \emph{potential error}, the value from a
potential minus the DFT value on the same structure. The second compares the energies and moduli of different hydrogen
arrangements within one configuration.

Two considerations shape what the comparison should show. First, the degrees of freedom relax on different time scales. A
vacancy moves only if Si--O bonds break, so the vacancy positions are fixed when the chains polymerise and behave as \emph{quenched}
disorder. The hydrogens change position by O--H rotation or proton hops and can be \emph{annealed}, that is, equilibrated at room
temperature. A quenched distribution, however, need not be uniform. Multiplicity weights, as for random removal, correspond to a vacancy distribution that last
equilibrated at an infinite \emph{freezing temperature} $T_\mathrm{f}$, the high-temperature limit of the Boltzmann weights used for enumerated
site configurations [\cl{graucrespo2007}{5}]. Second, charge balance fixes the number of hydrogens but not where they sit. The
compensating protons can occupy different exposed oxygens and the lattice silanols can turn, so the energy and moduli of a
configuration should depend on the hydrogen arrangement. The spread is therefore expected to depend on
the hydrogen treatment and on $T_\mathrm{f}$, and, because a periodic cell repeats its vacancy pattern, on the cell size.

This study tests these expectations on a system small enough to enumerate, namely bridging-vacancy placements in one ordered Ca
framework of tobermorite 9~Å ([\cl{merlino2000}{30}]; Crystallography Open Database entry 9005447). The mineral contains no
molecular water, so at a fixed formula its configurations differ only in the positions of the vacancies and the hydrogens. It
differs from C-S-H in cement paste in its smaller basal spacing and lower Ca/Si [\cl{allen2007}{7},\cl{grangeon2013}{8}]. In a
2 × 1 × 1 supercell, all 8 configurations with two bridging vacancies (118 atoms) and all 14 with three (115 atoms) were
enumerated with symmetry reduction. The hydrogens of each configuration were searched with MLIP screens and relaxed with DFT using
the PBE functional with the D3 dispersion correction (PBE-D3). PBE-D3 elastic tensors serve as the reference for three universal
MLIPs, ORB v3 [\cl{rhodes2025}{2}], MACE-MP-0 [\cl{batatia2025}{1}] and the Bayesian BAM [\cl{willow2026}{3}], and for the C-S-H-specific CSH-MLP, each relaxed from
the final DFT structure. The potential error is split into a \emph{bias}, the mean signed error, and a \emph{bias-removed
root-mean-square (RMS) error}, the part that changes the differences between configurations. The spread is reported as a function
of $T_\mathrm{f}$, and a 236-atom cell is tested with the potentials. The four potentials are also fine-tuned on frames of this system and tested on structures absent from training. Fig. 1 places on one GPa scale how far each modelling choice moves the bulk modulus $K$ in this system, from composition and hydrogen placement to weighting, cell size, potential and DFT settings, and Fig. 2 summarises the workflow. The numbers are specific to this mineral and these cells, but the procedure is not. It applies to
any material whose structure is not fixed by its formula, namely enumerating at a fixed formula, searching the hydrogens, stating
the weighting and the cell, and testing potentials on the same structures with the bias, the configuration-dependent error and their
geometric and stress-response parts separated. The enumerated structures, tensors and potential outputs are released as a benchmark.

\begin{figure}[H]\centering
\includegraphics[width=1.0\textwidth]{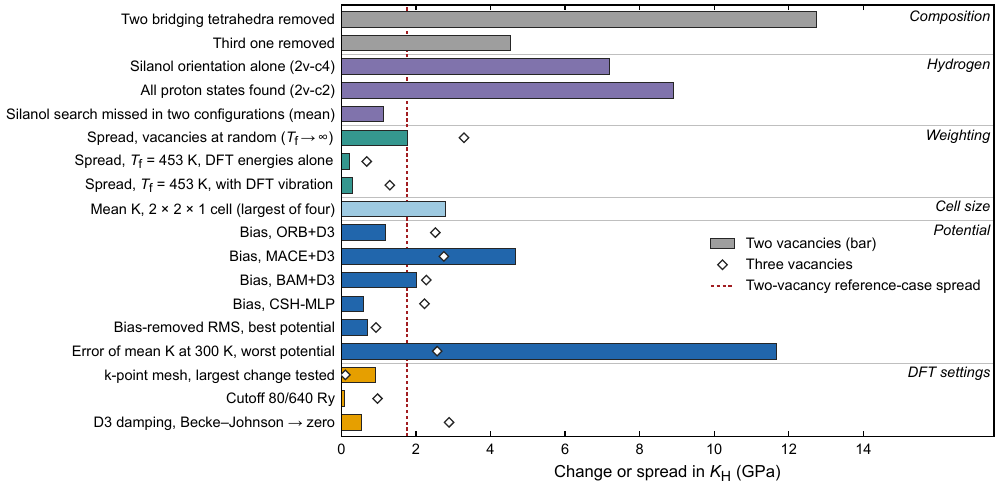}
\par\vspace{0.4em}{\small\raggedright\textbf{Fig. 1.} How far each modelling choice moves the bulk modulus $K$, on one GPa scale. Each row is a change or a spread of $K$ reported in the text, grouped by its source (composition, hydrogen, weighting, cell size, potential and DFT settings). Bars, two vacancies (in the composition rows, the change on removing two bridging tetrahedra and then a third); diamonds, three vacancies. Dashed line, two-vacancy reference-case spread (1.76~GPa).\par}
\end{figure}
\begin{figure}[H]\centering
\includegraphics[width=0.997\textwidth]{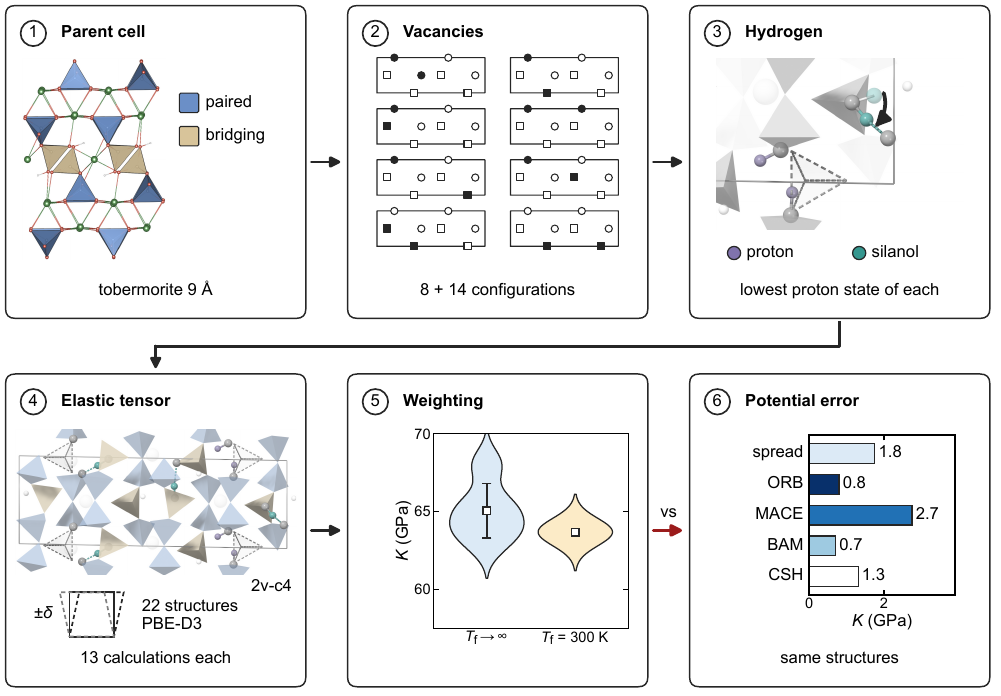}
\par\vspace{0.4em}{\small\raggedright\textbf{Fig. 2.} Workflow of the study. (1) Parent cell of tobermorite 9~Å, with paired (blue) and bridging (sand) tetrahedra. (2) Vacancy configurations of the 2 × 1 × 1 cell; filled symbols mark the removed sites. (3) Hydrogen search, with exposed protons (violet) and lattice silanols (teal). (4) Elastic tensors of the configuration ground states from PBE-D3 finite strains; the render shows 2v-c4. (5) Weighting of $K$ at $T_\mathrm{f} \to \infty$ and $T_\mathrm{f} = 300$~K. (6) Spread of $K$ against the bias-removed RMS error of each potential (GPa).\par}
\end{figure}
\section{\texorpdfstring{2. Results}{2. Results}}\label{results}

\subsection{\texorpdfstring{2.1 Configuration energies at the lowest proton state found}{2.1 Configuration energies at the lowest proton state found}}\label{configuration-energies-at-the-lowest-proton-state-found}

Fig. 3 shows the parent structure, the eight bridging sites of the 2 × 1 × 1 cell and the chain segments that vacancies leave, and Fig. 4 shows how the configuration weights change with the freezing temperature $T_\mathrm{f}$ (Methods). Configuration energies can be compared only after the hydrogens are placed, because a random hydrogen placement lies 188--657~meV per cell above the lowest state found and this offset differs between configurations. For the eight configurations of Ca₂₀Si₂₂O₆₈H₈, PBE-D3 relaxations of selected sets of exposed protons and of the seeded random (seed-0) placement gave 19 converged proton states (Fig. 5, Supplementary Note 1). Fig. S1 identifies the exposed protons of 2v-c2 and 2v-c4. Fig. S2 gives the Γ-point energies of the two-vacancy states. The seed-0 placement is not the configuration ground state in any of the six configurations with a converged seed-0 run. Its offset is larger than most energy gaps between configurations, and seed-0 energies give no evidence of a rank correlation with the configuration ground-state energies (Spearman rank correlation $\rho = +0.49$, $p$-value 0.33, $n = 6$ configurations). Seed-0 energies would place 2v-c0 last and 2v-c3 third of the six, against third and sixth for the configuration ground states.

In the first relaxations, two or three lattice silanols of 2v-c0, 2v-c2 and 2v-c6 changed the oxygen to which they donate a hydrogen bond, so the silanol orientation was searched in three stages (Section 4.3), starting from the 15 states within 600~meV of the minimum. Ten of twelve PBE-D3 runs converged; nine gave a new structure and one relaxed back to its parent, which gives 28 DFT states in total. The configuration ground state lies below the starting orientation by 521~meV per cell in 2v-c4, 247~meV in 2v-c2 and 64~meV in 2v-c0. For 2v-c3, 2v-c6 and 2v-c7 the configuration ground states gained at most 9~meV in the screens and were kept. Those of 2v-c1 and 2v-c5 lay outside the 600~meV window and were screened separately with stages 1 and 2 (ORB+D3 and MACE+D3, 80 structures). PBE-D3 relaxation of six candidates lowered their configuration ground states by 267~meV per cell (2v-c1) and 220~meV (2v-c5), which leaves them 1035 and 718~meV above the 2v-c2 configuration ground state (1 × 3 × 3 k points) and gives 34 DFT proton states in total (35 with the stage-3 2v-c5 structure) (Supplementary Note 2). A third stage on these new ground states (28 structures) found no lower structure for 2v-c1 and one candidate for 2v-c5, 21~meV lower with ORB+D3 but 30~meV higher with MACE+D3 (with PBE-D3 it lies 24.5~meV above the 2v-c5 configuration ground state, $K = 68.12$~GPa). Hydrogen-only ORB+D3 dynamics at 500~K, followed by quenching, found no new proton state in 23 structures, and every quenched snapshot had its starting donor and acceptor labels (Supplementary Note 10). The same test at 1500~K (2~ps) on the configuration ground states of all eight two-vacancy configurations and of 3v-c10, 3v-c12 and 3v-c3 returned the starting state in ten of the eleven structures; in 3v-c3 it found one new proton state, 22.6~meV per cell above the configuration ground state with ORB+D3; PBE-D3 places it 23.7~meV above the configuration ground state, so the configuration ground state is unchanged (Supplementary Note 10). A strained cell of its elastic run relaxed into a further 3v-c3 state, 1.3~meV above the configuration ground state when both are relaxed with the 1 × 3 × 3 grid (18.5~meV below it at the Γ point); its $K$ is 60.58~GPa against 60.52~GPa (Supplementary Note 10).

In 2v-c4, the configuration ground state (protons on V2-O1 and V2-O11, three silanols reoriented) was reached in stage 3, 44.0~meV below the two-rotation structure. The screens had predicted this gain as 37.7~meV (ORB) and 50.2~meV (MACE). The same third-stage search from the configuration ground state of 2v-c2 (protons on V1-O11 and V2-O11, two silanols reoriented) found no lower structure, because the trial structure relaxed back in DFT (energy change $\Delta E = -0.03$~meV relative to its parent), although MACE had predicted a gain of 46.2~meV.

Energies between configurations were taken from single points with a 1 × 3 × 3 k-point mesh on the relaxed geometries (Section 4.4). On this basis the lowest structure found is the configuration ground state of 2v-c2; that of 2v-c4 lies 110.9~meV higher (4.3 $k_\mathrm{B}T$ at 300~K), and those of the six other configurations lie 395--1035~meV higher (15--40 $k_\mathrm{B}T$). At fixed geometry, the shift from the Γ point to the 1 × 3 × 3 mesh differed by up to 192~meV among five two-vacancy structures, while the two within-configuration gaps in that test changed by at most 22~meV. For 2v-c1 sil-oc015, the excitation above sil-oc022 changes from 61.0 to 90.9~meV (+29.9~meV), and for 2v-c5 (25, 86) the excitation above (21, 86) sil-oc003 changes from 220.2 to 249.5~meV (+29.3~meV). With the Γ point alone, 2v-c4 appeared 4.1~meV below 2v-c2; this is the only change of order that affects the 300~K weights. Relaxing the 2v-c2 and 2v-c4 configuration ground states with the k-point mesh widened their separation to 129.1~meV, and relaxing the next structures in the same way left the order unchanged at both vacancy contents (Supplementary Note 4).

The potentials are useful for the screen but do not replace DFT. For the nine new structures of the initial screen, the MACE gain is within 83~meV of the DFT gain. The ORB gain is within 28~meV for eight of them but falls 125~meV short for one (a 2v-c2 state that is not the configuration ground state), and it is smaller than the DFT gain in all nine. For the six later 2v-c1 and 2v-c5 candidates, each compared with its own parent, the largest deviations are 130~meV (MACE) and 74~meV (ORB) (Data S6a, Fig. S3).

\begin{figure}[H]\centering
\includegraphics[width=0.988\textwidth]{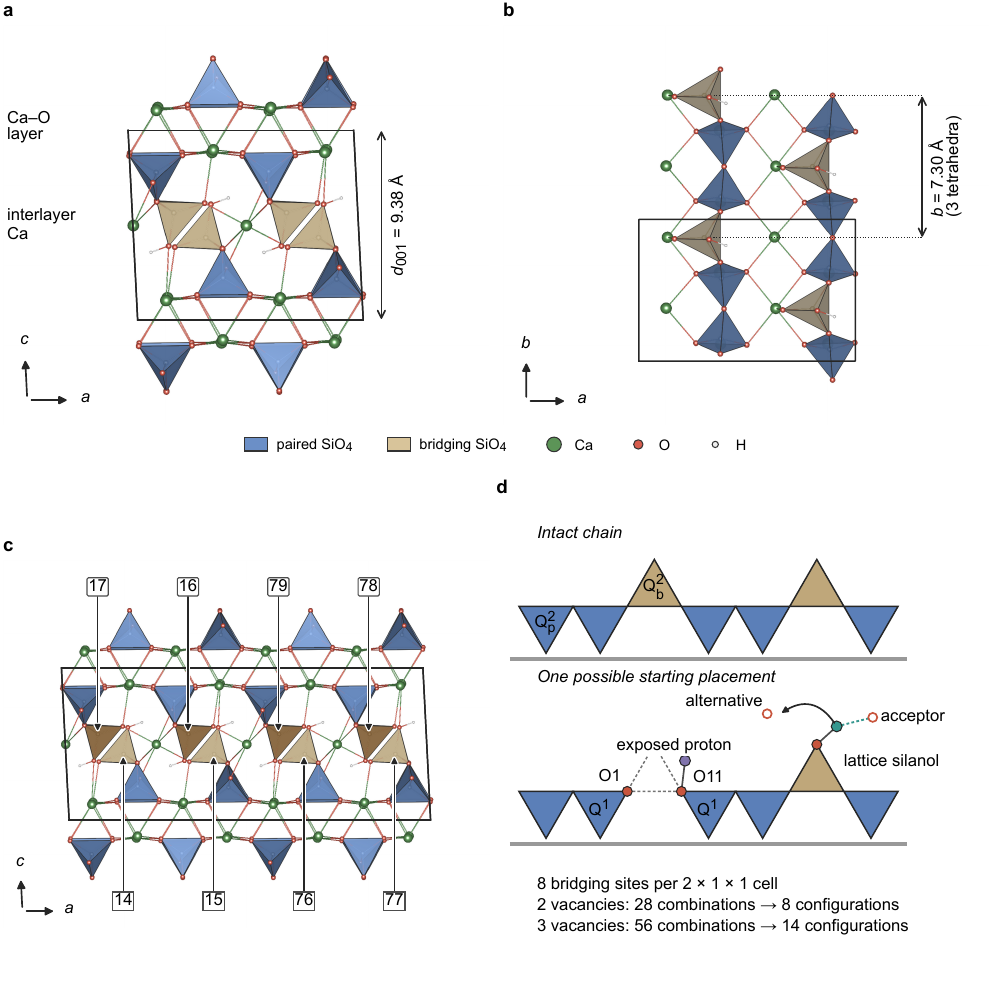}
\par\vspace{0.4em}{\small\raggedright\textbf{Fig. 3.} Tobermorite 9~Å and the degrees of freedom varied in this study. (a) Parent structure (Merlino et al., 2000; COD 9005447) viewed along $b$. (b) One layer face viewed along $c$. The chain repeat along $b$ holds two paired tetrahedra and one bridging tetrahedron. (c) The eight bridging sites of the 2 × 1 × 1 cell, four on each silicate face that bounds the interlayer (Si numbers as in the configuration files of the data archive). (d) One chain (triangles, SiO₄ tetrahedra; grey bar, Ca--O layer). Removing a bridging tetrahedron (dashed) leaves two Q¹ chain ends, each with an exposed oxygen (O1, O11). Violet, proton on an exposed oxygen; teal, lattice silanol.\par}
\end{figure}
\begin{figure}[H]\centering
\includegraphics[width=0.935\textwidth]{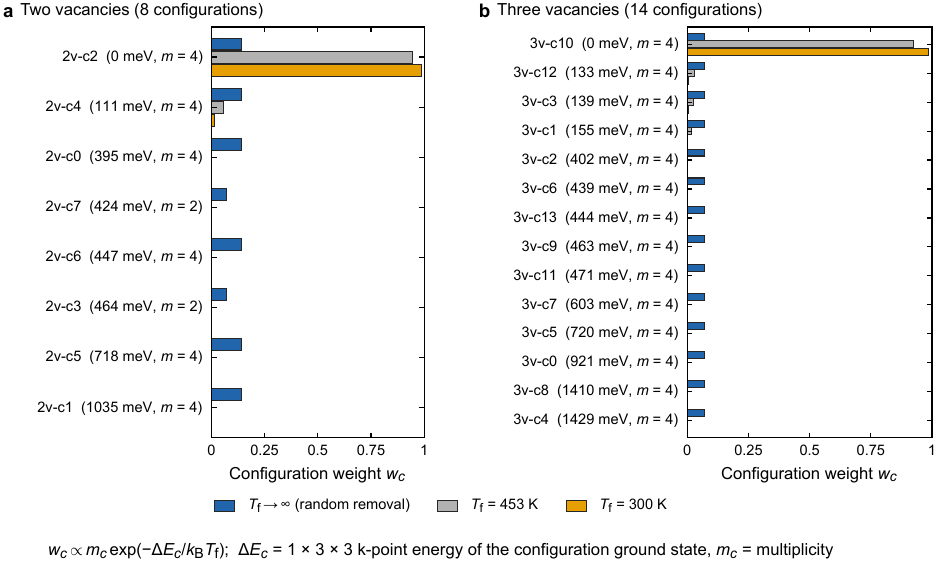}
\par\vspace{0.4em}{\small\raggedright\textbf{Fig. 4.} Configuration weights $w_c$ of (a) the eight two-vacancy and (b) the 14 three-vacancy configurations at $T_\mathrm{f} \to \infty$ (multiplicity only, as for random removal), 453~K and 300~K. Labels give $\Delta E_c$, the 1 × 3 × 3 k-point energy of the configuration ground state above the lowest one, and the multiplicity $m_c$.\par}
\end{figure}
\begin{figure}[H]\centering
\includegraphics[width=0.992\textwidth]{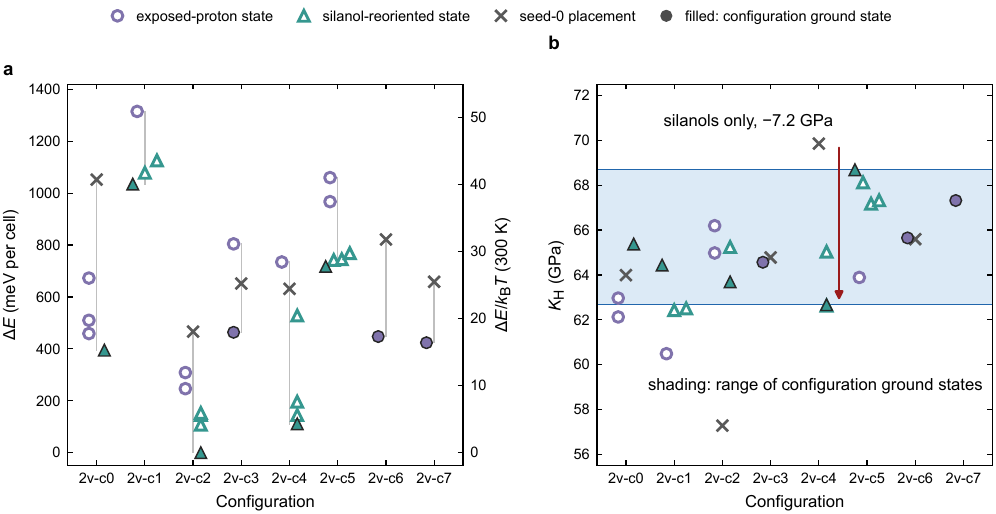}
\par\vspace{0.4em}{\small\raggedright\textbf{Fig. 5.} Proton states of the eight two-vacancy configurations (PBE-D3). (a) Energy per cell relative to the lowest structure found (2v-c2), from 1 × 3 × 3 k-point energies where computed (Data S7a) and otherwise from the 1 × 3 × 3 energy of the configuration ground state plus the Γ-point difference within the configuration. Grey vertical lines span the energies of the states found for each configuration. (b) Hill bulk modulus of the states with a valid elastic tensor (the flagged seed-0 tensor of 2v-c7 is omitted). Open circles, exposed-proton states; open triangles, silanol-reoriented states; crosses, seed-0 placement; filled symbols, configuration ground states. Band, range of $K$ over the configuration ground states; arrow, change in $K$ of 2v-c4 on rotating three lattice silanols.\par}
\end{figure}
\subsection{\texorpdfstring{2.2 Effect of silanol rotation on the bulk modulus within one vacancy configuration}{2.2 Effect of silanol rotation on the bulk modulus within one vacancy configuration}}\label{effect-of-silanol-rotation-on-the-bulk-modulus-within-one-vacancy-configuration}

Reorienting the lattice silanols alone changes $K$ of one configuration by 7.2~GPa. With two vacancies, this change exceeds the 6.0~GPa range of $K$ over the eight configuration ground states (Table 1). Each value is correct for its own hydrogen arrangement, so the value that applies depends on the arrangement the material adopts. The clearest case is 2v-c4 (Fig. 6). Four structures of this configuration share the same exposed protons (V2-O1 and V2-O11) and differ only in silanol orientation. $K$ is 69.9~GPa in the starting orientation, 65.0~GPa with one silanol rotated and 62.6~GPa with two. In the configuration ground state, where three silanols are rotated, $K$ is 62.7~GPa. The third rotation lowers the energy by 44.0~meV but changes $K$ by only 0.04~GPa. A rotation can therefore decide the energy order without moving the modulus. In 2v-c2, 2v-c0 and 2v-c1, silanol reorientation alone changes $K$ by −2.5, +2.4 and +3.9~GPa. The size and sign of the effect thus differ between configurations.

When the exposed protons change as well, the effect can be larger. Over the five proton states of 2v-c2 with an elastic tensor, $K$ ranges from 57.3 to 66.2~GPa (8.9~GPa); both ends are states that are not the configuration ground state (the seed-0 state, 467~meV above it, and the state with unrotated silanols, 247~meV above it). The seed-0 state of 2v-c2 (protons on V1-O1 and V2-O11) differs from the configuration ground state by 6.4~GPa in $K$, a difference that cannot be assigned to one cause, because both the exposed protons and the silanol orientation differ. In 2v-c3 and 2v-c6, the seed-0 state and the configuration ground state differ by 0.2 and 0.1~GPa in $K$.

The proton state can also change the shear response. In the 2v-c2 state with protons on V1-O1, V1-O11 and V2-O1, where one lattice silanol is bare (Table 1b), the shear modulus $G$ is 30.1~GPa against 37.6~GPa for the configuration ground state, because the elastic constant $C_{55}$ (Voigt notation) is 11.6~GPa against 21.7~GPa. The $a$ axis of this state is 3.1~\% shorter and the volume 2.7~\% smaller. It lies 309~meV above the configuration ground state, so its Boltzmann weight relative to that state at 300~K is 6.5 × 10⁻⁶ on DFT energies alone. The same exposed protons with a reoriented silanol pair lie 107~meV above the configuration ground state; this structure has no elastic tensor.

\Needspace{18\baselineskip}

\FloatBarrier
\vspace{0.9em}{\small \textbf{Table 1.} PBE-D3 Hill bulk ($K_\mathrm{H}$), shear ($G_\mathrm{H}$) and Young\textquotesingle s ($E_\mathrm{H}$) moduli (GPa) of the two-vacancy cell. (a) Configuration ground states; $\Delta E$ from 1 × 3 × 3 k-point single points, relative to the lowest structure found (the 2v-c2 configuration ground state). (b) Selected other proton states with an elastic tensor (all are listed in Table S1); $\Delta E$ (Γ point) relative to the configuration ground state of the same configuration. ``Flip'' = a lattice silanol rotated to another acceptor in the orientation search.\par}\vspace{0.2em}

\textbf{(a)}

\begin{longtable}[]{@{}
  >{\raggedright\arraybackslash}p{(\linewidth - 16\tabcolsep) * \real{0.1667}}
  >{\centering\arraybackslash}p{(\linewidth - 16\tabcolsep) * \real{0.1042}}
  >{\centering\arraybackslash}p{(\linewidth - 16\tabcolsep) * \real{0.1042}}
  >{\centering\arraybackslash}p{(\linewidth - 16\tabcolsep) * \real{0.1042}}
  >{\centering\arraybackslash}p{(\linewidth - 16\tabcolsep) * \real{0.1042}}
  >{\centering\arraybackslash}p{(\linewidth - 16\tabcolsep) * \real{0.1042}}
  >{\centering\arraybackslash}p{(\linewidth - 16\tabcolsep) * \real{0.1042}}
  >{\centering\arraybackslash}p{(\linewidth - 16\tabcolsep) * \real{0.1042}}
  >{\centering\arraybackslash}p{(\linewidth - 16\tabcolsep) * \real{0.1042}}@{}}
\toprule\noalign{}
\begin{minipage}[b]{\linewidth}\centering
\end{minipage} & \begin{minipage}[b]{\linewidth}\centering
2v-c0
\end{minipage} & \begin{minipage}[b]{\linewidth}\centering
2v-c1
\end{minipage} & \begin{minipage}[b]{\linewidth}\centering
2v-c2
\end{minipage} & \begin{minipage}[b]{\linewidth}\centering
2v-c3
\end{minipage} & \begin{minipage}[b]{\linewidth}\centering
2v-c4
\end{minipage} & \begin{minipage}[b]{\linewidth}\centering
2v-c5
\end{minipage} & \begin{minipage}[b]{\linewidth}\centering
2v-c6
\end{minipage} & \begin{minipage}[b]{\linewidth}\centering
2v-c7
\end{minipage} \\
\midrule\noalign{}
\endhead
\bottomrule\noalign{}
\endlastfoot
Multiplicity & 4 & 4 & 4 & 2 & 4 & 4 & 4 & 2 \\
Exposed protons & V1-O1, V2-O11 & V1-O1, V2-O11 & V1-O11, V2-O11 & V1-O11, V2-O11 & V2-O1, V2-O11 & V1-O1, V2-O11 & V1-O11, V2-O11 & V1-O11, V2-O11 \\
Silanol search & 1 flip & 2 flips & 2 flips & no gain & 3 flips & 2 flips & no gain & no gain \\
$\Delta E$ (meV per cell, k) & 395 & 1035 & 0 & 464 & 111 & 718 & 447 & 424 \\
$K_\mathrm{H}$ & 65.4 & 64.4 & 63.7 & 64.6 & 62.7 & 68.7 & 65.6 & 67.3 \\
$G_\mathrm{H}$ & 37.2 & 36.0 & 37.6 & 34.2 & 37.4 & 37.3 & 36.1 & 37.5 \\
$E_\mathrm{H}$ & 93.7 & 91.1 & 94.3 & 87.2 & 93.6 & 94.8 & 91.4 & 94.9 \\
\end{longtable}

\textbf{(b)}

\begin{longtable}[]{@{}
  >{\raggedright\arraybackslash}p{(\linewidth - 10\tabcolsep) * \real{0.1127}}
  >{\centering\arraybackslash}p{(\linewidth - 10\tabcolsep) * \real{0.5070}}
  >{\centering\arraybackslash}p{(\linewidth - 10\tabcolsep) * \real{0.1268}}
  >{\centering\arraybackslash}p{(\linewidth - 10\tabcolsep) * \real{0.0845}}
  >{\centering\arraybackslash}p{(\linewidth - 10\tabcolsep) * \real{0.0845}}
  >{\centering\arraybackslash}p{(\linewidth - 10\tabcolsep) * \real{0.0845}}@{}}
\toprule\noalign{}
\begin{minipage}[b]{\linewidth}\centering
Config.
\end{minipage} & \begin{minipage}[b]{\linewidth}\centering
Proton state
\end{minipage} & \begin{minipage}[b]{\linewidth}\centering
$\Delta E$ (meV, Γ)
\end{minipage} & \begin{minipage}[b]{\linewidth}\centering
$K_\mathrm{H}$
\end{minipage} & \begin{minipage}[b]{\linewidth}\centering
$G_\mathrm{H}$
\end{minipage} & \begin{minipage}[b]{\linewidth}\centering
$E_\mathrm{H}$
\end{minipage} \\
\midrule\noalign{}
\endhead
\bottomrule\noalign{}
\endlastfoot
2v-c0 & V1-O1, V2-O11, no flip & 64 & 63.0 & 37.0 & 92.8 \\
2v-c1 & V1-O1, V2-O11, no flip & 267 & 60.5 & 35.0 & 87.9 \\
2v-c0 & V1-O11, V2-O11, no flip & 115 & 62.1 & 36.8 & 92.1 \\
2v-c2 & V1-O11, V2-O11, 1 flip & 145 & 65.2 & 38.3 & 96.1 \\
2v-c2 & V1-O11, V2-O11, no flip & 247 & 66.2 & 38.4 & 96.5 \\
2v-c2 & V1-O1, V1-O11, V2-O1 (one bare silanol) & 309 & 65.0 & 30.1 & 78.1 \\
2v-c2 & seed-0: V1-O1, V2-O11, no flip & 467 & 57.3 & 36.6 & 90.5 \\
2v-c4 & V2-O1, V2-O11, 2 flips & 44* & 62.6 & 36.9 & 92.5 \\
2v-c4 & V2-O1, V2-O11, 1 flip & 86 & 65.0 & 37.4 & 94.1 \\
2v-c4 & seed-0: V2-O1, V2-O11, no flip & 521 & 69.9 & 38.8 & 98.2 \\
2v-c5 & V1-O11, V2-O11, 2 flips & 38† & 67.2 & 36.9 & 93.6 \\
2v-c5 & V1-O11, V2-O11, no flip & 220 & 63.9 & 36.0 & 90.9 \\
\end{longtable}

* 33.7~meV with the 1 × 3 × 3 k-point mesh. † 27.5~meV with the same mesh. The table lists Γ-point energies. Data S7a gives the energies computed with the 1 × 3 × 3 k-point mesh, including the larger changes for 2v-c1 sil-oc015 and 2v-c5 (25, 86).

\subsection{\texorpdfstring{2.3 Spread of $K$ as a function of the vacancy freezing temperature}{2.3 Spread of K as a function of the vacancy freezing temperature}}\label{spread-of-k-as-a-function-of-the-vacancy-freezing-temperature}

The spread of $K$ among the two-vacancy configurations depends on the distribution in which the vacancies were quenched. It is 1.76~GPa if they were removed at random and falls to 0.3~GPa or less if the distribution was last in equilibrium at 453~K or below (Fig. 7; weights as defined in Section 4.7).

In the reference case (Section 4.7), $K = 65.06 \pm 1.76$~GPa, $G = 36.75 \pm 0.93$~GPa and Young\textquotesingle s modulus $E = 92.77 \pm 2.04$~GPa (Fig. 7a). Using only each configuration's lowest-state tensor gives $K = 65.21 \pm 1.85$~GPa with the same random-removal weights. The configuration means of $K$ range from 62.7 (2v-c4) to 68.3~GPa (2v-c5), and all configuration ground states are softer than the defect-free crystal ($K = 77.8$~GPa), by 11.7--19.4~\%. Proton states without an elastic tensor hold at most 2~\% of the weight within any configuration. The spread rests on few configurations. Leaving out one configuration at a time gives 1.27~GPa (without 2v-c5, whose $K$ is the highest) to 1.90~GPa. This range shows how strongly the spread depends on single configurations.

Lowering $T_\mathrm{f}$ concentrates the weight on 2v-c2 and shrinks the spread (Fig. 7b--d). The weight of 2v-c2 is 0.143 for $T_\mathrm{f} \to \infty$, set by multiplicity alone, 0.945 at 453~K (180~°C; Section 4.7), and 0.986 at 300~K. The spread falls steadily, from 1.76~GPa for $T_\mathrm{f} \to \infty$ to 0.22~GPa at 453~K and 0.11~GPa at 300~K. It exceeds the smallest bias-removed RMS error of a potential on these structures (0.71~GPa, BAM, Section 2.4) only for $T_\mathrm{f}$ above 1200--1500~K. The mean $\langle K\rangle$ falls from 65.06~GPa for $T_\mathrm{f} \to \infty$ to a minimum of 63.52~GPa at 1000~K and rises again to 63.68~GPa at 300~K, so the two limiting cases enclose the means at intermediate $T_\mathrm{f}$ only to within 0.16~GPa.

In the limiting case $T_\mathrm{f} = 300$~K, the vacancy distribution is also weighted at 300~K, each configuration entering through its configuration ground state. The 2v-c2 configuration then holds 0.986 of the weight (effective number of configurations 1.03), and $K = 63.68 \pm 0.11$~GPa, $G = 37.63 \pm 0.04$~GPa and $E = 94.31 \pm 0.10$~GPa. Harmonic vibrational free energies from PBE-D3 finite displacements (Γ point) favour 2v-c2 over 2v-c4 by 13.4~meV at 300~K but 2v-c4 over 2v-c2 by 27.9~meV at 453~K. With them, 2v-c2 holds 0.992 of the weight at 300~K and 0.893 at 453~K, and $K = 63.68 \pm 0.09$ and 63.58 ± 0.31~GPa (Supplementary Note 7). Summing the configuration weights over all proton states found, or adding one undiscovered state of 2v-c4 at the energy of its ground state, leaves 2v-c2 the most probable configuration at both temperatures (Supplementary Note 7). The 2v-c2 weight falls below one half only if the 2v-c4 − 2v-c2 gap of 110.9~meV is overestimated by its whole size, and shifting that gap by ±150~meV keeps $\langle K\rangle$ within 62.9--63.7~GPa (Table S5). This limiting case is not the equilibrium of real C-S-H either, which exchanges silica with the pore solution and so does not keep its formula fixed.

\begin{figure}[H]\centering
\includegraphics[width=0.994\textwidth]{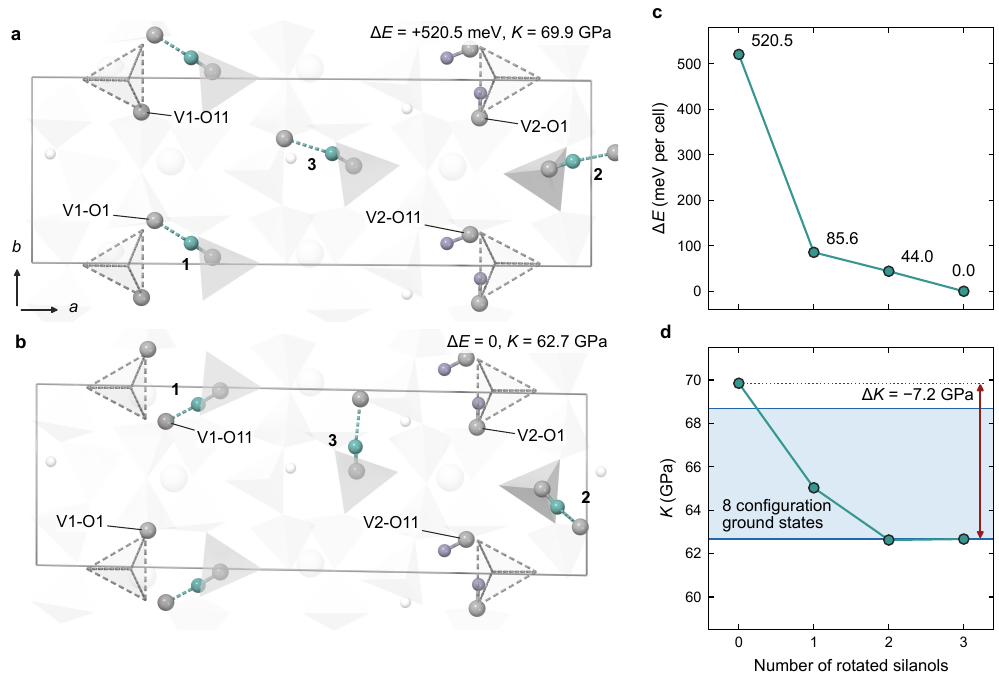}
\par\vspace{0.4em}{\small\raggedright\textbf{Fig. 6.} Silanol rotation in configuration 2v-c4 (PBE-D3). (a) Starting structure (seed 0). (b) Configuration ground state, with the same exposed protons and three lattice silanols rotated. Both panels view the interlayer along $c^*$ and show only the tetrahedra that bound it. Teal, rotated silanol H atoms and their hydrogen bonds (dashed); numbers, the step at which each was rotated; violet, protons on the exposed oxygens V2-O1 and V2-O11; grey tetrahedra carry the rotated silanols; dashed tetrahedra were removed. (c) Energy relative to (b) and (d) $K$ against the number of rotated silanols. Blue band, range of $K$ over the eight configuration ground states; arrow, change in $K$.\par}
\end{figure}
\subsection{\texorpdfstring{2.4 Same-structure potential error in $K$ relative to the spread}{2.4 Same-structure potential error in K relative to the spread}}\label{same-structure-potential-error-in-k-relative-to-the-spread}

On the same structures, the reference-case spread of $K$ and the potential error are of the same size, and for three of the four potentials the bias is larger than the configuration-dependent part of the error (Fig. 8). Fig. S4 compares the distributions from DFT and each potential, and Fig. S5 shows the paired moduli and flags exclusions. Seven configuration ground states for ORB, eight for MACE, eight for BAM and four for CSH-MLP passed the selection of Section 4.5.

For $K$, the bias is −1.18~GPa for ORB ($n = 7$), −4.66~GPa for MACE ($n = 8$), −2.00~GPa for BAM ($n = 8$) and −0.60~GPa for CSH-MLP ($n = 4$), and the bias-removed RMS error is 0.80, 2.75, 0.71 and 1.31~GPa. The reference-case spread on the same subsets is 1.90, 1.76, 1.76 and 1.69~GPa, so the ratio of the spread to the bias-removed RMS error is 2.4 for ORB, 0.6 for MACE, 2.5 for BAM and 1.3 for CSH-MLP (Table S2). For ORB, both the bias and the bias-removed RMS error are smaller than the spread. For BAM, the bias-removed RMS error is the smallest of the four, but the bias exceeds the spread. For MACE, both are larger, but the bias-removed RMS error is set by one structure, and without 2v-c2 it is 0.77~GPa (bias −3.66~GPa, $n = 7$). For CSH-MLP, both are smaller than the spread, on half of the configurations. The rank correlation with DFT in $K$ is 0.86 (ORB), 0.98 (MACE), 0.90 (BAM) and 1.00 (CSH-MLP, $n = 4$).

The DFT tensors behind these errors were computed at the Γ point. With a 1 × 3 × 3 mesh, $K$ of three two-vacancy structures rose by 0.4--0.9~GPa, whereas the 2v-c2 configuration ground state, relaxed and strained with the 1 × 3 × 3 mesh, gave $K$ lower by 0.75~GPa, opposite in sign to the fixed-geometry test (Section 2.5), so the errors are sensitive to the k-point mesh at this level.

For $G$ and $E$, the bias of every potential exceeds the reference-case spread. The bias in $G$ is −1.51 (ORB), −2.87 (MACE), −1.11 (BAM) and −3.59~GPa (CSH-MLP), with bias-removed RMS errors of 0.56, 0.73, 0.28 and 1.80~GPa, against a spread of 0.93~GPa. In $E$ the bias is −3.50, −7.19, −2.82 and −7.95~GPa, with bias-removed RMS errors of 1.21, 1.90, 0.64 and 3.90~GPa, against a spread of 2.04~GPa. ORB, MACE and BAM underestimate both moduli. Their bias-removed RMS errors are below the reference-case spreads, although individual pairs can be misordered. Over the eight configurations, MACE gives rank correlations of 0.55 for $G$ and 0.67 for $E$, and BAM 0.90 and 0.93 (Table S2).

The potentials differ in how they follow the hydrogen arrangement within a configuration. All four reproduce the drop in $K$ caused by the first two silanol rotations in 2v-c4 (DFT −7.2~GPa; ORB −7.7, MACE −8.5, BAM −7.9, CSH-MLP −5.0~GPa). In 2v-c2, from the seed-0 state to the configuration ground state, $K$ rises by 6.4~GPa in DFT, by 8.6~GPa with ORB and by 5.1~GPa with BAM, but falls by 3.5~GPa with MACE.

The error on 2v-c2 matters most in the 300~K limiting case, where 2v-c2 carries the weight. On the 2v-c2 configuration ground state, the error in $K$ is −1.43~GPa for ORB and −11.68~GPa for MACE, 2.5 times the bias of MACE. MACE keeps the hydrogen-bond network of this structure but tilts the cell (cell angle $\beta$ larger by 0.89°) and gives $C_{11} = 117.0$~GPa against 149.4~GPa from DFT. Along a linear interpolation of the cell and fractional coordinates from the DFT structure to the structure relaxed by the potential, the MACE energy decreases by 133~meV per cell (Data S2b), whereas BAM lowers it by 55~meV per cell for 2v-c2 and by 58~meV for 2v-c6, so its 2v-c2 structure behaves like the others. The MACE relaxation shears the framework (shear strain $\varepsilon_{xz}$ −1.5~\%, non-hydrogen RMS displacement 0.15~Å against 0.03--0.05~Å for the other seven configuration ground states).
CSH-MLP gives no valid tensor for 2v-c2, because the relaxed structure was unstable. On the 2v-c4 configuration ground state, the next-lowest structure, the errors are −1.31~GPa (ORB) and −5.29~GPa (MACE). BAM gives −2.89~GPa on 2v-c2 and −2.48~GPa on 2v-c4.

At 300~K, ORB, MACE and BAM place most weight on 2v-c2, so their mean errors approach their 2v-c2 errors (Table 2). CSH-MLP instead selects 2v-c4, where one hydrogen bond changes. Applying its valid-tensor weights to DFT moduli lowers the mean by 1.00~GPa. Replacing those moduli with CSH-MLP values raises it by 4.70~GPa, mainly from 2v-c4. Together these changes give +3.70~GPa.

\Needspace{13\baselineskip}

\FloatBarrier
\vspace{0.9em}{\small \textbf{Table 2.} Mean $K$ at 300~K. Each potential relaxes the DFT starting structure and uses its own energies and valid tensors. DFT uses one lowest-state tensor per configuration. Table S2 and Data S8 give the weights before and after tensor exclusions.\par}\vspace{0.2em}

\begin{longtable}[]{@{}
  >{\raggedright\arraybackslash}p{(\linewidth - 8\tabcolsep) * \real{0.1233}}
  >{\centering\arraybackslash}p{(\linewidth - 8\tabcolsep) * \real{0.2192}}
  >{\centering\arraybackslash}p{(\linewidth - 8\tabcolsep) * \real{0.2192}}
  >{\centering\arraybackslash}p{(\linewidth - 8\tabcolsep) * \real{0.2192}}
  >{\centering\arraybackslash}p{(\linewidth - 8\tabcolsep) * \real{0.2192}}@{}}
\toprule\noalign{}
\begin{minipage}[b]{\linewidth}\centering
\end{minipage} & \begin{minipage}[b]{\linewidth}\centering
Two vacancies: lowest configuration
\end{minipage} & \begin{minipage}[b]{\linewidth}\centering
\(\langle K\rangle - \langle K\rangle_{\mathrm{DFT}}\) (GPa)
\end{minipage} & \begin{minipage}[b]{\linewidth}\centering
Three vacancies: lowest configuration
\end{minipage} & \begin{minipage}[b]{\linewidth}\centering
\(\langle K\rangle - \langle K\rangle_{\mathrm{DFT}}\) (GPa)
\end{minipage} \\
\midrule\noalign{}
\endhead
\bottomrule\noalign{}
\endlastfoot
PBE-D3 & 2v-c2 & 0 ($\langle K\rangle = 63.68$) & 3v-c10 & 0 ($\langle K\rangle = 63.77$) \\
ORB+D3 & 2v-c2 & −1.43 & 3v-c10 & −1.36 \\
MACE+D3 & 2v-c2 & −11.66 & 3v-c10 & −2.57 \\
BAM+D3 & 2v-c2 & −2.93 & 3v-c10 & −2.31 \\
CSH-MLP & 2v-c4 & +3.70 & 3v-c10 & +2.30 \\
\end{longtable}

\begin{figure}[H]\centering
\includegraphics[width=0.86\textwidth]{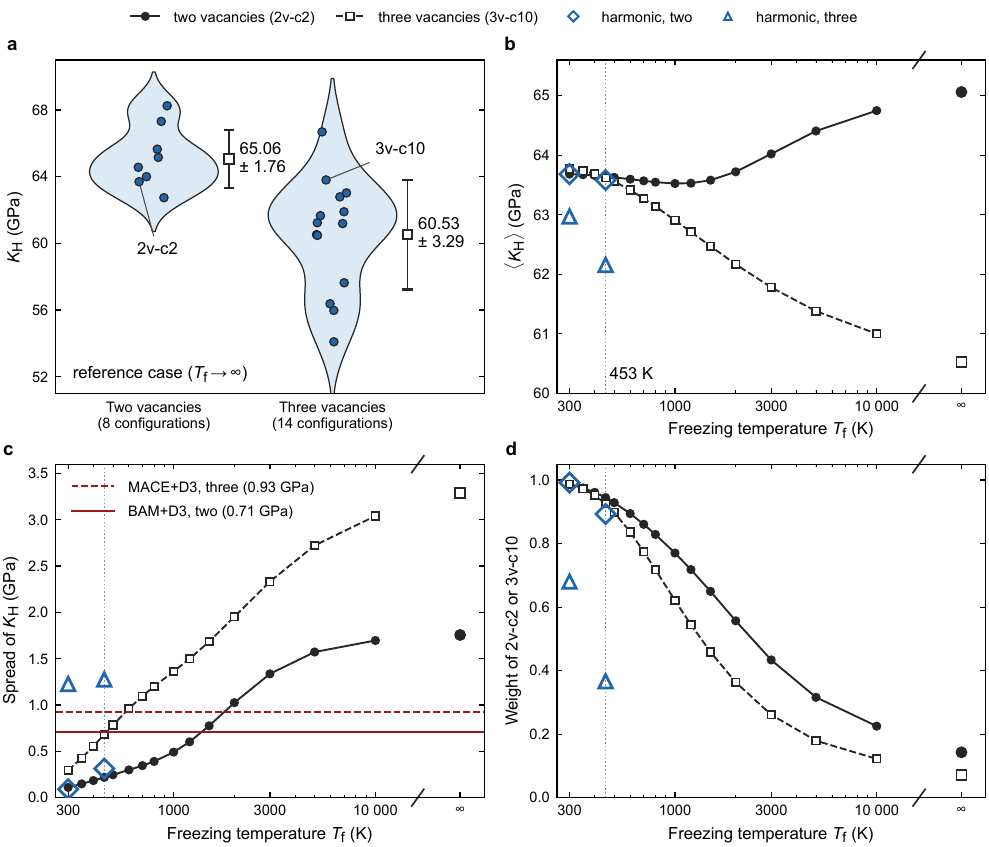}
\par\vspace{0.4em}{\small\raggedright\textbf{Fig. 7.} Bulk modulus against the freezing temperature $T_\mathrm{f}$ of the vacancy distribution. (a) $K$ in the reference case ($T_\mathrm{f} \to \infty$). Violins, multiplicity-weighted densities; dots, configuration moduli; bars, weighted mean ± spread. (b) Mean $K$, (c) spread of $K$ and (d) weight of 2v-c2 or 3v-c10 against $T_\mathrm{f}$; the rightmost points are $T_\mathrm{f} \to \infty$. Black curves, DFT energies alone; diamonds (two vacancies) and triangles (three), with DFT harmonic vibrational terms (Supplementary Note 7). Red lines in (c), smallest bias-removed RMS error of a potential, 0.71~GPa (BAM+D3, two vacancies) and 0.93~GPa (MACE+D3, three).\par}
\vspace{1.2em}
\includegraphics[width=0.86\textwidth]{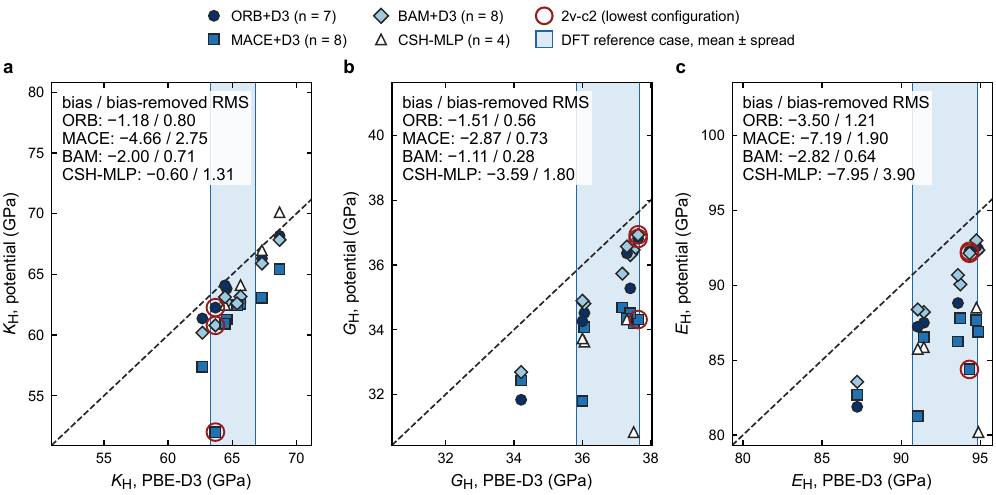}
\par\vspace{0.4em}{\small\raggedright\textbf{Fig. 8.} Same-structure comparison of (a) $K$, (b) $G$ and (c) $E$ between each potential and PBE-D3 for the two-vacancy configuration ground states accepted for that potential (ORB+D3 $n = 7$, MACE+D3 $n = 8$, BAM+D3 $n = 8$, CSH-MLP $n = 4$; Section 4.5). Dashed line, 1:1. Shaded band, DFT reference-case mean ± spread. Red rings, 2v-c2, the lowest configuration (no valid CSH-MLP tensor). Numbers in each panel, bias / bias-removed RMS error (GPa).\par}
\end{figure}

\subsection{\texorpdfstring{2.5 Sensitivity of the DFT reference to numerical settings and functional}{2.5 Sensitivity of the DFT reference to numerical settings and functional}}\label{sensitivity-of-the-dft-reference-to-numerical-settings-and-functional}

The PBE-D3 values of $K$, $G$ and $E$ change little with the numerical settings, whereas the linear compressibility along $b$ ($\beta_y$) fails this test and is not interpreted. On the defect-free 62-atom cell, changing the cutoffs, the pseudopotentials or the k-point grid one at a time changed the Hill moduli by at most 2.1~GPa (2.7~\%, $K$ with the 2 × 3 × 3 k-point grid; Table S3), and ultrasoft and PAW pseudopotentials differed by 0.2~GPa in $K$. The ultrasoft set was not part of the comparisons by Lejaeghere et al. [\cl{lejaeghere2016}{31}] or Bosoni et al. [\cl{bosoni2024}{32}], while the present PAW test changes the pseudopotential alone and the PseudoDojo test also changes the cutoffs (Supplementary Note 4). On the defective cells, the 80/640~Ry cutoff tests on 2v-c2 and 3v-c10 and the doubled-strain test on 2v-c2 gave $K$ shifts from −0.97 to +0.09~GPa. A higher charge-density cutoff moved the 2v-c4 − 2v-c2 gap by 0.14~meV. PseudoDojo retained the lowest tested configuration at each composition (Table S3c).

A shift common to all configurations leaves the spread unchanged, so the k-point test was repeated on three two-vacancy structures from before the silanol search (1 × 3 × 3 grid, same structures; Supplementary Note 4). $K$, $G$ and $E$ changed by at most 1.1~GPa, and the differences in $K$ between the three structures changed by at most 0.55~GPa. This change is less than a third of the reference-case spread in $K$ (1.76~GPa, Section 2.3) and below the smallest bias-removed RMS error of a potential (0.71~GPa for BAM, Section 2.4). The lowest structures found with two and three vacancies (the 2v-c2 and 3v-c10 configuration ground states) were also relaxed and strained with the 1 × 3 × 3 mesh: $K$, $G$ and $E$ changed by −0.75, −0.15 and −0.49~GPa for 2v-c2 and by +0.11, −0.71 and −1.48~GPa for 3v-c10 (Table S3b). In contrast to the moduli, $\beta_y$ changed by 0.21--0.47~TPa⁻¹ in the fixed-geometry test, as much as its spread over the configuration ground states (0.42~TPa⁻¹). The defect-free reference (62 atoms, Γ point) and the defective cells (118 atoms, Γ point of a cell twice as long along $a$) sample the Brillouin zone with different densities. At matched density (2 × 3 × 3 for the defect-free cell, 1 × 3 × 3 for the 2v-c2 configuration ground state) the drop in $K$ from the defect-free crystal is 16.9~GPa against 14.1~GPa at the Γ point, so the Γ point understates it by about 3~GPa for this structure.

The energy ranking was tested by single points with five functionals (PBE, PBE-D3, PBEsol, rev-vdW-DF2, rVV10) at the 1 × 3 × 3 grid on the PBE-D3 geometries of the three lowest two-vacancy and the four lowest three-vacancy configuration ground states (Data S7c). With two vacancies, all five functionals place 2v-c2 lowest, with 2v-c4 above it by 32.7 (rVV10) to 388.2~meV per cell (PBE). Among these three structures, 2v-c2 therefore holds 0.78--1.00 of the weight at 300~K, and with the PBE-D3 tensors the 300~K limiting-case $K$ lies within 63.5--63.7~GPa. Relaxing the 2v-c2 and 2v-c4 configuration ground states with rVV10, the functional that placed 2v-c4 closest to 2v-c2, widened the gap from 32.7 to 54.3~meV per cell, and 2v-c2 keeps 0.89 of the weight of the pair at 300~K; relaxing with PBE-D3 at the same grid widened it from 110.9 to 129.1~meV (Supplementary Note 5). Both relaxations at this grid retained 2v-c2 below 2v-c4. Fig. S6 gives the Γ-point comparisons.

With three vacancies, the three dispersion-including functionals place 3v-c10 lowest, with 0.987--0.997 of the weight at 300~K among the four structures. PBE and PBEsol favour 3v-c12 within this mesh subset, which excludes the two lowest PBE Γ structures, 3v-c13 and 3v-c2. With PBE-D3 tensors the resulting 300~K mean $K$ is 60.9--61.3~GPa against 63.8~GPa with the dispersion-including functionals. PBE and PBEsol lack the van der Waals attraction that sets the interlayer spacing and were evaluated on PBE-D3 geometries, so they are a sensitivity check of the ranking to the treatment of dispersion, not candidates for the ground state.

The elastic tensors themselves were recomputed with two other treatments of dispersion. With rVV10, $K$, $G$ and $E$ of the defect-free cell and of the 2v-c2 and 3v-c10 configuration ground states differed from PBE-D3 by at most 1.9~GPa, and the drop in $K$ on introducing the vacancies changed by at most 1.0~GPa. Zero damping of D3 expanded each cell by about 1.1~\% and lowered $K$, $G$ and $E$ of the defect-free cell by 3.9, 3.4 and 8.1~GPa, whereas it changed those of 2v-c2 by +0.5, +1.0 and +2.2~GPa and those of 3v-c10 by −2.9, −2.1 and −5.0~GPa. The drop in $K$ from the defect-free cell to the 2v-c2 configuration ground state therefore fell from 14.1 to 9.7~GPa. The damping function moves the moduli by as much as the potential errors of Section 2.4, and by different amounts in different structures (Supplementary Note 5).

\subsection{\texorpdfstring{2.6 Mean and spread of $K$ with a third vacancy}{2.6 Mean and spread of K with a third vacancy}}\label{mean-and-spread-of-k-with-a-third-vacancy}

In the three-vacancy set, a third bridging tetrahedron is removed from the same 2 × 1 × 1 cell (Ca₂₀Si₂₁O₆₆H₈, 115 atoms; Fig. 3c shows the eight bridging sites). The 56 combinations reduce to 14 configurations, each with multiplicity 4, and Fig. 9 maps the vacant sites of each configuration. With three vacancies, the reference case gives a lower mean and a larger spread of $K$ than with two vacancies, and the same-structure errors of the four potentials are again of the size of this spread. PBE-D3 relaxations converged for 42 of 46 distinct starting inputs, covering every configuration (Supplementary Note 3).

The orientation of the lattice silanols was searched in all 14 configurations (Section 4.3; Supplementary Note 3). PBE-D3 relaxed 15 candidates from twelve configurations, and all converged. In these twelve, the configuration ground state lies below the starting orientation by 41--505~meV per cell (Data S5). ORB predicted the gain to within 46~meV for 15 of the 16 structures in Data S6b and fell 99~meV short for the other one, the configuration ground state of 3v-c3. The screen found no gain for 3v-c0 and 3v-c13, and their lowest states from the proton-state search are taken as their configuration ground states. The search is not exhaustive, so each configuration ground state is the lowest structure found for its configuration; hydrogen-only dynamics at 500~K found no new state for any of the 14 among the quenched snapshots (Supplementary Note 10).

The lowest structure found belongs to 3v-c10, with two lattice silanols reoriented. With 1 × 3 × 3 k-point energies, the configuration ground states of 3v-c12, 3v-c3 and 3v-c1 lie 132.6, 139.0 and 155.2~meV per cell above it, and those of the other ten configurations lie 402--1429~meV above it. The gap to 3v-c12 is 5.1 $k_\mathrm{B}T$ at 300~K, and the three dispersion-including functionals agree on 3v-c10 (Section 2.5). Unlike with two vacancies, the Γ-point energies give the same lowest structure.

The elastic tensor was computed for all 14 configuration ground states, and all passed the quality checks and the basin audit (Data S5). $K$ ranges from 54.10~GPa (3v-c0) to 66.69~GPa (3v-c7), 14.2--30.4~\% below the defect-free value of 77.8~GPa. For 3v-c10, $K = 63.80$, $G = 35.95$ and $E = 90.80$~GPa. In the ten configurations with a valid tensor before and after the search, $K$ of the configuration ground state differs from $K$ of the starting structure by −3.4~GPa (3v-c6) to +3.1~GPa (3v-c1). The largest of these changes, 3.4~GPa, is 27~\% of the 12.6~GPa range among the configuration ground states, whereas with two vacancies the 7.2~GPa change in 2v-c4 exceeded that range (6.0~GPa, Section 2.2).

Each three-vacancy configuration enters with the tensor of its configuration ground state (Section 4.7). The reference case gives $K = 60.53 \pm 3.29$~GPa (range 54.10--66.69~GPa), $G = 34.74 \pm 1.30$~GPa and $E = 87.46 \pm 3.35$~GPa, where ± is the standard deviation over configurations, the spread, and not an uncertainty. Against 65.06 ± 1.76~GPa with two vacancies, the third vacancy lowers the mean $K$ by 4.5~GPa and raises the spread of $K$ to 3.29~GPa. The mean lies 17.2~GPa (22.2~\%) below the defect-free crystal.

A lower freezing temperature again concentrates the weight on one configuration, here 3v-c10 (Fig. 7). With energies alone, its weight is 0.071 for $T_\mathrm{f} \to \infty$, 0.925 at 453~K and 0.987 at 300~K, and the spread of $K$ falls from 3.29~GPa to 0.68 and 0.30~GPa. Unlike with two vacancies, the mean $K$ rises steadily as $T_\mathrm{f}$ falls, from 60.53 to 63.62~GPa at 453~K and 63.77~GPa at 300~K. The spread exceeds the smallest bias-removed RMS error found on these structures (0.93~GPa for MACE, below) for $T_\mathrm{f}$ above 500--600~K.

The 300~K limiting case is not settled for three vacancies. With energies alone, 3v-c10 holds 0.987 of the weight and $K = 63.77 \pm 0.30$~GPa, $G = 35.94 \pm 0.14$~GPa and $E = 90.77 \pm 0.35$~GPa. Harmonic vibrational free energies from PBE-D3 finite displacements (Γ point) favour both competitors over 3v-c10, by 110~meV (3v-c12) and 59~meV (3v-c3) at 300~K, while the two-vacancy DFT term favours 2v-c2 at 300~K and 2v-c4 at 453~K. With them, 3v-c10 holds 0.68 of the weight at 300~K and $K = 62.97 \pm 1.23$~GPa; at 453~K, 3v-c12 holds more weight than 3v-c10 (0.57 against 0.37) and $K = 62.16 \pm 1.28$~GPa (Table S6). One further, undiscovered state of 3v-c12 at the energy of its ground state would give 3v-c12 slightly more weight than 3v-c10 already at 300~K (0.481 against 0.465; Supplementary Note 7). Over the cases with DFT harmonic weights in Supplementary Note 7, including the extra-state tests, the mean spans 61.6--63.1~GPa and the spread 1.0--1.4~GPa. The populated 3v-c12 alternative (sil-oc002) has $K = 60.29$~GPa, 0.95~GPa below the 3v-c12 configuration ground state, so averaging $K$ over the states found changes the mean by at most 0.20~GPa (Table S6).

On the same three-vacancy structures, the spread and the potential error are again of the same size. Structures were excluded as for two vacancies, with an identical Si--O bond list as a further condition (Section 4.5). For $K$, the bias is −2.52~GPa for ORB ($n = 11$), −2.75~GPa for MACE ($n = 14$), −2.28~GPa for BAM ($n = 14$) and −2.23~GPa for CSH-MLP ($n = 7$), and the bias-removed RMS error is 2.10, 0.93, 1.36 and 4.18~GPa, against spreads of 3.61, 3.29, 3.29 and 3.37~GPa on the same subsets. The ratio of spread to bias-removed RMS error is 1.7 for ORB, 3.5 for MACE, 2.4 for BAM and 0.8 for CSH-MLP, with bootstrap 95~\% intervals of 0.96--3.4, 1.8--6.5, 1.2--5.6 and 0.2--6.2. For ORB, MACE and BAM the bias exceeds the configuration-dependent part of the error; for CSH-MLP it does not. The largest ORB error is −7.27~GPa on 3v-c6. In $G$ and $E$, the biases of MACE and CSH-MLP (−2.46 and −2.71~GPa in $G$; −5.84 and −6.31~GPa in $E$) exceed the spreads (1.30 and 3.35~GPa), as with two vacancies, whereas the biases of BAM (−0.67 and −1.97~GPa) are below them. Computed with each potential, the 300~K average places the weight on 3v-c10 with all four potentials, so its error follows the error on 3v-c10, the lowest structure (Table 2; Data S8).

\subsection{\texorpdfstring{2.7 Spread of $K$ in a cell twice as large}{2.7 Spread of K in a cell twice as large}}\label{spread-of-k-in-a-cell-twice-as-large}

The spread is specific to the 2 × 1 × 1 cell: in a 236-atom 2 × 2 × 1 cell at the same vacancy density, the spread of $K$ is about half with three of the four potentials and the mean $K$ is 1.3--2.8~GPa higher (Fig. 10). Unlike the smaller cell, the larger one also contains silicate pentamers. The comparison uses 30 sampled configurations of the larger cell, the seed-0 proton placement in both cells and the potentials only (Section 4.10); no DFT was run on the larger cell.

The spread of $K$ falls from 3.82 to 2.14~GPa with ORB (−44~\%), from 3.17 to 1.67~GPa with MACE (−47~\%), from 4.91 to 2.26~GPa with BAM (−54~\%) and from 2.60 to 2.33~GPa with CSH-MLP (−10~\%). If the larger cell behaved as two independent copies of the smaller one, its spread would be $1/\sqrt{2}$ = 0.71 of the smaller-cell value. The observed ratios, with bootstrap 95~\% intervals over the larger-cell sample, are 0.56 (0.36--0.75) for ORB, 0.53 (0.40--0.62) for MACE, 0.46 (0.30--0.60) for BAM and 0.90 (0.67--1.09) for CSH-MLP. The MACE and BAM intervals lie below 0.71, the ORB interval includes it, and the CSH-MLP interval includes both 0.71 and 1, so the size of the reduction depends on the potential. The mean $K$ rises by 2.7~GPa (ORB, 61.50 to 64.24~GPa), 1.6~GPa (MACE, 60.86 to 62.46~GPa), 2.8~GPa (BAM, 60.98 to 63.74~GPa) and 1.3~GPa (CSH-MLP, 64.85 to 66.12~GPa), which is the size of the reference-case spread of the smaller cell. The numbers of valid tensors are listed in Table S4(a). ORB on the full sample gives a spread of 2.06~GPa, down from 3.82~GPa. For CSH-MLP it changes from 2.60 to 2.63~GPa (Table S4(b), Fig. S7).

Two cautions apply. First, the seed-0 protons make the 2 × 1 × 1 spreads of the potentials (2.60--4.91~GPa) larger than the DFT reference-case spread of the proton-averaged configuration moduli (1.76~GPa), so part of the reduction may come from averaging the noise of the random proton placement. Second, the trend was not checked with DFT.

\begin{figure}[H]\centering
\includegraphics[width=0.926\textwidth]{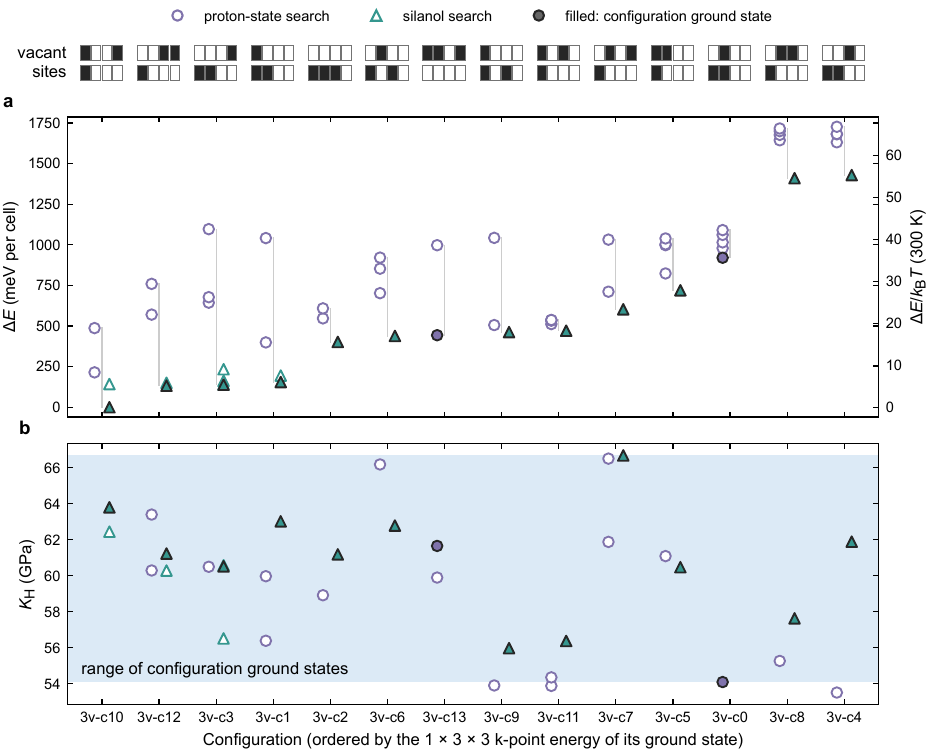}
\par\vspace{0.4em}{\small\raggedright\textbf{Fig. 9.} Proton states of the 14 three-vacancy configurations (PBE-D3). Top strip, vacant bridging sites of each configuration (filled squares; upper row, lower face of the upper layer; lower row, upper face of the lower layer). (a) Energy per cell relative to the lowest structure found, built as in Fig. 5(a); grey lines span the states found for each configuration. (b) $K$ of the states with a valid tensor; shading, range over the configuration ground states. Circles, proton-state search; triangles, silanol search; filled symbols, configuration ground states.\par}
\end{figure}
Fig. 11 collects the same-structure comparison of the four potentials from Sections 2.4, 2.6 and 2.7. In $K$, the errors of all four potentials are of the order of the configurational spread at both vacancy contents; in $G$ and $E$, the biases of MACE and CSH-MLP exceed the spread at both vacancy contents, and BAM has the smallest biases. BAM kept every hydrogen-bond network and gave a valid tensor for every configuration ground state. MACE fails on the one structure that dominates the two-vacancy average at 300~K, and CSH-MLP places the weight on the wrong two-vacancy configuration (2v-c4) and overestimates the $K$ of that configuration (Section 2.4).

\begin{figure}[H]\centering
\includegraphics[width=0.771\textwidth]{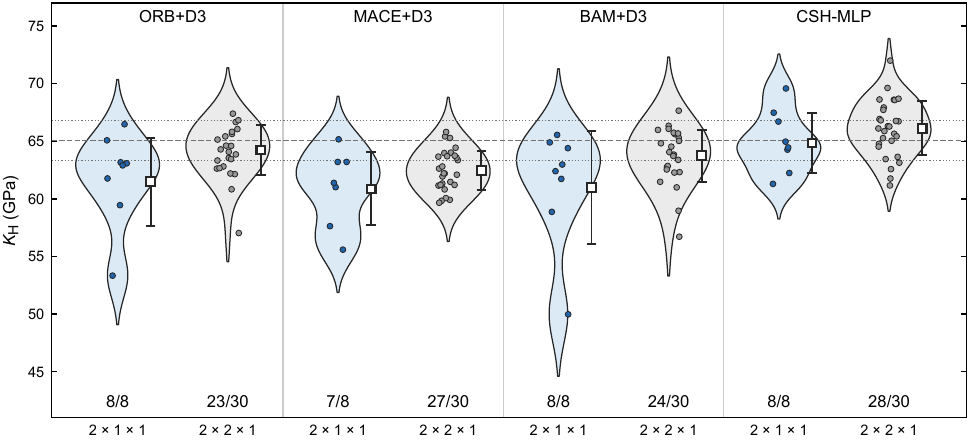}
\par\vspace{0.4em}{\small\raggedright\textbf{Fig. 10.} $K$ over vacancy configurations in the 118-atom 2 × 1 × 1 cell (eight configurations, shaded) and the 236-atom 2 × 2 × 1 cell at the same vacancy density (30 sampled configurations, grey), from ORB+D3, MACE+D3, BAM+D3 and CSH-MLP with seed-0 protons. Violins, weighted kernel densities; points, configurations; squares with bars, weighted mean ± spread. Numbers at the bottom, valid tensors out of computed configurations. Dashed and dotted lines, mean ± spread of the PBE-D3 reference case in the 2 × 1 × 1 cell.\par}
\end{figure}
\begin{figure}[H]\centering
\includegraphics[width=0.999\textwidth]{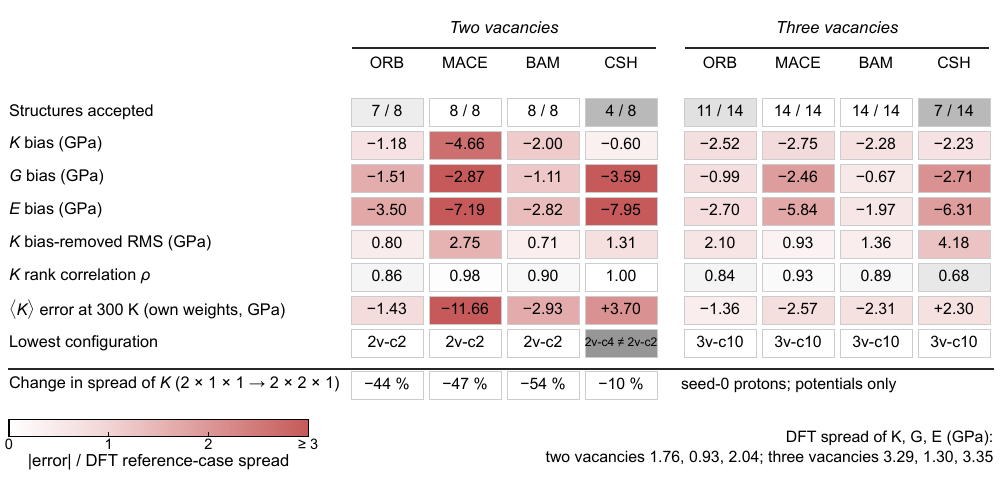}
\par\vspace{0.4em}{\small\raggedright\textbf{Fig. 11.} Comparison of the four potentials with PBE-D3. Bias, bias-removed RMS error and rank correlation $\rho$ use the structures accepted for each potential; the $\langle K\rangle$ error at 300~K uses the energies and valid tensors of each potential (Table 2). Red shading gives \textbar error\textbar{} divided by the DFT reference-case spread of the same property and vacancy content; grey marks coverage, rank correlation or disagreement on the lowest configuration. The cell-size row refers to the potentials with seed-0 protons (Fig. 10). The +3.70~GPa of CSH-MLP combines the configuration choice (−1.00~GPa) with overestimated moduli, mainly that of 2v-c4 (+4.70~GPa).\par}
\end{figure}
\subsection{\texorpdfstring{2.8 Fine-tuning on frames of the same system}{2.8 Fine-tuning on frames of the same system}}\label{fine-tuning-on-frames-of-the-same-system}

Fine-tuning on DFT frames of this system lowered the force and stress errors of all four potentials on the unseen three-vacancy structures, but only BAM and ORB kept their stress--strain response (Table 3). The potentials were trained on the defect-free cell and seven two-vacancy configurations and tested on the 14 three-vacancy configurations, whose vacancy arrangements and formula were absent from training (Section 4.12). The force error on the test frames fell from 39--167~meV/Å before fine-tuning to 6.6--32.6~meV/Å after it, and the stress error from 0.13--0.58~GPa to 0.016--0.079~GPa. The energy error within the test formula, after removing its mean, was 0.2--2.3~meV/atom after fine-tuning and rose for MACE and CSH-MLP.

At the DFT geometries of the test structures, the moduli of the fine-tuned BAM and ORB stayed within 4~\% of DFT (\(K/K_{\mathrm{DFT}}\) 0.99 and 1.03, \(G/G_{\mathrm{DFT}}\) 0.97 and 1.02). The fine-tuned MACE and CSH-MLP lost 35~\% and 42~\% of $K$ and 42~\% and 54~\% of $G$, although their stress errors on the test frames were 0.079 and 0.059~GPa. The same loss appeared on the eight two-vacancy configuration ground states, the configurations of the training set (\(K/K_{\mathrm{DFT}}\) 0.65 for MACE and 0.58 for CSH-MLP), so it is not a failure to transfer to a new formula. It appeared both in CSH-MLP, in which only the fitting network was trained, and in MACE, in which all parameters were trained.

Adding the cells strained by ±1~\% and ±2~\% restored $K$ of CSH-MLP (\(K/K_{\mathrm{DFT}}\) 1.03) and raised $K$ of MACE to 0.80, but $G$ of both stayed at 0.69--0.70 of DFT, and their force errors rose by 42~\% and 19~\%. The moduli of BAM and ORB changed by less than 3~\%. A small stress error on frames of the target system therefore did not show whether a fine-tuned potential kept its elastic response, which had to be checked at fixed geometries. Sections 2.1--2.7 use the released potentials.

\Needspace{16\baselineskip}

\FloatBarrier
\vspace{0.9em}{\small \textbf{Table 3.} Errors on the three-vacancy test frames and stress--strain response at the DFT geometries, before and after fine-tuning. $F$ and $S$, RMS errors of forces and stress (nine components) on the test frames (released potentials, every tenth frame); $E_\mathrm{RMS}$, RMS error of the energy per atom after removing its mean. \(K/K_{\mathrm{DFT}}\) and \(G/G_{\mathrm{DFT}}\), ratios of the Voigt moduli of the potential and DFT on the 14 three-vacancy configuration ground states (mean). Base, training on relaxation frames; + strain, with the ±1~\% and ±2~\% strained cells added. BAM, MACE and ORB without D3 against PBE, CSH-MLP against PBE-D3 (Section 4.12).\par}\vspace{0.2em}

\begin{longtable}[]{@{}
  >{\raggedright\arraybackslash}p{(\linewidth - 12\tabcolsep) * \real{0.1429}}
  >{\centering\arraybackslash}p{(\linewidth - 12\tabcolsep) * \real{0.1429}}
  >{\centering\arraybackslash}p{(\linewidth - 12\tabcolsep) * \real{0.1429}}
  >{\centering\arraybackslash}p{(\linewidth - 12\tabcolsep) * \real{0.1429}}
  >{\centering\arraybackslash}p{(\linewidth - 12\tabcolsep) * \real{0.1429}}
  >{\centering\arraybackslash}p{(\linewidth - 12\tabcolsep) * \real{0.1429}}
  >{\centering\arraybackslash}p{(\linewidth - 12\tabcolsep) * \real{0.1429}}@{}}
\toprule\noalign{}
\begin{minipage}[b]{\linewidth}\centering
Potential
\end{minipage} & \begin{minipage}[b]{\linewidth}\centering
Training
\end{minipage} & \begin{minipage}[b]{\linewidth}\centering
$F$ (meV/Å)
\end{minipage} & \begin{minipage}[b]{\linewidth}\centering
$S$ (GPa)
\end{minipage} & \begin{minipage}[b]{\linewidth}\centering
$E_\mathrm{RMS}$ (meV/atom)
\end{minipage} & \begin{minipage}[b]{\linewidth}\centering
\(K/K_{\mathrm{DFT}}\)
\end{minipage} & \begin{minipage}[b]{\linewidth}\centering
\(G/G_{\mathrm{DFT}}\)
\end{minipage} \\
\midrule\noalign{}
\endhead
\bottomrule\noalign{}
\endlastfoot
BAM & released & 41.0 & 0.153 & 0.56 & 0.99 & 1.00 \\
& base & 6.6 & 0.016 & 0.19 & 0.99 & 0.97 \\
& + strain & 6.5 & 0.015 & 0.19 & 1.00 & 0.98 \\
MACE & released & 77.9 & 0.129 & 1.11 & 0.96 & 0.92 \\
& base & 25.8 & 0.079 & 1.61 & 0.65 & 0.58 \\
& + strain & 30.7 & 0.056 & 2.28 & 0.80 & 0.70 \\
ORB & released & 39.4 & 0.197 & 0.64 & 1.01 & 1.00 \\
& base & 24.3 & 0.042 & 0.49 & 1.03 & 1.02 \\
& + strain & 22.6 & 0.024 & 0.33 & 1.01 & 1.00 \\
CSH-MLP & released & 167 & 0.577 & 1.52 & 1.04 & 1.00 \\
& base & 32.6 & 0.059 & 2.12 & 0.58 & 0.46 \\
& + strain & 46.4 & 0.063 & 1.83 & 1.03 & 0.69 \\
\end{longtable}

\section{\texorpdfstring{3. Discussion}{3. Discussion}}\label{discussion}

The vacancy placement alone fixes neither the energy nor the moduli of a structure. In 2v-c4, rotating three lattice silanols at
fixed exposed protons lowered the energy by 521~meV per cell and $K$ by 7.2~GPa, more than the 6.0~GPa range of $K$ over the eight
configuration ground states; with three vacancies the largest such change is 27~\% of the range over the 14 configurations
(Sections 2.2 and 2.6). A model whose hydrogens were not searched can therefore misstate $K$ by about 7~GPa. The search itself
proceeded in stages and is not exhaustive. The lattice silanols of 2v-c1 and 2v-c5 were left out of the first screen, because these
configurations lay outside its window. A later screen with PBE-D3 relaxation lowered their configuration ground states by 267 and
220~meV and raised their $K$ by 3.9 and 4.8~GPa, respectively. Only 2v-c1 kept the same exposed-proton sites. The revised configuration ground states moved the two-vacancy reference-case mean from 63.9 to 65.1~GPa while the
spread changed from 1.84 to 1.76~GPa. An incomplete search of two configurations thus shifted the mean by more than half the spread.
The results below are therefore conditional on the states found, as discussed at the end of this section.

Two hydrogen arrangements of one configuration share a formula and the same numbers of hydroxyl groups, so the descriptors used
to group structures do not separate them. The vacancy ratio $\alpha$ of Chiang and Chang [\cl{chiang2021}{20}] counts bridging and paired vacancies, and
their hydrogens were added by a fixed rule; the curation of the CASH-MLP dataset [\cl{chen2026}{18}] kept one structure for each
set of composition attributes, which include Si-OH/Si.
In the present cells the seeded random proton placement lay
188--657~meV per cell above the configuration ground state.

The potentials can guide the hydrogen search but cannot decide it. The energy gains they predicted in the screens differed from
the DFT gains by about the energy that separates the two lowest configurations. In the last stage, MACE predicted a gain for a
rotation in 2v-c2, but in DFT the rotated structure relaxed back to its parent (Section 2.1). A screen with a potential should
therefore be followed by DFT for the energies and the elastic tensors.

The weights rest on the separation of time scales stated in Section 4.7. The second part of that separation, the equilibration
of the hydrogens, is an assumption. No energy barriers were computed. In a layer without molecular water, a proton may have no
easy path between exposed oxygens. If proton transfer is slow, the proton sets are quenched as well. Part of the
within-configuration differences discussed above then becomes physical spread.

A quenched distribution is not necessarily the random one. Multiplicity weights, which random removal gives, hold in three cases, when formation is
kinetic and random, when the freezing temperature $T_\mathrm{f}$ (Section 4.7) is
far above the energy differences between configurations, or when vacancies interact by less than $k_\mathrm{B}T$. Such weights are the
$T_\mathrm{f} \to \infty$ limit of Boltzmann weights over enumerated configurations [\cl{graucrespo2007}{5}]. The third case does not hold in the
present cell. The configurations of one formula lie 111--1035~meV per cell (4.3--40 $k_\mathrm{B}T$ at 300~K) above the lowest structure found
with two vacancies and 133--1429~meV with three. Pegado et al. [\cl{pegado2014}{26}] found energy differences of up to 10.0~kcal/mol (17 $k_\mathrm{B}T$ at
300~K) between arrangements with aluminium on the bridging sites of one tobermorite layer. Abdolhosseini Qomi et al. [\cl{qomi2014}{19}] found an almost constant harmonic free
energy at a given Ca/Si and concluded that their structures are equally probable, but their structures did not share a formula,
so the two results do not test the same statement. Part of the present gaps may come from the periodic vacancy pattern that the
2 × 1 × 1 cell imposes (see below); the energies of the larger cell were not computed with DFT. If the vacancy distribution formed
under thermodynamic control, it froze as a Boltzmann distribution near the formation temperature, which is lower for C-S-H
formed in paste than for tobermorite formed at 180--200~°C in autoclave processing [\cl{matsui2011}{33}].

The weights are therefore reported as a function of $T_\mathrm{f}$ from 300~K to infinity (Fig. 7). The two ends are limiting cases, not
bounds, because with two vacancies $\langle K\rangle$ does not change monotonically with $T_\mathrm{f}$ (Section 2.3). On configuration energies alone, a
vacancy distribution quenched near 453~K or below would give a spread smaller than the error of the best potential tested at
either vacancy content. The spread exceeds that error only for $T_\mathrm{f}$ above about 1200--1500~K with two vacancies and
500--600~K with three (Sections 2.3 and 2.6). With three vacancies the
small spread at low $T_\mathrm{f}$ holds for energies only, because the DFT vibrational free energies raise the spread at 300 and 453~K to 1.2--1.4~GPa (Table S6), above the 0.93~GPa of MACE (Section 2.6).

These weights are conditional on the states found, and the main risk is one-sided, because a missed lower hydrogen state can only lower
the energy of its configuration. Shifting the gap between the lowest configurations shows how large an error would change the
answer. With two vacancies, 2v-c4 overtakes 2v-c2 at 300~K only if the 2v-c4 − 2v-c2 gap is wrong by its whole size, and for gap shifts of ±150~meV $\langle K\rangle$ stays within 62.9--63.7~GPa (Section 2.3; Table S5). An undiscovered hydrogen arrangement could also change the modulus assigned to a configuration. With three vacancies, the cases with DFT harmonic weights in Section 2.6 favour 3v-c10 or 3v-c12, depending on the temperature and the proton states assumed.

Energies between configurations need denser Brillouin-zone sampling than energies within one configuration (Section 2.1). DFT
elastic constants of defect-free tobermorite have been computed at the Γ point [\cl{shahsavari2009}{34}]. For energies between
vacancy configurations of a cell with a 7.3~Å axis, the Γ point is not sufficient. The geometries and elastic tensors of this study are themselves Γ-point results; Section 2.5 gives the checks with the k-point mesh.

At both vacancy contents, the reference-case spread of $K$ and the same-structure error of the potentials are of the same order
(Sections 2.4 and 2.6; Fig. 11; Data S2 and S8). Over both vacancy contents and all four potentials, the ratio of the spread to the
bias-removed RMS error in $K$ lies between 0.6 and 3.5, so the spread does not exceed the same-structure error by a large factor. The
bias shifts all configurations alike and leaves the spread unchanged, but for ORB, MACE and BAM it is larger than the
configuration-dependent part of the error, and in $G$ and $E$ the biases of MACE and CSH-MLP exceed the spread at both vacancy
contents. Wang et al. [\cl{wang2025}{24}] judged absolute modulus changes at another composition, whereas the present ratios set the spread against the model error. With a classical force field at Ca/Si 1.65, Cui et al. [\cl{cui2026}{25}] found a standard deviation of $K$ of 2.5~GPa over nine configurations, of the size of the present spreads, without a model-error comparison.

These statistics are thin. The spread describes an enumerated set, but the errors rest on $n = 4$--14 structures, and some bootstrap intervals of the ratios span more than an order of magnitude (Table S2 and Data S8d). The comparison excludes the
structures in which a potential changed the hydrogen-bond network or failed the quality checks, which are the cases where it fails
most. Including those with a valid tensor changes the bias-removed RMS error at three vacancies from 2.10 to 2.05~GPa for ORB
($n = 12$) and from 4.18 to 5.16~GPa for CSH-MLP ($n = 11$); with two vacancies, CSH-MLP gives 2.66~GPa on six valid structures. On
its four accepted two-vacancy structures CSH-MLP orders $K$ as DFT does, but it places 2v-c4 below 2v-c2 in energy, and overestimates $K$ of the relaxed 2v-c4 structure (Table 2). Its training labels come from CP2K with a Gaussian basis at the Γ point (Section 4.5), so part of its bias may reflect the difference between that reference and the plane-wave reference used here, which may include the damping of D3. The publication does not state the damping function of its labels, and changing only the damping moved $K$ of the present reference by up to 3.9~GPa (Section 2.5). This does not explain the invalid tensors, the proton transfer or the changed hydrogen-bond networks.

The negative biases of ORB, MACE and BAM agree in sign with the softening reported for universal MLIPs [\cl{deng2025}{4}]. A bias common to all configurations does not cancel in an average, and its size may change with the cell size or the silicate chain lengths present. The 0.75~GPa lower $K$ of the 2v-c2 configuration ground state with the k-point mesh (Section 2.5) would shrink the negative errors of ORB, MACE and BAM on that structure by the same amount.

These errors combine three parts that the common-geometry evaluation separates (Section 4.5). At the DFT coordinates the stress response of ORB+D3 was close to DFT ($K$ +0.2 and $G$ 0.0~GPa on average, $n = 7$), so its errors arose from its own structures. Its relaxed cell lowered $K$ by 1.6~GPa, and its internal relaxation of the strained cells lowered $G$ and $E$ by 1.3 and 2.8~GPa. MACE+D3 was softer than DFT at the DFT coordinates themselves ($K$ −3.5, $G$ −2.8 and $E$ −6.7~GPa, $n = 8$), and more so with the atoms held at their affine positions ($E$ −15~GPa), so most of its error lies in its stress response, in the direction of the softening noted above. For CSH-MLP the parts had opposite signs in $K$, a softer relaxed cell (−4.7~GPa) against a stiffer internal relaxation and response (+2.0 and +2.1~GPa, $n = 4$), so its small mean error in $K$ came from cancellation, while all three parts lowered $G$ and $E$. BAM+D3 was softer than DFT in $K$ at the DFT coordinates (−1.40~GPa, $n = 8$), and its relaxed cell lowered $K$ by a further 0.9~GPa, whereas its errors in $G$ and $E$ came from its internal relaxation of the strained cells (−1.5 and −3.2~GPa), as for ORB. Potentials with errors of similar size can therefore err for different reasons, and an error measured only at each potential\textquotesingle s own structure does not show which part a refit would have to correct.

In the 2 × 1 × 1 cell the $b$ axis (7.3~Å) holds one chain repeat, so every vacancy pattern is a superlattice and each silicate chain
is either a dimer or unbroken. In the 236-atom cell, which contains pentamers, the spread of $K$ fell by 44~\% with ORB, 47~\%
with MACE and 54~\% with BAM (Section 2.7). This drop exceeds the 29~\% that averaging over two independently placed halves would give (factor $1/\sqrt{2}$), which
suggests that the superlattice adds spread in the small cell. Part of the drop may instead come from averaging the proton-placement noise, which is large with the seeded placement,
and CSH-MLP did not show the reduction. The size dependence of the DFT composition trend remains untested. The finding that the spread and the potential error are of the same
order holds for the 118- and 115-atom cells. How the per-structure errors scale in a larger cell was not computed; a bias common to
all configurations would not shrink with the spread.

Fig. 1 places on one GPa scale how far each modelling choice moves $K$, including composition, hydrogen placement, weighting, cell size, potential and DFT settings. Four reporting items follow from these results (Table 4). An equilibrium average needs one further check, because
a potential enters it twice, through the moduli and through the energies that set the weights; the starting structures, model-specific weights and tensor exclusions should be reported. The CSH-MLP result depends on both the selection and the stiffness of 2v-c4 (Table 2).

\FloatBarrier
\vspace{0.9em}{\small \textbf{Table 4.} Items to report in a configurational study of a defective silicate hydrate, with the evidence from this
study.\par}\vspace{0.2em}

\begin{longtable}[]{@{}
  >{\raggedright\arraybackslash}p{(\linewidth - 4\tabcolsep) * \real{0.3333}}
  >{\centering\arraybackslash}p{(\linewidth - 4\tabcolsep) * \real{0.3333}}
  >{\centering\arraybackslash}p{(\linewidth - 4\tabcolsep) * \real{0.3333}}@{}}
\toprule\noalign{}
\begin{minipage}[b]{\linewidth}\centering
Item
\end{minipage} & \begin{minipage}[b]{\linewidth}\centering
What to report
\end{minipage} & \begin{minipage}[b]{\linewidth}\centering
Evidence here
\end{minipage} \\
\midrule\noalign{}
\endhead
\bottomrule\noalign{}
\endlastfoot
Hydrogen placement & How the hydrogens were placed and searched (proton sets, silanol orientations, energy window, number of states relaxed with the reference method) & Silanol reorientation alone changed $K$ of one configuration by 7.2~GPa; the seeded random placement lay 188--657~meV per cell above the configuration ground state \\
Weights and cell size & Which degrees of freedom are treated as quenched; the weights or $T_\mathrm{f}$; that ± is a weighted standard deviation over configurations; the number of atoms and the vacancy superlattice of the cell & The two-vacancy spread is 1.76~GPa at $T_\mathrm{f} \to \infty$ and 0.22~GPa at $T_\mathrm{f} = 453$~K; the spread about halved in a 236-atom cell with three of four potentials \\
Potential error & Bias and bias-removed RMS error on the same defective structures, with $n$, the structures excluded and the error with them included, the error on the structure that dominates at low $T_\mathrm{f}$, and the average using the potential's energies and valid tensors after relaxation from the stated starting structures; for a fine-tuned potential, also the stress--strain response at fixed DFT geometries & Biases in $K$ up to −4.66~GPa; one structure set the bias-removed RMS error of MACE (2.75~GPa with it, 0.77~GPa without); computed end to end, CSH-MLP chose the wrong ground configuration (−1.00~GPa in $\langle K\rangle$) and overestimated the moduli it weighted, mainly that of 2v-c4 (+4.70~GPa), a net +3.70~GPa; after fine-tuning, MACE and CSH-MLP lost 35--54~\% of $K$ and $G$ with stress errors below 0.08~GPa (Section 2.8) \\
Energies between configurations & k-point sampling tested on the differences between configurations, not only within one & The k-point correction differed by up to 192~meV among five two-vacancy structures \\
\end{longtable}

Three results do not depend on the particular mineral. First, the spread of a property over configurations is defined by an ensemble, that is, which degrees of freedom are quenched, how they are weighted and in which cell. Here the weighting and the cell each moved the spread by an amount comparable to the potential error (Sections 2.3 and 2.7), and the hydrogen treatment moved single configurations by more than the spread (Section 2.2). A spread quoted without its ensemble cannot be compared with a potential error or with another study. Second, the potential error that matters for such an ensemble is the error on the same structures, split into a bias common to all configurations and a configuration-dependent part. The bias exceeded the configuration-dependent part for three of the four potentials, so a potential can misplace the mean while ordering the configurations correctly, and the split between geometry and stress response shows which part a refit has to correct. The C-S-H-specific potential was not more accurate on these structures than the universal ones (Section 2.4), so the same tests apply to both kinds. Third, hydrogens whose number is fixed by charge balance but whose positions are not are part of the structural model. Hydrous minerals, clays, layered double hydroxides and protonated oxides share this degree of freedom; whether it matters as much there as it does here was not tested.

The first vacancies move $K$ more than either the spread or the bias. Removing two of the eight bridging tetrahedra lowered $K$ from 77.8~GPa
(Ca/Si 0.83) to 65.06~GPa in the reference case (Ca/Si 0.91), and the third vacancy lowered it to 60.53~GPa (Ca/Si 0.95), falls of 12.7 and 17.2~GPa from the defect-free crystal. The second step, 4.5~GPa, is of the size of the larger potential errors. The size of the first fall depends on the reference. For the 2v-c2 configuration ground state it is 14.1~GPa with Becke--Johnson damping of D3 and 14.3~GPa with rVV10, but 9.7~GPa with zero damping (Section 2.5). In the $T_\mathrm{f} = 300$~K limiting case, $K$ is 63.68 and 63.77~GPa at the two vacancy contents, so it is
flat after the first step; with the DFT vibrational terms the three-vacancy value is 0.7~GPa lower (62.97~GPa). For no $T_\mathrm{f}$ does the modelled $K$ rise from two to three vacancies by more than 0.1~GPa. Geng et al. [\cl{geng2017}{11}], in
contrast, measured by high-pressure X-ray diffraction that $K$ of synthetic C-S-H rises from 58.3 to 77.2~GPa as Ca/Si rises from
0.8 to 1.3, while the mean silicate chain length falls from about 19 to about 2. Models with one structure per composition also
give a fall. A deep-potential MLIP study reported moduli that decrease from Ca/Si 1.1 to 1.7 [\cl{li2024}{13}], and PBE-D3 gave
71 and 55~GPa at Ca/Si 0.83 and 1.00 but 70~GPa at 1.10 [\cl{maul2026}{14}]. Along the composition path of the pyCSH generator, a force-field study averaging nine configurations per composition found $K$ rising with Ca/Si [\cl{cui2026}{25}], so the sign of a modelled trend can follow the composition path. The two quantities are themselves different, because Geng et al. fitted an equation of state to hydrostatic compression of a polycrystalline
sample, whereas $K$ here is the Hill average of a single-crystal tensor. This study does not resolve the difference. Here Ca/Si
rises only through the removal of bridging tetrahedra at a fixed calcium content, which is not the path of synthetic C-S-H. The
composition path and the weights should be stated before a modelled trend is compared with experiment.

The conclusions are limited by the system and the cell. Only tobermorite 9~Å, with no molecular water, was studied, at Ca/Si
0.83--0.95; only the bridging vacancies and the hydrogens were varied, and the calcium occupancy was fixed. The 236-atom cell was
computed with potentials only. In 11~Å and 14~Å tobermorite and in C-S-H, interlayer water adds many hydrogen degrees of freedom,
and the hydrogen effect found here may be larger or smaller there; this was not tested. How the atomistic terms compare with
variations of the packing density at the scale of the C-S-H gel is not addressed here.

The reference and the search have limits of their own. The hydrogen search proceeded in stages, the silanol orientations of 2v-c1 and 2v-c5 were searched in three stages after the other configurations (with PBE-D3 one stage-3 structure, (21, 86) sil-or3\_\allowbreak{}008, lies 24.5~meV above the 2v-c5 configuration ground state, $K = 68.12$~GPa),
and hydrogen-only dynamics at 500~K and 1500~K found one new proton state, 23.7~meV above the 3v-c3 configuration ground state with PBE-D3, and a strained cell of its elastic run relaxed into a second state, degenerate with that ground state, with $K$ 0.06~GPa higher (Supplementary Note 10). Configuration energies are k-point
single points on Γ-point geometries, and the elastic tensors in the statistics are Γ-point results; relaxing the seven lowest
structures with k-point sampling changed no order, k-point tensors were computed as checks on five defective structures
(Table S3(b)), and the cutoff and strain tests changed $K$ by at most 1.0~GPa (Section 2.5). The vibrational
terms are harmonic and at the Γ point, from DFT for the three lowest three-vacancy structures and the two lowest two-vacancy structures, with MACE terms or the assigned values of Section 4.8 for the remaining structures.

Checks at a higher level of theory were left for follow-up work, namely dispersion beyond pairwise D3 (many-body dispersion), hybrid
functionals, and correlated-wavefunction (DLPNO-CCSD(T)) and diffusion Monte Carlo energies for the gaps between the lowest
configurations, together with DFT in the 236-atom cell and nudged-elastic-band barriers for proton transfer and silanol rotation.

In defective tobermorite 9~Å at a fixed formula, the hydrogen arrangement changed $K$ of one configuration by more than the range across the two-vacancy configurations, and the spread across configurations (1.8 and 3.3~GPa with two and three vacancies) was of the same order as the same-structure error of four MLIPs (bias-removed RMS errors of 0.7--4.2~GPa, biases of 0.6--4.7~GPa in magnitude). The size of that spread depended on the vacancy weighting and on the cell, and the first vacancies moved $K$ more than either configuration or potential (77.8 to 65.1~GPa for two vacancies). A configurational spread is therefore meaningful only with its hydrogen treatment, weighting and cell size stated, and a potential should be tested on the same defective structures, bias included (Table 4).

\section{\texorpdfstring{4. Methods}{4. Methods}}\label{methods}

\subsection{\texorpdfstring{4.1 Structures}{4.1 Structures}}\label{structures}

Fig. 2 summarises the workflow, from the parent cell through vacancy configurations, proton states, elastic tensors, weighting and the comparison with the potentials.

The parent structure was tobermorite 9~Å refined by Merlino et al. [\cl{merlino2000}{30}] (Crystallography Open Database entry 9005447, which lists the site occupancies; Fig. 3a, b), with cell
content Ca₁₀Si₁₂O₃₆H₄ (62 atoms, Ca/Si = 0.83). Entry 0002329 of the American Mineralogist Crystal Structure Database was not used, because its file omits the occupancies and, expanded as written, places both members of the half-occupied Ca2 pair 0.59~Å from each other.
Partially occupied sites were reduced to round(occupancy × multiplicity) atoms,
chosen to maximise the minimum interatomic distance, with ties broken by the number of retained space-group operations and then by a fixed random seed. The Ca occupancy was therefore fixed to one choice, and only the
bridging-tetrahedron vacancies and the hydrogen positions were varied. Hydrogen atoms, which the refinement does not locate, were
placed geometrically on the hydroxyl oxygens (O--H = 0.97~Å, Si--O--H = 110--125°) as starting points for relaxation, at the position with the best score, which penalised close contacts with cations and other hydrogens and rewarded O···H acceptor distances of 1.7--2.1~Å.

Formal charge balance fixed the total number of hydrogens. Oxygen bond-valence sums supported the proposed hydroxyl sites [\cl{brown1985}{35}]. Neither check determines the hydroxyl orientations.

\subsection{\texorpdfstring{4.2 Vacancy configurations}{4.2 Vacancy configurations}}\label{vacancy-configurations}

Vacancies were created in a 2 × 1 × 1 supercell, which contains eight bridging silicate tetrahedra (Fig. 3). Silicate species are written
Q²\textsubscript{b} (bridging tetrahedron), Q²\textsubscript{p} (paired tetrahedron) and Q¹ (chain end), where the superscript counts the neighbouring tetrahedra. In
the site labels of Merlino et al. [\cl{merlino2000}{30}], the bridging tetrahedron is Si2. Removing it deleted Si2 and its two non-bridging oxygens
(O6 and the hydroxyl oxygen labelled O-H6 in COD entry 9005447, with its hydrogen). Two oxygens of the
neighbouring paired tetrahedra became exposed, O11 on Si3 (Si2--O 1.629~Å in the parent structure) and O1 on Si1 (1.666~Å). The
removed formal charge, $q = 4 - 2n_\mathrm{O} + n_\mathrm{H} = +1$, where $n_\mathrm{O} = 2$ and $n_\mathrm{H} = 1$ are the numbers of oxygen and hydrogen atoms removed with the silicon, was restored by protonating one exposed oxygen per vacancy (Si--O⁻ → Si--OH), so each
vacancy removes one neutral SiO₂ unit. Exposed oxygens are named by vacancy and site, for example V1-O11 and V2-O1.

All combinations of two and three vacancies among the eight bridging sites were enumerated (28 and 56 combinations).
Symmetry-equivalent combinations were merged by comparing the heavy-atom frameworks with the StructureMatcher of pymatgen
[\cl{ong2013}{36}], with a length tolerance of 0.2, a site tolerance of 0.3 and an angle tolerance of 5°. A configuration is one symmetry-distinct placement of the vacancies at fixed chemical
formula; its multiplicity $m_c$ is the number of combinations it represents. This gave eight configurations for two vacancies
(Ca₂₀Si₂₂O₆₈H₈, 118 atoms, Ca/Si = 0.91; labelled 2v-c0 to 2v-c7, multiplicities 4, 4, 4, 2, 4, 4, 4 and 2) and 14 for three vacancies
(Ca₂₀Si₂₁O₆₆H₈, 115 atoms, Ca/Si = 0.95; labelled 3v-c0 to 3v-c13, all with multiplicity 4). The prefix of a label gives the
number of vacancies, so 2v-c2 and 3v-c2 are different structures. A proton state is written as the atom indices of its protonated exposed oxygens, for example (24, 27), and a structure from the silanol search carries a tag such as sil-oc003 that names the search stage and candidate (tags defined in the Supplementary Information). Because all configurations of one set share the
chemical formula, their total energies can be compared directly. In the generated structures the protonated oxygens were drawn
with a fixed random seed; this starting assignment is called the seed-0 placement.

Because the $b$ axis of the supercell (7.3~Å) is the repeat of the silicate chain, each vacancy repeats along $b$, and the
configurations contain silicate dimers and unbroken chains only. A larger cell without this restriction was examined with the
potentials only (Section 4.10).

\subsection{\texorpdfstring{4.3 Proton states and lattice silanols}{4.3 Proton states and lattice silanols}}\label{proton-states-and-lattice-silanols}

Each starting two-vacancy cell has two hydrogens on exposed oxygens and six on lattice silanols, the Si--OH groups
of the surviving bridging tetrahedra. Each three-vacancy cell also holds eight hydrogens, three on exposed oxygens and five on
lattice silanols in the seeded placement. The split can change in the search, and some converged states carry three exposed protons
with two vacancies or four with three (Data S1 and S5; counts in Supplementary Note 3). A proton state
is one combination of protonated exposed oxygens and lattice-silanol orientations within a configuration; the orientation of a
silanol is given by the oxygen that accepts its hydrogen bond. The \emph{configuration ground state} is the lowest proton state found
for each configuration, selected by its Γ-point energy (Section 4.4). The configuration ground state of lowest 1 × 3 × 3 k-point
energy among all configurations of one formula is called the lowest structure found. Proton states were searched in two steps:
the exposed protons first, then the silanol orientations.

\textbf{Exposed protons.} With two vacancies, four oxygens are exposed and two are protonated, which gives six starting sets per
configuration, four with one proton per vacancy and two with both protons on one vacancy. With three vacancies, six oxygens are
exposed and three are protonated, which gives 20 starting sets per configuration. Symmetry-equivalent sets of one configuration were merged with the StructureMatcher applied to marker structures, in which each protonated exposed oxygen was replaced by F and the added hydrogen was removed, with tighter tolerances (0.02, 0.05 and 0.5°). The sets were first relaxed with ORB+D3 and
MACE+D3 (Section 4.5); with three vacancies, MACE+D3 relaxed only the 60 sets of 3v-c10, 3v-c11 and 3v-c12, the candidates for the lowest configuration in the earlier screens, to limit the computational cost. Protons moved during
relaxation, either between the two exposed oxygens of one vacancy or from an existing hydroxyl to a bare Si--O⁻, so each relaxed
structure was classified by its end state. An exposed oxygen counted as protonated if a hydrogen lay within 1.25~Å. In the converged PBE-D3 structures (110 structures, 880 hydrogens), O--H bonds were 0.98--1.10~Å long and the shortest distance from a hydrogen to an oxygen other than its donor was 1.36~Å, so this threshold separates covalent O--H bonds from hydrogen bonds (for hydrogen-bond geometry in crystals, see [\cl{steiner2002}{37}]). An end state
was selected for density functional theory (DFT) if either potential placed it within 150~meV per cell of the lowest state of the
same configuration. The window was applied within each configuration only, because the potentials deviated from DFT by several
hundred meV in the energy differences between configurations. The selected structures and the seed-0 placements were relaxed with
DFT (Section 4.4) and classified again by their end state. A relaxation counted as converged only if Quantum ESPRESSO reported ``bfgs converged'', and unconverged runs were restarted from their last geometry with the
BFGS history reset. The numbers of sets, runs and converged states are given in Supplementary Notes 1 and 3.

\textbf{Silanol orientation.} Some lattice silanols changed their hydrogen-bond acceptor during the DFT relaxations, so their orientation
was searched separately. For each hydrogen, the donor was its nearest oxygen and the current acceptor the nearest other oxygen within 2.6~Å. Each hydrogen was rotated about the Si--O axis of its donor oxygen in 5° steps, which keeps the O--H length
and the Si--O--H angle, and every oxygen approached within 2.4~Å was taken as an alternative acceptor. A rotated position was discarded if the hydrogen lay within 1.6~Å of another hydrogen, within 2.0~Å of Ca, or within 1.6~Å of an oxygen other than its donor and its new acceptor. Relaxed structures with the same donor and acceptor oxygens for all hydrogens (criteria of
Section 4.5) were merged, and a structure in which any donor had changed was treated as a proton transfer and excluded. Stage 1
rotated one hydrogen at a time. Stage 2 combined over different hydrogens the single rotations that lowered the energy by at least 20~meV with either potential. Stage 3 rotated one further hydrogen from the stage-2 minima of the two lowest two-vacancy configurations, 2v-c2 and 2v-c4.
The energy of a reoriented structure on the DFT scale was estimated to first order as the DFT energy of its parent state plus the gain
from the potential. A candidate for PBE-D3 relaxation had no proton transfer, a predicted gain of at least 20~meV and an estimated energy within 300~meV of the lowest estimate, with at most three per configuration and stage.

With two vacancies, stage 1 started from the DFT proton states within 600~meV of the lowest state then known, and all three stages used ORB+D3 and MACE+D3 (coverage in Section 2.1). The configuration ground states of 2v-c1 and 2v-c5 lay above this window and were screened later in the same way, including stage 3 (Supplementary Note 2). With three vacancies, the search started after the basin audit (Section 4.6) flagged the elastic run of the lowest state of 3v-c10, in
which one lattice silanol switched its acceptor in two strained cells, and the configuration was relaxed again from that
reoriented structure. Stage 1 then covered the six lowest configurations (450~meV window, ORB+D3 and MACE+D3), stage 2 used ORB+D3
only, and the other eight configurations were screened with ORB+D3 only. The numbers of screened structures and DFT candidates are
given in Supplementary Notes 2 and 3, and the outcomes in Sections 2.1 and 2.6.

The search therefore covers the exposed-proton sets, rotations of single hydrogens about their donor bond and combinations of
favourable rotations. A lower state that can be reached only by a collective rearrangement is not excluded; Section 4.9 describes a
test for such states.

\subsection{\texorpdfstring{4.4 DFT reference}{4.4 DFT reference}}\label{dft-reference}

DFT calculations used Quantum ESPRESSO 7.5 [\cl{giannozzi2009}{38},\cl{giannozzi2017}{39}] with the PBE functional
[\cl{perdew1996}{40}] and the D3 dispersion correction with Becke--Johnson damping and no three-body term
[\cl{grimme2010}{41},\cl{grimme2011}{42}], hereafter PBE-D3. Ultrasoft pseudopotentials from pslibrary 1.0.0
[\cl{dalcorso2014}{43}] were used with plane-wave cutoffs of 60~Ry for the wavefunctions and 480~Ry for the
charge density and with fixed occupations. Structures were relaxed and elastic constants computed at the Γ point. Variable-cell
relaxations (BFGS, target pressure zero) used thresholds of 0.1~kbar for pressure, 5 × 10⁻⁵~Ry/bohr (about 0.0013~eV/Å) for forces,
10⁻⁵~Ry per 100 atoms for energy and 10⁻¹⁰~Ry per atom for self-consistency, with a limit of 400 ionic steps. The defect-free cell and
the defective cells were treated with the same settings. A failed self-consistent cycle would have been repeated once with local Thomas--Fermi mixing (mixing factor ≤ 0.2, history 12, up to 300 iterations), but this fallback was never triggered. The seed-0 relaxations of 2v-c4 and 3v-c10 and 3v-c11 started from MACE+D3 geometries because their initial self-consistent cycle stalled. On the defect-free cell, relaxations from the experimental and from the MACE+D3 geometry agreed within 0.005~\% in volume, 0.003~\% in lattice parameters and 0.09~meV in energy.

The energy of a structure is the final self-consistent energy computed after the variable-cell relaxation, with the plane-wave basis
rebuilt for the relaxed cell. It differed from the last relaxation step by −18 to +22~meV per cell; this measures the effect of
rebuilding the basis on one step and is not an error bar on the energy differences between states.

\textbf{Energies within and between configurations.} A denser k-point grid shifted the energies of different configurations by different
amounts but changed the two within-configuration gaps of that test by at most 22~meV per cell (Supplementary Note 4). Within a configuration (proton
states, silanol stages), the Γ-point final self-consistent energies were therefore used. One late-found 3v-c3 state, 18.5~meV below sil-oc012 at the Γ point but 1.3~meV above it with the 1 × 3 × 3 grid, was treated as degenerate with it, and sil-oc012 was kept; where the sums over states include it, its weight uses the 1 × 3 × 3 energy (Supplementary Note 10). Between configurations, the energies were single points with a 1 × 3 × 3 Monkhorst--Pack grid (k-point spacing 0.3~Å⁻¹) on the Γ-relaxed geometries of
all 22 configuration ground states (8 with two vacancies, 14 with three) and five other two-vacancy structures from 2v-c1, 2v-c4 and 2v-c5 (Data S7a). The tests of this rule, of the grid density and of relaxation with the grid are given in Supplementary Note 4.

\textbf{Elastic constants, other numerical settings and functional.} The elastic tensors of the two
lowest structures found were also recomputed after relaxation with the 1 × 3 × 3 grid. The cutoffs, the pseudopotentials
(projector-augmented-wave pseudopotentials from pslibrary 1.0.0 and norm-conserving PseudoDojo pseudopotentials [\cl{vansetten2018}{44}]), the k-point grid and the strain amplitude were tested (Supplementary Note 4, Table S3). Single-point energies with
PBE, PBEsol, rVV10 and rev-vdW-DF2 (the vdW-DF2-B86R form) [\cl{perdew2008}{45}--\cl{hamada2014}{47}] on the
PBE-D3 geometries of 19 two-vacancy and 21 three-vacancy structures known at the time (Γ point; Data S4(a, b)) and of the three lowest two-vacancy and four lowest three-vacancy configuration ground states (1 × 3 × 3 grid; Data S7c), and relaxations of the 2v-c2 and 2v-c4 configuration ground states with rev-vdW-DF2 (Γ point, an earlier 2v-c4 structure) and rVV10
(1 × 3 × 3 grid), both without D3, tested the dependence on the exchange-correlation functional (Supplementary Note 5). The elastic tensors of the defect-free cell and of the 2v-c2 and 3v-c10 configuration ground states were recomputed with rVV10 and with PBE-D3 using zero damping [\cl{grimme2010}{41}], each after a new variable-cell relaxation from the PBE-D3 structure, with the Γ point, the cutoffs above and a strain amplitude $\delta = 0.25$~\% (Section 4.6).

Calculations ran on the UNIST Supercomputing Center cluster (48 cores per job) and on desktop computers (6 cores); the 2v-c2 state (24, 27),
relaxed on 6 and 48 cores, reached the same end state on both, with energies within 0.07~meV per cell and volumes within 0.02~Å³.

\subsection{\texorpdfstring{4.5 Interatomic potentials and same-structure comparison}{4.5 Interatomic potentials and same-structure comparison}}\label{interatomic-potentials-and-same-structure-comparison}

Four machine-learning interatomic potentials (MLIPs) were tested. MACE-MP-0 (medium) [\cl{batatia2025}{1}] and ORB v3
(model \texttt{orb\_\allowbreak{}v3\_\allowbreak{}conservative\_\allowbreak{}inf\_\allowbreak{}omat}) [\cl{rhodes2025}{2}] are universal potentials trained on PBE and PBE+$U$ data without a
dispersion term, the MPtrj set for MACE-MP-0 [\cl{deng2023}{48}] and the OMat24 set for ORB v3 [\cl{barrosoluque2024}{49}]. The D3 correction of the DFT reference was added to both with one implementation and one parameter set (torch-dftd,
PBE parameters, Becke--Johnson damping, cutoff 40~bohr); they are written MACE+D3 and ORB+D3. BAM-V2-Athena-OAM, a Bayesian equivariant potential of the RACE family [\cl{willow2026}{3}] released with a model trained on PBE and PBE+$U$ data (OMat24, MPtrj and sAlex; [\cl{deng2023}{48},\cl{barrosoluque2024}{49}]), was run through its PyTorch inference port in double precision with the same D3 term (BAM+D3); its predicted uncertainties were not used. CSH-MLP [\cl{li2026}{15}] is a DeePMD potential
trained on C-S-H structures with PBE-D3 labels computed with CP2K (Gaussian DZVP basis, GTH pseudopotentials, Γ point) and was used without an added correction. MACE-MP-0 (medium) and the D3 correction (torch-dftd) were run in double precision. ORB v3 was run at the \texttt{float32-highest} setting, because the default precision changed $G$ by −1.3 to −2.5~\% in a validation run. CSH-MLP was evaluated with DeePMD-kit 3.2.0 and PyTorch 2.12.0. BAM-V2-Athena-OAM was run with the BAM\_\allowbreak{}V2 code at commit e669c2f, with PyTorch 2.15.0, ASE 3.30.0 and torch-dftd 0.5.3; the elastic tensor of one structure computed on the workstation and on the CPU cluster agreed exactly. Other versions were ASE 3.29.0, mace-torch 0.3.16, orb-models 0.5.5 and torch-dftd 0.5.3, with PyTorch 2.14.0 on the CPU workstation (macOS) and PyTorch 2.14.1 with CUDA 13.0 on the GPU workstation.

With each potential, a structure was relaxed in two stages, a fixed-cell FIRE minimisation [\cl{bitzek2006}{50}] to a maximum force of 0.3~eV/Å, then a joint relaxation of cell and atomic positions (BFGS) to 0.005~eV/Å.

The potential error was computed on the same structures as the reference. Each potential was relaxed starting from the final DFT
cell and positions of every configuration ground state, and its elastic tensor was computed (Section 4.6). The hydrogen-bond network
was then compared with that of the DFT structure. For every hydrogen, the donor was the nearest oxygen within 1.25~Å and the acceptor
was the nearest other oxygen within 2.6~Å, if any. With three vacancies, the list of Si--O bonds also had to be unchanged; it was kept
in all 56 relaxations. A structure entered the error statistics only if it was a configuration ground state, its tensor passed the
quality checks of Section 4.6, and every hydrogen kept its donor and its acceptor. This left the following sets, with $n$ the number of accepted structures.

\begin{itemize}
\tightlist
\item
  Two vacancies. ORB+D3, $n = 7$ (2v-c0 excluded, asymmetric tensor); MACE+D3, $n = 8$; BAM+D3, $n = 8$; CSH-MLP, $n = 4$ (2v-c2 and 2v-c3 invalid tensors; 2v-c0 and
  2v-c4 one hydrogen bond changed).
\item
  Three vacancies. ORB+D3, $n = 11$ (3v-c1 and 3v-c12 invalid; 3v-c2 one hydrogen bond changed); MACE+D3, $n = 14$; BAM+D3, $n = 14$; CSH-MLP, $n = 7$ (3v-c0, 3v-c3 and
  3v-c11 invalid; 3v-c1 proton transfer; 3v-c2, 3v-c5 and 3v-c12 hydrogen-bond network changed).
\end{itemize}

With all four potentials, the same procedure was applied to several structures that are not configuration ground states (states before the silanol search and
two other 2v-c2 states), which were used only for differences within a configuration (Data S2). The effect of the exclusion rules on the error statistics is reported in the Discussion and in Table S2, Data S2 and Data S8.

The same-structure error combines the structure that a potential predicts and its stress response at a given structure. To separate them, the stresses of the thirteen DFT structures of every elastic calculation (the reference and the twelve strained cells) were also evaluated with each potential. Evaluated without relaxation at the DFT relaxed-ion positions, they give the response part. Evaluated after the potential relaxed the atoms inside the strained DFT cells, they give in addition the internal-relaxation part, and the remainder of the error is the cell part, which comes from the potential\textquotesingle s own relaxed cell. The clamped-ion stresses at the affinely strained positions were evaluated as well. The results are given in Data S10.

\subsection{\texorpdfstring{4.6 Elastic constants and quality checks}{4.6 Elastic constants and quality checks}}\label{elastic-constants-and-quality-checks}

Elastic constants were obtained from finite differences of stress. The relaxed cell and atomic positions were deformed by
the deformation gradient $\symbfsfup{F} = \symbfsfup{I} \pm \symbfsfup{\varepsilon}_j$ for each of the six Voigt strain components $j$, where $\symbfsfup{I}$ is the identity tensor and $\symbfsfup{\varepsilon}_j$ the strain tensor with only component $j$ non-zero, with strain amplitude $\delta = 0.25$~\% (engineering shear strain $\gamma = \delta$). Atomic
positions were relaxed at fixed cell, and $C_{ij} = [\sigma_i(+\delta_j) - \sigma_i(-\delta_j)]/(2\delta_j)$, where $\sigma_i$ is the Voigt stress component $i$ in the cell strained by $\pm\delta_j$ in component $j$. Bulk ($K$), shear ($G$) and Young\textquotesingle s ($E$) moduli are
Voigt--Reuss--Hill averages [\cl{hill1952}{51}] of the symmetrised tensor. Linear compressibilities are $\beta_i = \sum_j S_{ij}$
($j = 1, 2, 3$), with $\symbfsfup{S}$ the inverse of the symmetrised tensor.

For the potentials, positions in the strained cells were relaxed to 0.001~eV/Å, and the tensor was also computed at $\delta = 0.125$~\%.
The strain amplitude and the force threshold were fixed by a convergence study on cells of 62, 118 and 242 atoms. With 0.005~eV/Å in the strained cells and $\delta = 0.5$~\%, incomplete relaxation made the structures 1.2--3~\% too stiff. With 0.001~eV/Å, $K$ agreed within 0.7~\% between $\delta = 0.125$~\% and 0.5~\% for 118-atom cells, but in a 242-atom cell $\delta = 0.5$~\% lowered $K$ by 9~\% because a soft interlayer mode switched to another arrangement. A tensor was accepted if (i) all its eigenvalues were positive (Born stability), (ii) $\max\lvert C_{ij} - C_{ji}\rvert$ was below 10~GPa,
(iii) $K$ and $G$ at the two strain amplitudes agreed within 10~\%, and (iv) all relaxations converged. These thresholds separate ordinary configurations (asymmetry 1.4--4.4~GPa, differences of at most 2~\%) from a configuration with a soft interlayer shear mode (asymmetry 21--28~GPa, 67~\% difference in $G$).

For DFT, the twelve strained cells were relaxed with the thresholds of Section 4.4 at $\delta = 0.25$~\%; one tensor (2v-c2
sil-oc003) was repeated at $\delta = 0.5$~\% (Section 2.5). A DFT tensor was accepted if it was Born stable, all thirteen relaxations converged and the strained cells showed no sign of leaving the energy basin of the reference structure. The last condition is needed because a strained cell can relax into a different local minimum, for example by reorienting a hydroxyl group, without any error message. In this basin audit, the energy lowerings during relaxation at $+\delta$ and $-\delta$ were compared for each strain component, and a difference above 2~meV per cell, or an unconverged reference relaxation, flagged the run. The audit cannot detect a change of basin that lowers the energy equally at both strain signs. No asymmetry threshold was applied to DFT. Of the 29 two-vacancy tensors computed with the reference settings, 27 passed; the 2v-c1 and 2v-c7 seed-0 runs were excluded. Supplementary Note 6 describes the exclusions, including the original 3v-c10 tensor.

\subsection{\texorpdfstring{4.7 Weighting of configurations and proton states}{4.7 Weighting of configurations and proton states}}\label{weighting-of-configurations-and-proton-states}

The two kinds of disorder change on different time scales. A vacancy can move only if Si--O bonds break, so the vacancy positions are set when the silicate chains form and are treated as quenched, so that they keep the distribution in which they formed. Proton positions and silanol orientations change by O--H rotation or proton transfer and are treated as annealed, that is, in equilibrium at 300~K. No barriers were computed for these processes, so proton equilibration at 300~K is an assumption.

With two vacancies, each configuration uses a 300~K proton average. With three, each uses the tensor of its lowest proton state found. The two-vacancy average weights the proton states $s$ that have a valid tensor by $\exp(-\Delta E_s/k_\mathrm{B}T)$ at $T = 300$~K, where $\Delta E_s$ is the Γ-point energy of state $s$ above the configuration ground state. The states without a tensor would hold at most 1.8~\% of the weight of a configuration. Each tensor is the static response of one hydrogen arrangement, so the average assumes that the populations of the arrangements stay fixed during the strain. Supplementary Note 7 tests alternative vacancy weights that sum the known proton states of every two-vacancy configuration and of the three-vacancy configurations 3v-c10, 3v-c12 and 3v-c3.

The distribution in which the vacancies were quenched is not known. It was modelled as a Boltzmann distribution at a freezing
temperature $T_\mathrm{f}$, the last temperature at which the vacancy distribution was in equilibrium:
$w_c \propto m_c \exp(-\Delta E_c/k_\mathrm{B}T_\mathrm{f})$, where $\Delta E_c$ is the 1 × 3 × 3 energy of the configuration ground state of $c$ above the lowest one
(Section 4.4). The configuration distribution is thus set by the ground-state energies only; the partition function of the proton
states within each configuration and vibrational terms were not included in $w_c$. $T_\mathrm{f}$ was varied from 300 to 10\,000~K and $T_\mathrm{f} \to \infty$ (grid in
Data S9). The value 453~K (180~°C) lies in the 180--200~°C range typical of the
autoclave processing in which tobermorite forms [\cl{matsui2011}{33}]. Fig. 4 shows the weights of both vacancy contents at $T_\mathrm{f} \to \infty$, 453~K and 300~K. The effective number of
configurations is $n_\mathrm{eff} = 1/(\sum_c w_c^2)$.

The \emph{reference case} is $T_\mathrm{f} \to \infty$ with the configuration moduli defined above. In this case the configurations
are weighted by their multiplicities only, as for a random removal of bridging tetrahedra, which is how structure generators build
C-S-H models (for example, [\cl{qomi2014}{19}]). Two limiting cases are also reported, $T_\mathrm{f} \to \infty$ and $T_\mathrm{f} = 300$~K, at which the vacancy distribution is
also weighted at 300~K through the configuration ground states. The 300~K case is not full equilibrium, because the multiplicities
of proton states, the vibrational terms in the outer weights and the calcium occupancy are not included.

To show how the result at $T_\mathrm{f} = 300$~K depends on errors in the configuration energies, a tipping-point analysis was made. The 1 × 3 × 3
energy of each of the two next-lowest configurations was shifted, one at a time, by $\delta_E$ from −150 to +150~meV in steps of 5~meV, and the
weight of the lowest configuration and $\langle K\rangle$ were recomputed at $T_\mathrm{f} = 300$~K without vibrational terms (Supplementary Note 9, Table S5).

\subsection{\texorpdfstring{4.8 Vibrational free energy}{4.8 Vibrational free energy}}\label{vibrational-free-energy}

Harmonic vibrational free energies were computed at the Γ point of the supercell as
$F_\mathrm{vib}(T) = \sum_i [\hbar\omega_i/2 + k_\mathrm{B}T \ln(1 - \exp(-\hbar\omega_i/k_\mathrm{B}T))]$, where $\omega_i$ is the angular frequency of mode $i$, summed over all modes except the three acoustic modes. Force constants
were obtained with MACE+D3 for 13 two-vacancy structures (the eight configuration ground states known at the time, which for 2v-c1 and 2v-c5 are the former parents, and five other states; Data S3) and the five lowest three-vacancy configuration ground states (3v-c10, 3v-c12, 3v-c3, 3v-c1 and 3v-c2), and by
PBE-D3 finite displacements for the five structures that decide the weights at $T_\mathrm{f} = 300$~K (2v-c2 sil-oc003 and 2v-c4 sil-or3\_\allowbreak{}007;
3v-c10 sil-oc000, 3v-c12 sil-oc003 and 3v-c3 sil-oc012). With MACE+D3, positions were relaxed at fixed cell to 0.002~eV/Å from the final DFT geometry, and force constants were obtained by central differences with displacements of 0.01~Å. With PBE-D3, every atom of the Γ-point final structure, which was not relaxed again, was displaced by ±0.01~Å along $x$, $y$ and $z$ ($6N$ self-consistent calculations for $N$ atoms, 690 for $N = 115$ and 708 for $N = 118$), with the settings of Section 4.4 except a self-consistency threshold of 10⁻¹¹ Ry per atom and no stress calculation. $F_\mathrm{vib}$ was evaluated at 300 and 453~K. With two vacancies, states without a calculation take the correction of the reference state of their configuration. The vibrational correction $\Delta F_\mathrm{vib}$, the difference in $F_\mathrm{vib}$ from the lowest structure found, was scaled by 0.5 and 1.5 as a sensitivity test. Supplementary Note 7 gives the mode checks and the resulting weights. For comparisons between configurations, $F_c = E_c + \Delta F_{\mathrm{vib},c}$ was formed with the 1 × 3 × 3 energy $E_c$.
The weights with this term are reported next to the $T_\mathrm{f}$ analysis, not inside it. Both estimates neglect anharmonic motion such as
hydroxyl rotation.

\subsection{\texorpdfstring{4.9 Convergence test of the hydrogen search}{4.9 Convergence test of the hydrogen search}}\label{convergence-test-of-the-hydrogen-search}

Whether the search of Section 4.3 missed a lower proton state was tested with hydrogen-only Langevin dynamics with ORB+D3, with the cell and all atoms except hydrogen fixed at the DFT structure.
The dynamics (constant volume, 500~K, time step 0.5~fs, friction 0.01~fs⁻¹, 0.5~ps equilibration, 6~ps production, seed 0) was run on 23 structures, the eight two-vacancy configuration ground states known at the time, 2v-c4 sil-oc000 and the 14 three-vacancy configuration ground states. Snapshots every 0.2~ps (30 per structure) were quenched (hydrogens relaxed with FIRE to 0.02~eV/Å) and labelled by the donor and acceptor oxygens of every hydrogen (acceptor within 2.5~Å). The six lowest distinct labels were relaxed with all atoms at fixed cell (0.005~eV/Å) and compared with the starting structure relaxed with the same potential. A new label within 150~meV of the reference, a margin that covers the ORB gain errors of Data S6, qualified for PBE-D3 relaxation. A second run at 1500~K (0.1~ps equilibration, 2~ps production) covered the configuration ground states of the eight two-vacancy configurations and of 3v-c10, 3v-c12 and 3v-c3. The test is one-sided, because states behind barriers that are not crossed within the simulated time (6.5~ps at 500~K, 2.1~ps at 1500~K) are not found.

\subsection{\texorpdfstring{4.10 Cell-size check}{4.10 Cell-size check}}\label{cell-size-check}

Because the 2 × 1 × 1 cell repeats every vacancy along $b$ (Section 4.2), the spread over its configurations may depend on the cell. A 2 × 2 × 1 supercell
with four vacancies (236 atoms) has the same composition and vacancy density and contains pentamers. Of its 1820 vacancy combinations,
120 were drawn at random (seed 0), which reduced to 94 unique configurations. The multiplicity of each unique configuration is its number of duplicates among the 120 drawn combinations. A subset of 30 of these configurations (seed 0) was
evaluated with ORB+D3, MACE+D3, BAM+D3 and CSH-MLP and is used in the main text; the full set of 94 was evaluated with ORB+D3 and CSH-MLP
(Supplementary Note 8, Table S4). In both cells the hydrogens were in the seed-0 placement and only the potentials were used, so the spreads were
compared between the two cells within each potential, and not with the DFT spreads.

\subsection{\texorpdfstring{4.11 Metrics}{4.11 Metrics}}\label{metrics}

The spread of a property is the weighted standard deviation, over the configurations of one chemical formula, of the configuration
values defined in Section 4.7, with weights $w_c$ (multiplicities in the reference case, $T_\mathrm{f}$-dependent weights otherwise). Results are
written as mean ± spread. The ± is a spread, the width of the distribution over configurations; it is not an uncertainty of the mean
and not a measurement error. The potential error of a structure is the value from a potential minus the PBE-D3 value on the same
structure (Section 4.5). Over the accepted structures, the error was summarised by its bias (mean signed error) and its bias-removed
root-mean-square (RMS) error, and by the mean absolute error and the Spearman rank correlation
with DFT. The bias shifts all configurations equally; the bias-removed part changes the differences between configurations and is
compared with the spread. Error statistics weight each configuration equally, whereas spreads use the weights $w_c$. When a potential
lacked accepted structures for some configurations, the DFT spread was recomputed on the same subset. For the 300~K own-weight comparison, each potential relaxed one DFT starting structure per configuration. Its energies set the weights. Structures with changed hydrogen bonds could enter if their tensors were valid. The weights were renormalised over valid tensors. The DFT reference used the lowest-state tensors of all configurations (Table 2).

Intervals for ratios of spreads and errors are 95~\% percentile bootstrap intervals, obtained by resampling the configurations with
replacement (10\,000 resamples, seed 20261123). With at most 14 configurations, which are a full enumeration of one cell and not
a random sample, these intervals are wide and describe the variation within this cell only. A rank correlation that is not
distinguishable from zero is described as giving no evidence of correlation, with its $n$. Energy differences are given per cell and in
units of $k_\mathrm{B}T$ at 300~K (25.85~meV).

\subsection{\texorpdfstring{4.12 Fine-tuning}{4.12 Fine-tuning}}\label{fine-tuning}

The four potentials were fine-tuned on PBE-D3 frames of this system and tested on structures that were not trained on. The frames were ionic steps of the relaxations of Section 4.4, namely the variable-cell relaxation of each structure and the fixed-cell relaxations of its twelve cells strained by ±0.25~\%, with all clamped-ion and final frames kept and the other steps thinned to every fifth. The training set held 3,687 frames from 42 calculations of the defect-free cell and seven two-vacancy configurations. Configuration 2v-c6, drawn at random (seed 0), formed the validation set (253 frames), and the 5,180 frames of all 67 three-vacancy calculations formed the test set, so the test configurations and their formula were absent from training. A second round added PBE-D3 single points of affinely strained, clamped-ion cells of the defect-free cell and the eight two-vacancy configuration ground states, with the six Voigt components at ±1~\% and ±2~\% and isotropic strains of ±1~\% and ±2~\% (28 cells per structure, 224 training and 28 validation frames). For every structure, the clamped-ion Voigt moduli $K_\mathrm{V}$ and $G_\mathrm{V}$ from ±1~\% and ±2~\% agreed within 0.5~\%.

BAM, MACE and ORB were trained on PBE labels, with the D3 term added at run time as for the released models, and CSH-MLP on PBE-D3 labels. A per-element energy shift, fitted by least squares on the final training frames, was removed from the labels. All parameters of BAM, MACE and ORB were trained from the released models for 50 epochs. CSH-MLP was trained with DeePMD-kit from its released frozen model, in which the descriptor enters as a constant, so only its fitting network was trained, for the same 50 epochs. The checkpoint with the lowest validation score of each code was kept, and no choice was based on the test frames. Each code ran with its own loss and optimiser. BAM used a Huber loss with weights 1, 1 and 1 on energy, forces and stress and the SOAP optimiser (learning rate 10⁻³). MACE used weights 1, 1 and 1 and Adam (learning rate 10⁻²). ORB used its default loss and Adam with a one-cycle schedule. CSH-MLP used prefactors decaying from 0.2 to 1, 100 to 1 and 0.2 to 1 for energy, force and virial, with a learning rate from 10⁻⁴ to 10⁻⁶. Two settings were changed on validation data before the final runs. The MACE force weight was lowered from the code default of 100 to 1, because the default raised the validation force error, and the ORB learning rate was scaled to the batch of three frames (9 × 10⁻⁶), because the default rate diverged. One seed was run per potential, on one GPU each.

The fine-tuned potentials were tested in two ways. The errors on the test frames are root-mean-square (RMS) errors of the forces over all components, of the stress over the nine Cartesian components, and of the energy per atom after removing its mean over the test frames, because the training set fixes the energy of the three-vacancy formula only up to a constant. The released potentials were scored in the same way on every tenth test frame (518 frames); for CSH-MLP this subset changed the errors by at most 2~\% against the full set. The stress--strain response was evaluated at the DFT geometries, without relaxation by the potential, on the reference cell and the twelve relaxed-ion strained cells (±0.25~\%) of each of the 14 three-vacancy configuration ground states. The ratios of the Voigt moduli $K_\mathrm{V}$ and $G_\mathrm{V}$ of the potential to those of DFT were averaged over the 14 structures. BAM, MACE and ORB were compared with the PBE labels without D3, because the D3 term is not changed by fine-tuning, and CSH-MLP with the PBE-D3 labels. The relaxation by the fine-tuned potentials and the same-structure statistics of Section 4.5 were not repeated.

\subsection{\texorpdfstring{4.13 Use of AI-assisted tools}{4.13 Use of AI-assisted tools}}\label{use-of-ai-assisted-tools}

Anthropic Claude was used to edit the language of the manuscript and to assist with the development of the analysis code. The authors reviewed and edited all content and take full responsibility for it.

\section{\texorpdfstring{Data availability}{Data availability}}\label{data-availability-supp}

The structures, the configuration and proton-state indices with their multiplicities, and the DFT and potential outputs are available from the corresponding author upon reasonable request until publication. During peer review, the data underlying every figure and table are provided to the editors and referees as Supplementary Data. On publication, all data will be made public on Zenodo (https://doi.org/10.5281/zenodo.24758319) under CC BY 4.0.

\section{\texorpdfstring{Code availability}{Code availability}}\label{code-availability-supp}

The analysis and workflow scripts are provided to the editors and referees as Supplementary Software and will be released under the GNU General Public License v3.0 or later (GPL-3.0-or-later) at https://github.com/stellies/tobermorite9A-configurational-spread, with an archived copy on Zenodo, on publication. Every random choice uses a recorded seed.

\section{\texorpdfstring{Acknowledgements}{Acknowledgements}}\label{acknowledgements}

S.C. acknowledges the support of the Basic Science Research Program through the National Research Foundation of Korea (NRF) funded by the Ministry of Education (MOE) (Grant No. RS-2024-00461041) and by the Ministry of Science and ICT (MSIT) (Grant No. RS-2026-25518856). D.C.Y. acknowledges the support through the NRF by the MSIT (Grant No. RS-2026-25576504). C.W.M. acknowledges the support through the NRF by the MSIT (Grant No. RS-2026-25501632). We also thank the supercomputing resources of the UNIST Supercomputing Center.

\section{\texorpdfstring{Author contributions}{Author contributions}}\label{author-contributions}

\textbf{S.C.:} Conceptualization, Methodology, Software, Formal analysis, Investigation, Data curation, Visualization, Writing -- original draft, Funding acquisition. \textbf{D.C.Y.:} Methodology, Software, Formal analysis, Validation, Writing -- review \& editing. \textbf{H.G.P.:} Software, Investigation, Writing -- review \& editing. \textbf{S.Y.:} Validation, Writing -- review \& editing. \textbf{C.W.M.:} Methodology, Software, Validation, Writing -- review \& editing. \textbf{J.E.O.:} Supervision, Resources, Writing -- review \& editing.

\section{\texorpdfstring{Competing interests}{Competing interests}}\label{competing-interests}

The authors declare no competing interests.

\section{References}
{\small\setlength{\parskip}{0.25em}
\hypertarget{ref:batatia2025}{}\hangindent=2em\hangafter=1 \makebox[2em][l]{[1]}I. Batatia, P. Benner, Y. Chiang, et al., A foundation model for atomistic materials chemistry, J. Chem. Phys. 163 (2025) 184110. \url{https://doi.org/10.1063/5.0297006}\par
\hypertarget{ref:rhodes2025}{}\hangindent=2em\hangafter=1 \makebox[2em][l]{[2]}B. Rhodes, S. Vandenhaute, V. Šimkus, et al., Orb-v3: atomistic simulation at scale, arXiv:2504.06231 (2025). \url{https://doi.org/10.48550/arXiv.2504.06231}\par
\hypertarget{ref:willow2026}{}\hangindent=2em\hangafter=1 \makebox[2em][l]{[3]}S.Y. Willow, T.H. Park, G.B. Sim, S.W. Moon, S.K. Min, S. Seo, J. Kim, D.C. Yang, H.W. Kim, J. Lee, C.W. Myung, Bayesian equivariant interatomic potential with iterative restratification of many-body message passing, npj Comput. Mater. 12 (2026) 403. \url{https://doi.org/10.1038/s41524-026-02258-9}\par
\hypertarget{ref:deng2025}{}\hangindent=2em\hangafter=1 \makebox[2em][l]{[4]}B. Deng, Y. Choi, P. Zhong, J. Riebesell, S. Anand, Z. Li, K. Jun, K.A. Persson, G. Ceder, Systematic softening in universal machine learning interatomic potentials, npj Comput. Mater. 11 (2025) 9. \url{https://doi.org/10.1038/s41524-024-01500-6}\par
\hypertarget{ref:graucrespo2007}{}\hangindent=2em\hangafter=1 \makebox[2em][l]{[5]}R. Grau-Crespo, S. Hamad, C.R.A. Catlow, N.H. de Leeuw, Symmetry-adapted configurational modelling of fractional site occupancy in solids, J. Phys.: Condens. Matter 19 (2007) 256201. \url{https://doi.org/10.1088/0953-8984/19/25/256201}\par
\hypertarget{ref:taylor1986}{}\hangindent=2em\hangafter=1 \makebox[2em][l]{[6]}H.F.W. Taylor, Proposed structure for calcium silicate hydrate gel, J. Am. Ceram. Soc. 69 (1986) 464–467. \url{https://doi.org/10.1111/j.1151-2916.1986.tb07446.x}\par
\hypertarget{ref:allen2007}{}\hangindent=2em\hangafter=1 \makebox[2em][l]{[7]}A.J. Allen, J.J. Thomas, H.M. Jennings, Composition and density of nanoscale calcium–silicate–hydrate in cement, Nat. Mater. 6 (2007) 311–316. \url{https://doi.org/10.1038/nmat1871}\par
\hypertarget{ref:grangeon2013}{}\hangindent=2em\hangafter=1 \makebox[2em][l]{[8]}S. Grangeon, F. Claret, Y. Linard, C. Chiaberge, X-ray diffraction: a powerful tool to probe and understand the structure of nanocrystalline calcium silicate hydrates, Acta Crystallogr. B 69 (2013) 465–473. \url{https://doi.org/10.1107/S2052519213021155}\par
\hypertarget{ref:kunhimohamed2018}{}\hangindent=2em\hangafter=1 \makebox[2em][l]{[9]}A. Kunhi Mohamed, S.C. Parker, P. Bowen, S. Galmarini, An atomistic building block description of C-S-H – Towards a realistic C-S-H model, Cem. Concr. Res. 107 (2018) 221–235. \url{https://doi.org/10.1016/j.cemconres.2018.01.007}\par
\hypertarget{ref:richardson2008}{}\hangindent=2em\hangafter=1 \makebox[2em][l]{[10]}I.G. Richardson, The calcium silicate hydrates, Cem. Concr. Res. 38 (2008) 137–158. \url{https://doi.org/10.1016/j.cemconres.2007.11.005}\par
\hypertarget{ref:geng2017}{}\hangindent=2em\hangafter=1 \makebox[2em][l]{[11]}G. Geng, R.J. Myers, M.J. Abdolhosseini Qomi, P.J.M. Monteiro, Densification of the interlayer spacing governs the nanomechanical properties of calcium-silicate-hydrate, Sci. Rep. 7 (2017) 10986. \url{https://doi.org/10.1038/s41598-017-11146-8}\par
\hypertarget{ref:pellenq2009}{}\hangindent=2em\hangafter=1 \makebox[2em][l]{[12]}R.J.-M. Pellenq, A. Kushima, R. Shahsavari, K.J. Van Vliet, M.J. Buehler, S. Yip, F.-J. Ulm, A realistic molecular model of cement hydrates, Proc. Natl. Acad. Sci. U.S.A. 106 (2009) 16102–16107. \url{https://doi.org/10.1073/pnas.0902180106}\par
\hypertarget{ref:li2024}{}\hangindent=2em\hangafter=1 \makebox[2em][l]{[13]}W. Li, C. Xiong, Y. Zhou, W. Chen, Y. Zheng, W. Lin, J. Xing, Insights on the mechanical properties and failure mechanisms of calcium silicate hydrates based on deep-learning potential molecular dynamics, Cem. Concr. Res. 186 (2024) 107690. \url{https://doi.org/10.1016/j.cemconres.2024.107690}\par
\hypertarget{ref:maul2026}{}\hangindent=2em\hangafter=1 \makebox[2em][l]{[14]}J. Maul, D. Mitoli, A. Erba, R.P.S. Dutra, Atomistic insights on the elasticity and Raman spectra of C-S-H from quantum-mechanical simulations, J. Am. Ceram. Soc. 109 (2026) e70399. \url{https://doi.org/10.1111/jace.70399}\par
\hypertarget{ref:li2026}{}\hangindent=2em\hangafter=1 \makebox[2em][l]{[15]}Y. Li, C. Chen, R.J.-M. Pellenq, Z. Li, J. Liu, Machine learning potential for calcium silicate hydrates with broad compositional and structural diversity, Adv. Sci. (2026) e77942. \url{https://doi.org/10.1002/advs.77942}\par
\hypertarget{ref:casar2024}{}\hangindent=2em\hangafter=1 \makebox[2em][l]{[16]}Z. Casar, J. López-Zorrilla, H. Manzano, E. Duque-Redondo, A. Kunhi Mohamed, K. Scrivener, P. Bowen, pyCSH: Automated atomic-level structure generation of bulk C-S-H and investigation of their intrinsic properties, Cem. Concr. Res. 183 (2024) 107593. \url{https://doi.org/10.1016/j.cemconres.2024.107593}\par
\hypertarget{ref:li2025}{}\hangindent=2em\hangafter=1 \makebox[2em][l]{[17]}Y. Li, C. Chen, Z. Li, Z. Li, High-throughput atomistic modeling of nanocrystalline structure and mechanics of calcium aluminate silicate hydrate, Nat. Commun. 16 (2025) 5352. \url{https://doi.org/10.1038/s41467-025-60631-6}\par
\hypertarget{ref:chen2026}{}\hangindent=2em\hangafter=1 \makebox[2em][l]{[18]}C. Chen, J. Yang, Y. Li, A curated atomistic dataset and machine learning potential for calcium aluminate silicate hydrates, Cem. Concr. Res. 209 (2026) 108370. \url{https://doi.org/10.1016/j.cemconres.2026.108370}\par
\hypertarget{ref:qomi2014}{}\hangindent=2em\hangafter=1 \makebox[2em][l]{[19]}M.J. Abdolhosseini Qomi, K.J. Krakowiak, M. Bauchy, K.L. Stewart, R. Shahsavari, D. Jagannathan, D.B. Brommer, A. Baronnet, M.J. Buehler, S. Yip, F.-J. Ulm, K.J. Van Vliet, R.J.-M. Pellenq, Combinatorial molecular optimization of cement hydrates, Nat. Commun. 5 (2014) 4960. \url{https://doi.org/10.1038/ncomms5960}\par
\hypertarget{ref:chiang2021}{}\hangindent=2em\hangafter=1 \makebox[2em][l]{[20]}Y. Chiang, S.-W. Chang, Bridging the gap between NMR measured mean silicate chain length and nano-scale silicate polymorphism of calcium silicate hydrates, Cem. Concr. Res. 140 (2021) 106268. \url{https://doi.org/10.1016/j.cemconres.2020.106268}\par
\hypertarget{ref:tao2025}{}\hangindent=2em\hangafter=1 \makebox[2em][l]{[21]}Y. Tao, Y. Gao, M.J. Abdolhosseini Qomi, R.J.-M. Pellenq, C.S. Poon, Exploring the aluminium paradox in calcium-aluminosilicate-hydrate decalcification, Nat. Commun. 17 (2026) 962. \url{https://doi.org/10.1038/s41467-025-67686-5}\par
\hypertarget{ref:duqueredondo2026}{}\hangindent=2em\hangafter=1 \makebox[2em][l]{[22]}E. Duque-Redondo, F. Basquiroto de Souza, G. Geng, H. Manzano, A critical review and perspectives on atomistic models of non-crystalline cementitious materials, Cem. Concr. Res. 199 (2026) 108067. \url{https://doi.org/10.1016/j.cemconres.2025.108067}\par
\hypertarget{ref:kovacevic2015}{}\hangindent=2em\hangafter=1 \makebox[2em][l]{[23]}G. Kovačević, B. Persson, L. Nicoleau, A. Nonat, V. Veryazov, Atomistic modeling of crystal structure of Ca1.67SiHx, Cem. Concr. Res. 67 (2015) 197–203. \url{https://doi.org/10.1016/j.cemconres.2014.09.003}\par
\hypertarget{ref:wang2025}{}\hangindent=2em\hangafter=1 \makebox[2em][l]{[24]}S. Wang, F. Ren, Y. Song, G. Papadakis, Y. Yang, H. Yin, Issues of standardizing C-S-H molecular models: Random defect distribution and its effects on material performance, Constr. Build. Mater. 470 (2025) 140527. \url{https://doi.org/10.1016/j.conbuildmat.2025.140527}\par
\hypertarget{ref:cui2026}{}\hangindent=2em\hangafter=1 \makebox[2em][l]{[25]}C. Cui, S. Li, Z. Yan, L. Li, S. Cheng, Composition-dependent elastic properties of calcium silicate hydrate from statistical atomistic modelling, J. Phys.: Conf. Ser. 3336 (2026) 012040. \url{https://doi.org/10.1088/1742-6596/3336/1/012040}\par
\hypertarget{ref:pegado2014}{}\hangindent=2em\hangafter=1 \makebox[2em][l]{[26]}L. Pegado, C. Labbez, S.V. Churakov, Mechanism of aluminium incorporation into C–S–H from ab initio calculations, J. Mater. Chem. A 2 (2014) 3477–3483. \url{https://doi.org/10.1039/c3ta14597b}\par
\hypertarget{ref:zhu2024}{}\hangindent=2em\hangafter=1 \makebox[2em][l]{[27]}K. Zhu, Performance comparisons of NequIP and DPMD machine learning interatomic potentials for tobermorites, Comput. Mater. Sci. 244 (2024) 113212. \url{https://doi.org/10.1016/j.commatsci.2024.113212}\par
\hypertarget{ref:zhu2025}{}\hangindent=2em\hangafter=1 \makebox[2em][l]{[28]}K. Zhu, Z. Zhang, Equivariance is essential, local representation is a need: A comprehensive and critical study of machine learning potentials for tobermorite phases, Comput. Mater. Sci. 246 (2025) 113363. \url{https://doi.org/10.1016/j.commatsci.2024.113363}\par
\hypertarget{ref:honorio2025}{}\hangindent=2em\hangafter=1 \makebox[2em][l]{[29]}T. Honorio, F. Masara, G. Huang, F. Benboudjema, Thermal, mechanical, and transport properties of C-S-H at the molecular scale: A force field benchmark, Cement 20 (2025) 100143. \url{https://doi.org/10.1016/j.cement.2025.100143}\par
\hypertarget{ref:merlino2000}{}\hangindent=2em\hangafter=1 \makebox[2em][l]{[30]}S. Merlino, E. Bonaccorsi, T. Armbruster, The real structures of clinotobermorite and tobermorite 9 Å: OD character, polytypes, and structural relationships, Eur. J. Mineral. 12 (2000) 411–429. \url{https://doi.org/10.1127/0935-1221/2000/0012-0411}\par
\hypertarget{ref:lejaeghere2016}{}\hangindent=2em\hangafter=1 \makebox[2em][l]{[31]}K. Lejaeghere, G. Bihlmayer, T. Björkman, et al., Reproducibility in density functional theory calculations of solids, Science 351 (2016) aad3000. \url{https://doi.org/10.1126/science.aad3000}\par
\hypertarget{ref:bosoni2024}{}\hangindent=2em\hangafter=1 \makebox[2em][l]{[32]}E. Bosoni, L. Beal, M. Bercx, et al., How to verify the precision of density-functional-theory implementations via reproducible and universal workflows, Nat. Rev. Phys. 6 (2024) 45–58. \url{https://doi.org/10.1038/s42254-023-00655-3}\par
\hypertarget{ref:matsui2011}{}\hangindent=2em\hangafter=1 \makebox[2em][l]{[33]}K. Matsui, J. Kikuma, M. Tsunashima, et al., In situ time-resolved X-ray diffraction of tobermorite formation in autoclaved aerated concrete: Influence of silica source reactivity and Al addition, Cem. Concr. Res. 41 (2011) 510–519. \url{https://doi.org/10.1016/j.cemconres.2011.01.022}\par
\hypertarget{ref:shahsavari2009}{}\hangindent=2em\hangafter=1 \makebox[2em][l]{[34]}R. Shahsavari, M.J. Buehler, R.J.-M. Pellenq, F.-J. Ulm, First-principles study of elastic constants and interlayer interactions of complex hydrated oxides: Case study of tobermorite and jennite, J. Am. Ceram. Soc. 92 (2009) 2323–2330. \url{https://doi.org/10.1111/j.1551-2916.2009.03199.x}\par
\hypertarget{ref:brown1985}{}\hangindent=2em\hangafter=1 \makebox[2em][l]{[35]}I.D. Brown, D. Altermatt, Bond-valence parameters obtained from a systematic analysis of the Inorganic Crystal Structure Database, Acta Crystallogr. B 41 (1985) 244–247. \url{https://doi.org/10.1107/S0108768185002063}\par
\hypertarget{ref:ong2013}{}\hangindent=2em\hangafter=1 \makebox[2em][l]{[36]}S.P. Ong, W.D. Richards, A. Jain, et al., Python Materials Genomics (pymatgen): A robust, open-source python library for materials analysis, Comput. Mater. Sci. 68 (2013) 314–319. \url{https://doi.org/10.1016/j.commatsci.2012.10.028}\par
\hypertarget{ref:steiner2002}{}\hangindent=2em\hangafter=1 \makebox[2em][l]{[37]}T. Steiner, The hydrogen bond in the solid state, Angew. Chem. Int. Ed. 41 (2002) 48–76. \url{https://doi.org/10.1002/1521-3773(20020104)41:1<48::AID-ANIE48>3.0.CO;2-U}\par
\hypertarget{ref:giannozzi2009}{}\hangindent=2em\hangafter=1 \makebox[2em][l]{[38]}P. Giannozzi, S. Baroni, N. Bonini, et al., QUANTUM ESPRESSO: a modular and open-source software project for quantum simulations of materials, J. Phys.: Condens. Matter 21 (2009) 395502. \url{https://doi.org/10.1088/0953-8984/21/39/395502}\par
\hypertarget{ref:giannozzi2017}{}\hangindent=2em\hangafter=1 \makebox[2em][l]{[39]}P. Giannozzi, O. Andreussi, T. Brumme, et al., Advanced capabilities for materials modelling with Quantum ESPRESSO, J. Phys.: Condens. Matter 29 (2017) 465901. \url{https://doi.org/10.1088/1361-648X/aa8f79}\par
\hypertarget{ref:perdew1996}{}\hangindent=2em\hangafter=1 \makebox[2em][l]{[40]}J.P. Perdew, K. Burke, M. Ernzerhof, Generalized gradient approximation made simple, Phys. Rev. Lett. 77 (1996) 3865–3868. \url{https://doi.org/10.1103/PhysRevLett.77.3865}\par
\hypertarget{ref:grimme2010}{}\hangindent=2em\hangafter=1 \makebox[2em][l]{[41]}S. Grimme, J. Antony, S. Ehrlich, H. Krieg, A consistent and accurate ab initio parametrization of density functional dispersion correction (DFT-D) for the 94 elements H–Pu, J. Chem. Phys. 132 (2010) 154104. \url{https://doi.org/10.1063/1.3382344}\par
\hypertarget{ref:grimme2011}{}\hangindent=2em\hangafter=1 \makebox[2em][l]{[42]}S. Grimme, S. Ehrlich, L. Goerigk, Effect of the damping function in dispersion corrected density functional theory, J. Comput. Chem. 32 (2011) 1456–1465. \url{https://doi.org/10.1002/jcc.21759}\par
\hypertarget{ref:dalcorso2014}{}\hangindent=2em\hangafter=1 \makebox[2em][l]{[43]}A. Dal Corso, Pseudopotentials periodic table: From H to Pu, Comput. Mater. Sci. 95 (2014) 337–350. \url{https://doi.org/10.1016/j.commatsci.2014.07.043}\par
\hypertarget{ref:vansetten2018}{}\hangindent=2em\hangafter=1 \makebox[2em][l]{[44]}M.J. van Setten, M. Giantomassi, E. Bousquet, M.J. Verstraete, D.R. Hamann, X. Gonze, G.-M. Rignanese, The PseudoDojo: Training and grading a 85 element optimized norm-conserving pseudopotential table, Comput. Phys. Commun. 226 (2018) 39–54. \url{https://doi.org/10.1016/j.cpc.2018.01.012}\par
\hypertarget{ref:perdew2008}{}\hangindent=2em\hangafter=1 \makebox[2em][l]{[45]}J.P. Perdew, A. Ruzsinszky, G.I. Csonka, et al., Restoring the density-gradient expansion for exchange in solids and surfaces, Phys. Rev. Lett. 100 (2008) 136406. \url{https://doi.org/10.1103/PhysRevLett.100.136406}\par
\hypertarget{ref:sabatini2013}{}\hangindent=2em\hangafter=1 \makebox[2em][l]{[46]}R. Sabatini, T. Gorni, S. de Gironcoli, Nonlocal van der Waals density functional made simple and efficient, Phys. Rev. B 87 (2013) 041108. \url{https://doi.org/10.1103/PhysRevB.87.041108}\par
\hypertarget{ref:hamada2014}{}\hangindent=2em\hangafter=1 \makebox[2em][l]{[47]}I. Hamada, van der Waals density functional made accurate, Phys. Rev. B 89 (2014) 121103. \url{https://doi.org/10.1103/PhysRevB.89.121103}\par
\hypertarget{ref:deng2023}{}\hangindent=2em\hangafter=1 \makebox[2em][l]{[48]}B. Deng, P. Zhong, K. Jun, J. Riebesell, K. Han, C.J. Bartel, G. Ceder, CHGNet as a pretrained universal neural network potential for charge-informed atomistic modelling, Nat. Mach. Intell. 5 (2023) 1031–1041. \url{https://doi.org/10.1038/s42256-023-00716-3}\par
\hypertarget{ref:barrosoluque2024}{}\hangindent=2em\hangafter=1 \makebox[2em][l]{[49]}L. Barroso-Luque, M. Shuaibi, X. Fu, et al., Open Materials 2024 (OMat24) inorganic materials dataset and models, arXiv:2410.12771 (2024) [preprint]. \url{https://doi.org/10.48550/arXiv.2410.12771}\par
\hypertarget{ref:bitzek2006}{}\hangindent=2em\hangafter=1 \makebox[2em][l]{[50]}E. Bitzek, P. Koskinen, F. Gähler, M. Moseler, P. Gumbsch, Structural relaxation made simple, Phys. Rev. Lett. 97 (2006) 170201. \url{https://doi.org/10.1103/PhysRevLett.97.170201}\par
\hypertarget{ref:hill1952}{}\hangindent=2em\hangafter=1 \makebox[2em][l]{[51]}R. Hill, The elastic behaviour of a crystalline aggregate, Proc. Phys. Soc. A 65 (1952) 349–354. \url{https://doi.org/10.1088/0370-1298/65/5/307}\par
}
\clearpage
\begin{center}{\Large\bfseries Supplementary Information\par}\vspace{0.3em}{\normalsize Configurational spread and machine-learning potential error in a defective calcium silicate hydrate\par}\vspace{0.3em}{\small Reference numbers refer to the reference list of the main article.\par}\end{center}
\renewcommand{\thepage}{S\arabic{page}}\setcounter{page}{1}

All calculations refer to tobermorite 9~Å ([\cl{merlino2000}{30}]; COD 9005447). A proton state is written as the atom indices of its protonated exposed oxygens, for example (24, 27) or hs24-27, and the tags sil-oNNN, sil-ocNNN and sil-or3\_\allowbreak{}NNN mark stages 1, 2 and 3 of the silanol search (Section 4.3 of the main text). The tags sil-ogNNN and sil-ogcNNN mark stages 1 and 2 of the same search run later on eight three-vacancy configurations (3v-c0, 3v-c4 to 3v-c9 and 3v-c11), and sil-s2m marks the 3v-c10 structure relaxed from a strained cell (Supplementary Note 3). Energies are per cell (118 atoms for two vacancies, 115 for three), and $k_\mathrm{B}T$ at 300~K is 25.85~meV.

\section{\texorpdfstring{Supplementary Notes}{Supplementary Notes}}\label{supplementary-notes}

\subsection{\texorpdfstring{Supplementary Note 1. Accounting of proton-state search runs with two vacancies}{Supplementary Note 1. Accounting of proton-state search runs with two vacancies}}\label{supplementary-note-1.-accounting-of-proton-state-search-runs-with-two-vacancies}

The 48 starting proton sets (44 unique) gave 32 distinct end states with ORB+D3 and MACE+D3. The 14 that passed the 150~meV window were relaxed with PBE-D3 (17 runs including three restarts, Section 4.3 of the main text) and ended in 13 distinct proton states, none equal to a seed-0 end state. Six of the eight seed-0 relaxations converged. The 2v-c1 run reached the step limit then in use (200 ionic steps), and the 2v-c5 run was interrupted and not repeated. This gives 19 converged proton states (Data S1).

\subsection{\texorpdfstring{Supplementary Note 2. Search of the lattice-silanol orientation with two vacancies}{Supplementary Note 2. Search of the lattice-silanol orientation with two vacancies}}\label{supplementary-note-2.-search-of-the-lattice-silanol-orientation-with-two-vacancies}

\textbf{Stages.} Stage 1 relaxed the 15 DFT proton states within 600~meV of the lowest state then known and 236 single rotations (251 structures) with ORB+D3 and MACE+D3. All converged, giving 147 (ORB) and 169 (MACE) distinct minima besides 22 and 9 proton transfers. Stage 2 comprised 109 structures and stage 3 36 structures (stage definitions in Section 4.3 of the main text).

\textbf{Outcome.} Of twelve PBE-D3 candidates, five of six from stage 1, three of four from stage 2 and both from stage 3 converged. The 2v-c4 stage-3 structure (sil-or3\_\allowbreak{}007) reached a new minimum, and 2v-c2 sil-or3\_\allowbreak{}018 relaxed back to 2v-c2 sil-oc003 (−0.03~meV). Every new minimum kept the hydrogen-bond network of the screen, giving 28 structures.

\textbf{2v-c1 and 2v-c5.} Their configuration ground states lay above the 600~meV window and were screened later in the same way (46 and 34 structures in stages 1 and 2). PBE-D3 relaxation of six candidates, all converged, lowered the 2v-c1 ground state by 267~meV (sil-oc022) and the 2v-c5 ground state by 220~meV, to (21, 86) sil-oc003. They lie 1035 and 718~meV above the 2v-c2 configuration ground state (1 × 3 × 3 grid), and the total became 34 proton states. Stage 3 (13 and 15 structures) found nothing lower for 2v-c1. For 2v-c5, sil-or3\_\allowbreak{}008 was 21.0~meV lower with ORB+D3 but 29.6~meV higher with MACE+D3. With PBE-D3 it lies 24.5~meV above the 2v-c5 configuration ground state ($K = 68.12$~GPa) and is the 35th state.

\subsection{\texorpdfstring{Supplementary Note 3. Proton states and silanol orientation with three vacancies}{Supplementary Note 3. Proton states and silanol orientation with three vacancies}}\label{supplementary-note-3.-proton-states-and-silanol-orientation-with-three-vacancies}

ORB+D3 relaxed the 280 starting sets (20 per configuration) and MACE+D3 the 60 sets of 3v-c10, 3v-c11 and 3v-c12. The 44 end states within 150~meV of the lowest state of their configuration with either potential and the 3v-c10 and 3v-c11 seed-0 inputs were relaxed with PBE-D3 (46 distinct inputs, 49 runs including three restarts). Forty-three runs converged, from 42 of the 46 inputs, covering every configuration. In all 11 converged states with four protonated exposed oxygens, a proton had moved from a lattice silanol during relaxation.

The basin audit (Section 4.6 of the main text) flagged the elastic run of 3v-c10 hs23-77-81, in which one lattice silanol switched its acceptor in two strained cells. Relaxing 3v-c10 from that orientation (sil-s2m) gave a structure 71.8~meV lower with a valid tensor. Stage 1 then covered 3v-c10, 3v-c1, 3v-c13, 3v-c12, 3v-c2 and 3v-c3 (450~meV window, 98 single rotations, ORB+D3 and MACE+D3; Spearman coefficient of the two gains 0.89, $n = 85$). Stage 2 covered 38 combinations, and the other eight configurations were screened (108 structures), both with ORB+D3 only. No gain was found for 3v-c0 (−0.2~meV) and 3v-c13. For 3v-c4 to 3v-c9 and 3v-c11, the best candidate (predicted gain 74--251~meV) lowered the PBE-D3 energy by 41--263~meV per cell, within 46~meV of the ORB prediction. These seven lie 458--1557~meV above 3v-c10 sil-oc000 and matter only at high $T_\mathrm{f}$, including the reference case. In total PBE-D3 relaxed 15 candidates from twelve configurations, and all converged. All 14 configuration ground states have valid tensors that passed the basin audit. Fig. S8 orders the three-vacancy configuration ground states by Γ-point energy and shows their moduli. Data S5 lists the configuration ground states, and Data S6 the predicted and DFT gains.

\subsection{\texorpdfstring{Supplementary Note 4. Numerical checks of the DFT reference}{Supplementary Note 4. Numerical checks of the DFT reference}}\label{supplementary-note-4.-numerical-checks-of-the-dft-reference}

\textbf{Defect-free cell.} Changing the cutoffs (80/640~Ry), the pseudopotentials (PAW from pslibrary 1.0.0, or norm-conserving PseudoDojo at 100/400~Ry) or the k-point grid (2 × 3 × 3) one at a time moved the Hill moduli by at most 2.1~GPa, the largest change being that in $K$ with the k-point grid (Table S3(a)). The ultrasoft set used here was not part of the comparisons of Lejaeghere et al. [\cl{lejaeghere2016}{31}] or Bosoni et al. [\cl{bosoni2024}{32}]. The PAW test changes the pseudopotential alone, and the PseudoDojo test also changes the cutoffs.

\textbf{Elastic constants with k-point sampling.} In three two-vacancy structures from before the silanol search, a 1 × 3 × 3 grid at fixed geometry changed the Hill moduli by at most 1.1~GPa and the differences in $K$ between them by at most 0.55~GPa, but $\beta_y$ by 0.21--0.47~TPa⁻¹, so $\beta_y$ is not interpreted. Relaxed and strained with the grid, the two lowest structures found changed $K$, $G$ and $E$ by −0.75, −0.15 and −0.49~GPa (2v-c2 sil-oc003) and by +0.11, −0.71 and −1.48~GPa (3v-c10 sil-oc000) (Table S3(b)).

\textbf{Further tests on defective cells.} In the tests of Table S3(c), the PseudoDojo single points kept the same lowest configuration at both vacancy contents, and no tensor test changed $K$ by more than 0.97~GPa.

\textbf{Energies between configurations.} At fixed geometry the 1 × 3 × 3 grid shifted five two-vacancy energies by −541 to −733~meV per cell (spread 192~meV), but two within-configuration gaps by at most 22~meV. The 1 × 3 × 3 energies were reproduced by the initial self-consistent step of the k-point relaxations and changed by at most 0.7~meV with 1 × 4 × 4 and 2 × 3 × 3 grids on the three lowest two-vacancy and four lowest three-vacancy structures. Relaxation with the grid moved 2v-c4 − 2v-c2 from 110.9 to 129.1~meV and 2v-c0 − 2v-c2 from 395.0 to 395.6~meV, and placed 3v-c12 sil-oc003, 3v-c3 sil-oc012 and 3v-c1 sil-oc003 130.7, 136.6 and 148.0~meV above 3v-c10 sil-oc000 without a change of order. Both samplings select the same minimum among the tested states of 2v-c1, 2v-c4 and 2v-c5. The residual pressure after relaxation was at most 0.02~kbar in absolute value for all 22 configuration ground states.

\subsection{\texorpdfstring{Supplementary Note 5. Dependence on the exchange-correlation functional}{Supplementary Note 5. Dependence on the exchange-correlation functional}}\label{supplementary-note-5.-dependence-on-the-exchange-correlation-functional}

Relaxed without D3, the 2v-c4 − 2v-c2 difference changed from −17.1 to −13.1~meV with rev-vdW-DF2 (Γ point, 2v-c4 sil-oc000) and from +32.7 to +54.3~meV with rVV10 (1 × 3 × 3 grid, configuration ground states; residual pressure −0.01~kbar), against +110.9 to +129.1~meV with PBE-D3 at the same grid.

In the elastic recalculations of the defect-free cell and of the 2v-c2 and 3v-c10 configuration ground states with rVV10 and with zero-damped D3 (Section 4.4 of the main text), all relaxations converged and no strained cell left the basin of its reference structure. $K$, $G$ and $E$ (GPa) were 77.8, 41.4 and 105.4 (PBE-D3), 73.9, 38.0 and 97.4 (zero damping) and 78.7, 40.9 and 104.6 (rVV10) for the defect-free cell; 63.7, 37.6 and 94.3, 64.2, 38.6 and 96.5, and 64.4, 37.8 and 94.9 for 2v-c2; and 63.8, 36.0 and 90.8, 60.9, 33.9 and 85.8, and 65.7, 35.8 and 91.0 for 3v-c10. Both alternatives enlarged the cell volume, by 1.1~\% with zero damping and by 1.2--1.3~\% with rVV10.

At the Γ point the three dispersion-including functionals placed 2v-c4 lowest with two vacancies, but in the 1 × 3 × 3 comparison of three configurations all five functionals place 2v-c2 lowest (2v-c2 weight 0.78--1.00 at 300~K), so the Γ-point order is not used in the main text. With three vacancies the dispersion-including functionals place 3v-c10 lowest at both samplings, and PBE and PBEsol place 3v-c12 lowest among the four 1 × 3 × 3 structures. PBE and PBEsol lack the van der Waals attraction that sets the interlayer spacing and serve only as a sensitivity check.

\subsection{\texorpdfstring{Supplementary Note 6. Basin audit and excluded tensors}{Supplementary Note 6. Basin audit and excluded tensors}}\label{supplementary-note-6.-basin-audit-and-excluded-tensors}

With two vacancies, 29 runs have a tensor at the reference settings. The 2v-c1 and 2v-c7 seed-0 tensors were excluded, 2v-c1 for an unconverged reference and 2v-c7 because one strained cell lowered its energy by 66.8~meV against 1.6~meV for its counterpart, a change of basin. The 2v-c7 tensor is also unstable ($K = 72.9$~GPa, $G = 14.5$~GPa, lowest eigenvalue −0.75~GPa). The other 27 tensors passed, eight configuration ground states and 19 other proton states. Data S1 lists them together with the excluded 2v-c7 tensor in parentheses; the unconverged 2v-c1 seed-0 run is not listed. Over the 22 configuration ground states $\max\lvert C_{ij} - C_{ji}\rvert$ ranges from 0.47~GPa (2v-c5) to 3.30~GPa (3v-c0).

With three vacancies, the audit flagged the initial 3v-c10 tensor (state hs23-77-81; $K = 42.9$~GPa, asymmetry 30.4~GPa), which was discarded (Supplementary Note 3). Its replacement (3v-c10 sil-s2m) and all configuration ground states passed. The historical 3v-c10 hs24-27-81 tensor lacks a strain audit (Data S5c).

\subsection{\texorpdfstring{Supplementary Note 7. Vibrational free energies}{Supplementary Note 7. Vibrational free energies}}\label{supplementary-note-7.-vibrational-free-energies}

\textbf{MACE+D3.} With two vacancies, the archived 1 × 3 × 3 partition calculation uses the parent energies and moduli of 2v-c1 and 2v-c5, and substituting the current ground states, with the parents' corrections, changes no reported value at the precision shown. With three vacancies, relative to 3v-c10, $\Delta F_\mathrm{vib}$ at 300~K is −103.0 to −32.3~meV, so vibration favours every computed competitor. Scaling $\Delta F_\mathrm{vib}$ by 0.5 or 1.5 gives a 300~K weight of 3v-c10 of 0.93 or 0.25, and configurations without a calculation carry less than 10⁻³ of the weight whether their $\Delta F_\mathrm{vib}$ is set to zero or to the most favourable computed value. In all structures the three acoustic modes had $\lvert\omega\rvert$ below 0.05~cm⁻¹, no other mode was imaginary, and the lowest retained mode was 26.6--42.3~cm⁻¹ (two vacancies) and 32.9--40.4~cm⁻¹ (three).

\textbf{DFT phonons.} None of the five structures computed with PBE-D3 (Section 4.8 of the main text) has an imaginary mode. The three-vacancy acoustic modes lie within 3.2~cm⁻¹ of zero, and the lowest retained mode is 31.6--38.2~cm⁻¹ (three vacancies) and 31.9 and 37.1~cm⁻¹ (2v-c2, 2v-c4). With three vacancies, the DFT terms (Table S6) narrow the 3v-c12 − 3v-c10 gap to 23~meV at 300~K and reverse it at 453~K (−17~meV). The mean $K$ stays within 1.5~GPa of the energy-only value and within 0.02~GPa of the MACE-based value. With two vacancies, $\Delta F_\mathrm{vib}$(2v-c4 − 2v-c2) is +13.4~meV at 300~K and −27.9~meV at 453~K, against +54.6 and +31.2~meV from MACE+D3. With these terms (MACE+D3 for the other configurations, weight below 0.01), 2v-c2 holds 0.992 of the weight at 300~K and 0.893 at 453~K ($K = 63.68 \pm 0.09$ and 63.58 ± 0.31~GPa), or 0.990 and 0.866 (63.68 ± 0.10 and 63.55 ± 0.35~GPa) summed over all proton states found.

\textbf{Sum over proton states, two vacancies.} With energies only, the sum over all 35 converged proton states gives a 2v-c2 weight of 0.984 at $T_\mathrm{f} = 300$~K and 0.930 at 453~K and $K = 63.67 \pm 0.13$ and 63.62 ± 0.26~GPa, against 0.986 and 0.945 (63.68 ± 0.12 and 63.64 ± 0.23~GPa) for the configuration ground states alone. One further 2v-c4 state at the energy of its ground state would give a 2v-c2 weight of 0.971 at 300~K and 0.886 at 453~K and spreads of 0.17 and 0.32~GPa. These tests keep the lowest-state $K$ of each configuration, whereas Data S9 uses the 300~K proton average.

\textbf{Table S6.} Three-vacancy $\Delta F_\mathrm{vib}$ relative to 3v-c10 sil-oc000 (meV per cell) and configuration weights ($w_c$ of the main text, written $w$(3v-c10) for configuration 3v-c10) and $\langle K\rangle$ at 300 and 453~K from 1 × 3 × 3 energies plus the vibrational term. The PBE-D3 rows use DFT terms for 3v-c10, 3v-c12 and 3v-c3 and MACE+D3 terms for 3v-c1 and 3v-c2 (weight at most 0.011), and the other nine configurations have none (weight below 0.003). The last two rows sum over all proton states found of 3v-c10, 3v-c12 and 3v-c3 (4, 4 and 6 states, each with multiplicity one and the vibrational term of its configuration ground state). One further state at the ground-state energy of 3v-c12 would give $w$(3v-c10) / $w$(3v-c12) = 0.465 / 0.481 at 300~K ($\langle K\rangle$ 62.40 ± 1.32~GPa) and 0.187 / 0.737 at 453~K (61.67 ± 1.04~GPa). One at that of 3v-c10 would give 0.731 / 0.227 (63.09 ± 1.19~GPa) and 0.408 / 0.507 (62.24 ± 1.32~GPa). Configuration moduli are held fixed in these tests.

\begin{longtable}[]{@{}
  >{\raggedright\arraybackslash}p{(\linewidth - 12\tabcolsep) * \real{0.1429}}
  >{\centering\arraybackslash}p{(\linewidth - 12\tabcolsep) * \real{0.1429}}
  >{\centering\arraybackslash}p{(\linewidth - 12\tabcolsep) * \real{0.1429}}
  >{\centering\arraybackslash}p{(\linewidth - 12\tabcolsep) * \real{0.1429}}
  >{\centering\arraybackslash}p{(\linewidth - 12\tabcolsep) * \real{0.1429}}
  >{\centering\arraybackslash}p{(\linewidth - 12\tabcolsep) * \real{0.1429}}
  >{\centering\arraybackslash}p{(\linewidth - 12\tabcolsep) * \real{0.1429}}@{}}
\toprule\noalign{}
\begin{minipage}[b]{\linewidth}\centering
\end{minipage} & \begin{minipage}[b]{\linewidth}\centering
$\Delta F_\mathrm{vib}$ 3v-c12, 300 / 453~K
\end{minipage} & \begin{minipage}[b]{\linewidth}\centering
$\Delta F_\mathrm{vib}$ 3v-c3, 300 / 453~K
\end{minipage} & \begin{minipage}[b]{\linewidth}\centering
$w$(3v-c10) / $w$(3v-c12) / $w$(3v-c3), 300~K
\end{minipage} & \begin{minipage}[b]{\linewidth}\centering
$\langle K\rangle$ 300~K (GPa)
\end{minipage} & \begin{minipage}[b]{\linewidth}\centering
$w$(3v-c10) / $w$(3v-c12) / $w$(3v-c3), 453~K
\end{minipage} & \begin{minipage}[b]{\linewidth}\centering
$\langle K\rangle$ 453~K (GPa)
\end{minipage} \\
\midrule\noalign{}
\endhead
\bottomrule\noalign{}
\endlastfoot
Energies only & n/a & n/a & 0.987 / 0.006 / 0.005 & 63.77 ± 0.30 & 0.925 / 0.031 / 0.026 & 63.62 ± 0.68 \\
+ MACE+D3 $\Delta F_\mathrm{vib}$ & −103.0 / −136.1 & −85.4 / −102.2 & 0.689 / 0.219 / 0.087 & 62.95 ± 1.29 & 0.398 / 0.435 / 0.155 & 62.17 ± 1.37 \\
+ PBE-D3 $\Delta F_\mathrm{vib}$ & −109.9 / −149.7 & −59.1 / −64.9 & 0.680 / 0.283 / 0.031 & 62.97 ± 1.23 & 0.366 / 0.567 / 0.055 & 62.16 ± 1.28 \\
+ PBE-D3 $\Delta F_\mathrm{vib}$, sum over 3v-c10, 3v-c12 and 3v-c3 states & as above & as above & 0.576 / 0.357 / 0.062 & 62.68 ± 1.33 & 0.259 / 0.635 / 0.098 & 61.85 ± 1.19 \\
as above, $K$ averaged over the states of each configuration & as above & as above & 0.576 / 0.357 / 0.062 & 62.56 ± 1.45 & 0.259 / 0.635 / 0.098 & 61.64 ± 1.29 \\
\end{longtable}

In the DFT-harmonic sum, 3v-c12 sil-oc002 carries 11.8~\% of the population at 300~K and 24.5~\% at 453~K. Its tensor (no basin-audit flag) gives $K = 60.29$, $G = 34.26$ and $E = 86.42$~GPa, 0.95~GPa below $K$ of 3v-c12 sil-oc003 (61.24~GPa), and enters the last row of Table S6. States without a tensor carry at most 0.4~\% of the weight of 3v-c10 and 3v-c12. In 3v-c3, the 1500~K state of Supplementary Note 10 carries 17~\% (300~K) and 21~\% (453~K) of the 3v-c3 weight, 1--2~\% of the total, and the state found by strain relaxation, which has a tensor, carries 40~\% and 37~\%.

\subsection{\texorpdfstring{Supplementary Note 8. Cell-size check}{Supplementary Note 8. Cell-size check}}\label{supplementary-note-8.-cell-size-check}

The 30-configuration subset (Table S4(a)) is used in the main text, and the full set, the earlier version of the check, is in Table S4(b). Data S11 lists the moduli of every structure. Both cells use the seed-0 hydrogen placement and the potentials only (Section 4.10 of the main text), so the 2 × 1 × 1 spreads (3.82, 3.17, 4.91 and 2.60~GPa with ORB, MACE, BAM and CSH-MLP) are not comparable with the DFT spread of the proton-averaged configuration moduli (1.76~GPa in the reference case, Data S9). Because the mean $K$ rises with cell size, part of the softening relative to the defect-free crystal may belong to the 2 × 1 × 1 cell, and a configurational spread is meaningful only together with the cell in which it was computed.

\subsection{\texorpdfstring{Supplementary Note 9. Freezing-temperature curve and tipping-point analysis}{Supplementary Note 9. Freezing-temperature curve and tipping-point analysis}}\label{supplementary-note-9.-freezing-temperature-curve-and-tipping-point-analysis}

Data S9 lists the means and spreads of $K$, $G$ and $E$ against $T_\mathrm{f}$, and Fig. S9 shows $G$ and $E$. The configuration values follow Section 4.7 of the main text (alternative three-vacancy tensors in Data S5c), and the weights use the 1 × 3 × 3 energies of Data S7a without a vibrational term. With two vacancies $\langle K\rangle$ is not monotonic in $T_\mathrm{f}$. It falls from 63.68~GPa at 300~K to 63.52~GPa at 1000~K and rises to 65.06~GPa at $T_\mathrm{f} \to \infty$, so the two limiting cases enclose the intermediate values only to within 0.16~GPa. With three vacancies it falls monotonically on this grid, from 63.77 to 60.53~GPa.

Fig. S10 and Table S5 give the tipping-point analysis at $T_\mathrm{f} = 300$~K. The lowest configuration falls below half of the weight only when its gap to a competitor (Table S5) is lowered by about its whole size, by 111~meV for 2v-c4 − 2v-c2 (both with multiplicity 4), 132.4~meV for 3v-c12 − 3v-c10 and 138.8~meV for 3v-c3 − 3v-c10 (linear interpolation).

\subsection{\texorpdfstring{Supplementary Note 10. Convergence test of the hydrogen search}{Supplementary Note 10. Convergence test of the hydrogen search}}\label{supplementary-note-10.-convergence-test-of-the-hydrogen-search}

At 500~K all 30 quenched snapshots of every structure returned to the starting labels, and the fully relaxed energies differed from the reference by at most 0.1~meV per cell. The 1500~K run (Section 4.9 of the main text) returned the starting state in ten of the eleven structures. In 3v-c3 sil-oc012 one quench gave a new proton state, with one hydrogen (H114) moved, 22.6~meV per cell above the starting structure with ORB+D3 and 23.7~meV above the 3v-c3 configuration ground state with PBE-D3. Its elastic run was not used, because in the cell strained by +0.25~\% along $z$ the same hydrogen moved again, into a further 3v-c3 state. That state, relaxed separately with PBE-D3, lies 18.5~meV below 3v-c3 sil-oc012 at the Γ point and 1.3~meV above it when both are relaxed with the 1 × 3 × 3 grid. The two are therefore degenerate within the accuracy of within-configuration energies, and sil-oc012 is kept as the configuration ground state. The new state has a valid tensor (asymmetry 2.3~GPa, no basin-audit flag) with $K = 60.58$, $G = 34.85$ and $E = 87.73$~GPa, against 60.52, 35.72 and 89.54~GPa for sil-oc012 (Data S5c). Both new states enter Supplementary Note 7 and Table S6, the 1500~K state without a tensor. With one trajectory per structure, crossings between snapshots could escape detection, and the test gives no probability that every minimum was found.

\section{\texorpdfstring{Supplementary Tables}{Supplementary Tables}}\label{supplementary-tables}

\subsection{\texorpdfstring{Table S1. Hydrogen effects within one configuration (PBE-D3)}{Table S1. Hydrogen effects within one configuration (PBE-D3)}}\label{table-s1.-hydrogen-effects-within-one-configuration-pbe-d3}

Proton states with an elastic tensor other than the configuration ground states. $\Delta E_\mathrm{config}$ (Γ point) in meV per cell; moduli in GPa; $\Delta K$, $\Delta G$ and $\Delta E_\mathrm{Y}$ (changes in $K$, $G$ and Young\textquotesingle s modulus $E$) relative to the configuration ground state of the same configuration (values below the table). The 2v-c7 seed-0 tensor is excluded (Supplementary Note 6).

\begin{longtable}[]{@{}
  >{\raggedright\arraybackslash}p{(\linewidth - 18\tabcolsep) * \real{0.1000}}
  >{\centering\arraybackslash}p{(\linewidth - 18\tabcolsep) * \real{0.1000}}
  >{\centering\arraybackslash}p{(\linewidth - 18\tabcolsep) * \real{0.1000}}
  >{\centering\arraybackslash}p{(\linewidth - 18\tabcolsep) * \real{0.1000}}
  >{\centering\arraybackslash}p{(\linewidth - 18\tabcolsep) * \real{0.1000}}
  >{\centering\arraybackslash}p{(\linewidth - 18\tabcolsep) * \real{0.1000}}
  >{\centering\arraybackslash}p{(\linewidth - 18\tabcolsep) * \real{0.1000}}
  >{\centering\arraybackslash}p{(\linewidth - 18\tabcolsep) * \real{0.1000}}
  >{\centering\arraybackslash}p{(\linewidth - 18\tabcolsep) * \real{0.1000}}
  >{\centering\arraybackslash}p{(\linewidth - 18\tabcolsep) * \real{0.1000}}@{}}
\toprule\noalign{}
\begin{minipage}[b]{\linewidth}\centering
Config
\end{minipage} & \begin{minipage}[b]{\linewidth}\centering
State
\end{minipage} & \begin{minipage}[b]{\linewidth}\centering
Differs from the configuration ground state in
\end{minipage} & \begin{minipage}[b]{\linewidth}\centering
$\Delta E_\mathrm{config}$
\end{minipage} & \begin{minipage}[b]{\linewidth}\centering
$K$
\end{minipage} & \begin{minipage}[b]{\linewidth}\centering
$G$
\end{minipage} & \begin{minipage}[b]{\linewidth}\centering
$E$
\end{minipage} & \begin{minipage}[b]{\linewidth}\centering
$\Delta K$
\end{minipage} & \begin{minipage}[b]{\linewidth}\centering
$\Delta G$
\end{minipage} & \begin{minipage}[b]{\linewidth}\centering
$\Delta E_\mathrm{Y}$
\end{minipage} \\
\midrule\noalign{}
\endhead
\bottomrule\noalign{}
\endlastfoot
2v-c0 & (20, 25) & silanol orientation only (no rotation) & 63.9 & 62.97 & 37.00 & 92.82 & −2.41 & −0.17 & −0.93 \\
2v-c0 & (24, 25) & exposed protons (V1-O11 in place of V1-O1) and silanol orientation & 115.1 & 62.12 & 36.76 & 92.11 & −3.25 & −0.41 & −1.63 \\
2v-c0 & (20, 21, 25) & exposed protons (three protonated) and silanol orientation; seed-0 & 657.3 & 63.99 & 33.87 & 86.37 & −1.39 & −3.30 & −7.37 \\
2v-c1 & sil-oc026 & silanol orientation only (another pair of rotations) & 43.3 & 62.43 & 35.79 & 90.15 & −2.01 & −0.21 & −0.90 \\
2v-c1 & sil-oc015 & silanol orientation only (another pair of rotations) & 61.0 & 62.50 & 36.67 & 92.01 & −1.93 & +0.67 & +0.96 \\
2v-c1 & (20, 26) & silanol orientation only (no rotation) & 267.1 & 60.49 & 34.95 & 87.92 & −3.95 & −1.05 & −3.13 \\
2v-c2 & sil-o015 & silanol orientation only (one rotation in place of two) & 145.1 & 65.24 & 38.31 & 96.11 & +1.55 & +0.68 & +1.79 \\
2v-c2 & (24, 27) & silanol orientation only (no rotation) & 246.5 & 66.19 & 38.40 & 96.53 & +2.50 & +0.77 & +2.21 \\
2v-c2 & (20, 23, 24) & exposed protons (three protonated, one lattice silanol bare) and silanol orientation & 308.6 & 64.98 & 30.06 & 78.14 & +1.29 & −7.57 & −16.18 \\
2v-c2 & (20, 27) & exposed protons (V1-O1 in place of V1-O11) and silanol orientation; seed-0 & 466.5 & 57.28 & 36.61 & 90.54 & −6.41 & −1.02 & −3.78 \\
2v-c3 & (25, 79) & exposed protons; seed-0 & 187.9 & 64.78 & 35.41 & 89.85 & +0.21 & +1.20 & +2.63 \\
2v-c4 & sil-oc000 & silanol orientation only (two rotations in place of three) & 44.0 & 62.63 & 36.87 & 92.47 & −0.04 & −0.53 & −1.12 \\
2v-c4 & sil-o004 & silanol orientation only (one rotation) & 85.6 & 65.03 & 37.35 & 94.05 & +2.36 & −0.05 & +0.46 \\
2v-c4 & (81, 85) & silanol orientation only (no rotation); seed-0 & 520.5 & 69.85 & 38.79 & 98.19 & +7.18 & +1.38 & +4.60 \\
2v-c5 & (21, 86) sil-oc000 & silanol orientation only (another pair of rotations) & 50.6 & 67.32 & 37.01 & 93.85 & −1.37 & −0.29 & −0.91 \\
2v-c5 & (21, 86) sil-or3\_\allowbreak{}008 & silanol orientation only (one further rotation) & 24.5 & 68.12 & 37.33 & 94.70 & −0.57 & +0.03 & −0.06 \\
2v-c5 & (25, 86) sil-oc000 & exposed protons (V1-O11 in place of V1-O1) and silanol orientation & 37.6 & 67.17 & 36.91 & 93.59 & −1.52 & −0.39 & −1.17 \\
2v-c5 & (25, 86) & exposed protons (V1-O11 in place of V1-O1) and silanol orientation (no rotation) & 220.2 & 63.89 & 35.99 & 90.91 & −4.80 & −1.31 & −3.85 \\
2v-c6 & (23, 26) & exposed protons; seed-0 & 374.2 & 65.59 & 35.93 & 91.15 & −0.06 & −0.13 & −0.28 \\
\end{longtable}

Configuration ground states used as reference.

\begin{longtable}[]{@{}lllll@{}}
\toprule\noalign{}
Config & State & $K$ & $G$ & $E$ \\
\midrule\noalign{}
\endhead
\bottomrule\noalign{}
\endlastfoot
2v-c0 & sil-o003 & 65.38 & 37.17 & 93.74 \\
2v-c1 & sil-oc022 & 64.44 & 36.00 & 91.05 \\
2v-c2 & sil-oc003 & 63.69 & 37.63 & 94.32 \\
2v-c3 & (25, 83) & 64.56 & 34.21 & 87.22 \\
2v-c4 & sil-or3\_\allowbreak{}007 & 62.67 & 37.40 & 93.59 \\
2v-c5 & (21, 86) sil-oc003 & 68.69 & 37.30 & 94.76 \\
2v-c6 & (26, 27) & 65.65 & 36.06 & 91.44 \\
2v-c7 & (27, 85) & 67.31 & 37.50 & 94.88 \\
\end{longtable}

In 2v-c4 the exposed protons are the same in all four structures, so the difference between the seed-0 structure and the configuration ground state (520.5~meV, $\Delta K$ +7.18~GPa) comes from the orientation of three lattice silanols alone. In the 2v-c2 state (20, 23, 24), $C_{55}$ is 11.6~GPa against 21.7~GPa in the configuration ground state, the a axis is 3.1~\% shorter and the volume 2.7~\% smaller.

\subsection{\texorpdfstring{Table S2. Summary of the same-structure potential error}{Table S2. Summary of the same-structure potential error}}\label{table-s2.-summary-of-the-same-structure-potential-error}

Valid configuration ground states that kept their hydrogen-bond network (Data S2); $n$ and exclusions as in Section 4.5 of the main text. Bias = mean signed error; $\rho$ = Spearman rank correlation with PBE-D3. The last two columns give the multiplicity-weighted spread over the same configurations from the potential and from PBE-D3. Values in GPa except $\rho$.

\begin{longtable}[]{@{}
  >{\raggedright\arraybackslash}p{(\linewidth - 20\tabcolsep) * \real{0.0909}}
  >{\centering\arraybackslash}p{(\linewidth - 20\tabcolsep) * \real{0.0909}}
  >{\centering\arraybackslash}p{(\linewidth - 20\tabcolsep) * \real{0.0909}}
  >{\centering\arraybackslash}p{(\linewidth - 20\tabcolsep) * \real{0.0909}}
  >{\centering\arraybackslash}p{(\linewidth - 20\tabcolsep) * \real{0.0909}}
  >{\centering\arraybackslash}p{(\linewidth - 20\tabcolsep) * \real{0.0909}}
  >{\centering\arraybackslash}p{(\linewidth - 20\tabcolsep) * \real{0.0909}}
  >{\centering\arraybackslash}p{(\linewidth - 20\tabcolsep) * \real{0.0909}}
  >{\centering\arraybackslash}p{(\linewidth - 20\tabcolsep) * \real{0.0909}}
  >{\centering\arraybackslash}p{(\linewidth - 20\tabcolsep) * \real{0.0909}}
  >{\centering\arraybackslash}p{(\linewidth - 20\tabcolsep) * \real{0.0909}}@{}}
\toprule\noalign{}
\begin{minipage}[b]{\linewidth}\centering
Property
\end{minipage} & \begin{minipage}[b]{\linewidth}\centering
Potential
\end{minipage} & \begin{minipage}[b]{\linewidth}\centering
$n$
\end{minipage} & \begin{minipage}[b]{\linewidth}\centering
Configurations
\end{minipage} & \begin{minipage}[b]{\linewidth}\centering
Bias
\end{minipage} & \begin{minipage}[b]{\linewidth}\centering
Bias-removed RMS
\end{minipage} & \begin{minipage}[b]{\linewidth}\centering
RMSE
\end{minipage} & \begin{minipage}[b]{\linewidth}\centering
MAE
\end{minipage} & \begin{minipage}[b]{\linewidth}\centering
$\rho$
\end{minipage} & \begin{minipage}[b]{\linewidth}\centering
Std (potential)
\end{minipage} & \begin{minipage}[b]{\linewidth}\centering
SD (DFT lowest states, accepted subset)
\end{minipage} \\
\midrule\noalign{}
\endhead
\bottomrule\noalign{}
\endlastfoot
$K$ & ORB & 7 & 2v-c1, 2v-c2, 2v-c3, 2v-c4, 2v-c5, 2v-c6, 2v-c7 & −1.18 & 0.80 & 1.43 & 1.18 & +0.86 & 2.29 & 2.00 \\
$K$ & MACE & 8 & 2v-c0, 2v-c1, 2v-c2, 2v-c3, 2v-c4, 2v-c5, 2v-c6, 2v-c7 & −4.66 & 2.75 & 5.41 & 4.66 & +0.98 & 4.10 & 1.85 \\
$K$ & BAM & 8 & 2v-c0, 2v-c1, 2v-c2, 2v-c3, 2v-c4, 2v-c5, 2v-c6, 2v-c7 & −2.00 & 0.71 & 2.12 & 2.00 & +0.90 & 2.40 & 1.85 \\
$K$ & CSH-MLP & 4 & 2v-c1, 2v-c5, 2v-c6, 2v-c7 & −0.60 & 1.31 & 1.44 & 1.31 & +1.00 & 3.08 & 1.70 \\
$G$ & ORB & 7 & 2v-c1, 2v-c2, 2v-c3, 2v-c4, 2v-c5, 2v-c6, 2v-c7 & −1.51 & 0.56 & 1.61 & 1.51 & +0.96 & 1.40 & 1.00 \\
$G$ & MACE & 8 & 2v-c0, 2v-c1, 2v-c2, 2v-c3, 2v-c4, 2v-c5, 2v-c6, 2v-c7 & −2.87 & 0.73 & 2.96 & 2.87 & +0.55 & 1.00 & 0.94 \\
$G$ & BAM & 8 & 2v-c0, 2v-c1, 2v-c2, 2v-c3, 2v-c4, 2v-c5, 2v-c6, 2v-c7 & −1.11 & 0.28 & 1.14 & 1.11 & +0.90 & 1.13 & 0.94 \\
$G$ & CSH-MLP & 4 & 2v-c1, 2v-c5, 2v-c6, 2v-c7 & −3.59 & 1.80 & 4.01 & 3.59 & −0.40 & 1.11 & 0.67 \\
$E$ & ORB & 7 & 2v-c1, 2v-c2, 2v-c3, 2v-c4, 2v-c5, 2v-c6, 2v-c7 & −3.50 & 1.21 & 3.71 & 3.50 & +0.96 & 3.16 & 2.21 \\
$E$ & MACE & 8 & 2v-c0, 2v-c1, 2v-c2, 2v-c3, 2v-c4, 2v-c5, 2v-c6, 2v-c7 & −7.19 & 1.90 & 7.44 & 7.19 & +0.67 & 2.26 & 2.08 \\
$E$ & BAM & 8 & 2v-c0, 2v-c1, 2v-c2, 2v-c3, 2v-c4, 2v-c5, 2v-c6, 2v-c7 & −2.82 & 0.64 & 2.89 & 2.82 & +0.93 & 2.49 & 2.08 \\
$E$ & CSH-MLP & 4 & 2v-c1, 2v-c5, 2v-c6, 2v-c7 & −7.95 & 3.90 & 8.86 & 7.95 & −0.20 & 2.56 & 1.77 \\
\end{longtable}

Without 2v-c2, the MACE+D3 bias-removed RMS error in $K$ is 0.77~GPa ($n = 7$), so the 2v-c2 configuration ground state (error −11.68~GPa, Data S2) sets the MACE+D3 value. The ratio of the DFT spread of the proton-averaged configuration moduli on the accepted subset (ORB 1.90, MACE 1.76, BAM 1.76, CSH-MLP 1.69~GPa) to the bias-removed RMS error is 2.4 (ORB+D3, $n = 7$), 0.64 (MACE+D3, $n = 8$), 2.5 (BAM+D3, $n = 8$) and 1.3 (CSH-MLP, $n = 4$), with 95~\% bootstrap intervals 0.92--7.9, 0.24--5.2, 1.3--3.8 and 0.50--3.9 (10\,000 resamples, seed 20261123, exclusions applied after each draw; 811 CSH-MLP resamples with fewer than two distinct structures discarded).

\textbf{Own-weight comparison (Table 2).} Entries are the 300~K configuration weights before / after excluding invalid tensors (Section 4.11 of the main text).

\begin{longtable}[]{@{}
  >{\raggedright\arraybackslash}p{(\linewidth - 10\tabcolsep) * \real{0.1667}}
  >{\centering\arraybackslash}p{(\linewidth - 10\tabcolsep) * \real{0.1667}}
  >{\centering\arraybackslash}p{(\linewidth - 10\tabcolsep) * \real{0.1667}}
  >{\centering\arraybackslash}p{(\linewidth - 10\tabcolsep) * \real{0.1667}}
  >{\centering\arraybackslash}p{(\linewidth - 10\tabcolsep) * \real{0.1667}}
  >{\centering\arraybackslash}p{(\linewidth - 10\tabcolsep) * \real{0.1667}}@{}}
\toprule\noalign{}
\begin{minipage}[b]{\linewidth}\centering
Configuration
\end{minipage} & \begin{minipage}[b]{\linewidth}\centering
DFT
\end{minipage} & \begin{minipage}[b]{\linewidth}\centering
ORB
\end{minipage} & \begin{minipage}[b]{\linewidth}\centering
MACE
\end{minipage} & \begin{minipage}[b]{\linewidth}\centering
BAM
\end{minipage} & \begin{minipage}[b]{\linewidth}\centering
CSH-MLP
\end{minipage} \\
\midrule\noalign{}
\endhead
\bottomrule\noalign{}
\endlastfoot
2v-c0 & 2.28e-07 / 2.28e-07 & 1.96e-07 / 0 & 8.28e-06 / 8.28e-06 & 3.73e-07 / 3.73e-07 & 1.52e-05 / 1.52e-05 \\
2v-c1 & 4.05e-18 / 4.05e-18 & 3.92e-18 / 3.92e-18 & 5.35e-18 / 5.35e-18 & 7.17e-18 / 7.17e-18 & 2.54e-13 / 2.54e-13 \\
2v-c2 & 0.986 / 0.986 & 0.983 / 0.983 & 0.998 / 0.998 & 0.920 / 0.920 & 0.000839 / 0 \\
2v-c3 & 7.98e-09 / 7.98e-09 & 4.58e-09 / 4.58e-09 & 3.25e-09 / 3.25e-09 & 9.73e-09 / 9.73e-09 & 2.3e-09 / 0 \\
2v-c4 & 0.0135 / 0.0135 & 0.0167 / 0.0167 & 0.00157 / 0.00157 & 0.0802 / 0.0802 & 0.999 / 1 \\
2v-c5 & 8.6e-13 / 8.6e-13 & 1.12e-12 / 1.12e-12 & 3.46e-11 / 3.46e-11 & 1.62e-12 / 1.62e-12 & 3.76e-09 / 3.76e-09 \\
2v-c6 & 3.01e-08 / 3.01e-08 & 2.68e-08 / 2.68e-08 & 1.19e-06 / 1.19e-06 & 6.13e-08 / 6.13e-08 & 1.2e-06 / 1.2e-06 \\
2v-c7 & 3.78e-08 / 3.78e-08 & 1.46e-08 / 1.46e-08 & 1.79e-09 / 1.79e-09 & 3.98e-08 / 3.98e-08 & 2.92e-08 / 2.93e-08 \\
Rejected mass & 0 & 1.96e-07 & 0 & 0 & 0.000839 \\
\end{longtable}

\subsection{\texorpdfstring{Table S3. Numerical checks of the PBE-D3 reference}{Table S3. Numerical checks of the PBE-D3 reference}}\label{table-s3.-numerical-checks-of-the-pbe-d3-reference}

\begin{enumerate}
\def\labelenumi{(\alph{enumi})}
\tightlist
\item
  Defect-free cell (62 atoms). Change relative to the reference setting (ultrasoft pseudopotentials, 60/480~Ry, Γ point; $K = 77.8$, $G = 41.4$, $E = 105.4$~GPa). Moduli in GPa, linear compressibilities $\beta$ in TPa⁻¹.
\end{enumerate}

\begin{longtable}[]{@{}lllllll@{}}
\toprule\noalign{}
Setting changed & $\Delta K$ & $\Delta G$ & $\Delta E_\mathrm{Y}$ & $\Delta\beta_x$ & $\Delta\beta_y$ & $\Delta\beta_z$ \\
\midrule\noalign{}
\endhead
\bottomrule\noalign{}
\endlastfoot
Cutoffs 80/640~Ry & −1.0 & −0.5 & −1.2 & +0.02 & −0.04 & +0.22 \\
PAW pseudopotentials (pslibrary 1.0.0) & +0.2 & +0.1 & +0.3 & +0.00 & −0.00 & −0.04 \\
Norm-conserving PseudoDojo, 100/400~Ry & −1.0 & −0.1 & −0.3 & +0.04 & −0.05 & +0.23 \\
k-point grid 2 × 3 × 3 & +2.1 & +0.1 & +0.5 & +0.11 & −0.35 & −0.17 \\
\end{longtable}

\begin{enumerate}
\def\labelenumi{(\alph{enumi})}
\setcounter{enumi}{1}
\tightlist
\item
  Defective cells, Γ point replaced by a 1 × 3 × 3 grid (k-point spacing 0.3~Å⁻¹) on the same structure.
\end{enumerate}

\begin{longtable}[]{@{}
  >{\raggedright\arraybackslash}p{(\linewidth - 10\tabcolsep) * \real{0.1667}}
  >{\centering\arraybackslash}p{(\linewidth - 10\tabcolsep) * \real{0.1667}}
  >{\centering\arraybackslash}p{(\linewidth - 10\tabcolsep) * \real{0.1667}}
  >{\centering\arraybackslash}p{(\linewidth - 10\tabcolsep) * \real{0.1667}}
  >{\centering\arraybackslash}p{(\linewidth - 10\tabcolsep) * \real{0.1667}}
  >{\centering\arraybackslash}p{(\linewidth - 10\tabcolsep) * \real{0.1667}}@{}}
\toprule\noalign{}
\begin{minipage}[b]{\linewidth}\centering
Structure
\end{minipage} & \begin{minipage}[b]{\linewidth}\centering
Status after the silanol search
\end{minipage} & \begin{minipage}[b]{\linewidth}\centering
$\Delta K$
\end{minipage} & \begin{minipage}[b]{\linewidth}\centering
$\Delta G$
\end{minipage} & \begin{minipage}[b]{\linewidth}\centering
$\Delta E_\mathrm{Y}$
\end{minipage} & \begin{minipage}[b]{\linewidth}\centering
$\Delta\beta_y$
\end{minipage} \\
\midrule\noalign{}
\endhead
\bottomrule\noalign{}
\endlastfoot
2v-c1 (20, 26) & before the silanol search (267~meV above the 2v-c1 configuration ground state) & +0.84 & +0.29 & +0.80 & −0.21 \\
2v-c2 (24, 27) & 246.5~meV above the 2v-c2 configuration ground state & +0.37 & −0.57 & −1.12 & −0.47 \\
2v-c4 (81, 85) & 520.5~meV above the 2v-c4 configuration ground state & +0.92 & −0.32 & −0.48 & −0.23 \\
2v-c2 sil-oc003 & lowest structure found, two vacancies (geometry also relaxed with the grid) & −0.75 & −0.15 & −0.49 & −0.45 \\
3v-c10 sil-oc000 & lowest structure found, three vacancies (geometry also relaxed with the grid) & +0.11 & −0.71 & −1.48 & −0.19 \\
\end{longtable}

$\Delta\beta_x$ and $\Delta\beta_z$ are +0.05 to +0.23 and −0.19 to +0.20~TPa⁻¹ in the fixed-geometry structures, +0.31 and +0.44~TPa⁻¹ for 2v-c2 and +0.14 and +0.05~TPa⁻¹ for 3v-c10. The largest asymmetry of the k-point tensor is 4.1~GPa for 2v-c2 (1.6~GPa at the Γ point) and 0.65~GPa for 3v-c10. The change in $\beta_y$ is as large as the spread of $\beta_y$ over the configuration ground states (0.42~TPa⁻¹).

\begin{enumerate}
\def\labelenumi{(\alph{enumi})}
\setcounter{enumi}{2}
\tightlist
\item
  Further tests on defective cells (PBE-D3), each changing one setting.
\end{enumerate}

\begin{longtable}[]{@{}
  >{\raggedright\arraybackslash}p{(\linewidth - 10\tabcolsep) * \real{0.1667}}
  >{\centering\arraybackslash}p{(\linewidth - 10\tabcolsep) * \real{0.1667}}
  >{\centering\arraybackslash}p{(\linewidth - 10\tabcolsep) * \real{0.1667}}
  >{\centering\arraybackslash}p{(\linewidth - 10\tabcolsep) * \real{0.1667}}
  >{\centering\arraybackslash}p{(\linewidth - 10\tabcolsep) * \real{0.1667}}
  >{\centering\arraybackslash}p{(\linewidth - 10\tabcolsep) * \real{0.1667}}@{}}
\toprule\noalign{}
\begin{minipage}[b]{\linewidth}\centering
Structure
\end{minipage} & \begin{minipage}[b]{\linewidth}\centering
Setting changed
\end{minipage} & \begin{minipage}[b]{\linewidth}\centering
$\Delta K$
\end{minipage} & \begin{minipage}[b]{\linewidth}\centering
$\Delta G$
\end{minipage} & \begin{minipage}[b]{\linewidth}\centering
$\Delta E_\mathrm{Y}$
\end{minipage} & \begin{minipage}[b]{\linewidth}\centering
Other
\end{minipage} \\
\midrule\noalign{}
\endhead
\bottomrule\noalign{}
\endlastfoot
2v-c2 sil-oc003 & cutoffs 80/640~Ry (elastic tensor, Γ) & +0.09 & +0.44 & +0.94 & $\Delta\beta_x$, $\Delta\beta_y$, $\Delta\beta_z$ −0.12, +0.07, −0.05~TPa⁻¹; basin audit no flag \\
3v-c10 sil-oc000 & cutoffs 80/640~Ry (elastic tensor, Γ) & −0.97 & −0.24 & −0.74 & $\Delta\beta_x$, $\Delta\beta_y$, $\Delta\beta_z$ +0.06, +0.04, +0.17~TPa⁻¹; basin audit no flag \\
2v-c2 sil-oc003 & strain amplitude $\delta = 0.5$~\% (elastic tensor, Γ) & −0.53 & −0.28 & −0.72 & $\Delta\beta_x$, $\Delta\beta_y$, $\Delta\beta_z$ +0.15, −0.12, +0.14~TPa⁻¹; basin audit no flag \\
2v-c2 sil-oc003, 2v-c4 sil-or3\_\allowbreak{}007, 3v-c10 sil-oc000 & charge-density cutoff 720~Ry at a wavefunction cutoff of 60~Ry (single points, Γ) & n/a & n/a & n/a & total energies +2.5 to +2.7~meV per cell; $\Delta E$(2v-c4 − 2v-c2) changes by −0.14~meV; stress not compared \\
2v-c2, 2v-c4; 3v-c10, 3v-c12, 3v-c3 (configuration ground states) & PseudoDojo norm-conserving pseudopotentials, 100/400~Ry, 1 × 3 × 3 (single points, same geometries) & n/a & n/a & n/a & 2v-c4 − 2v-c2 85.6~meV (default set 110.9); 3v-c12 − 3v-c10 140.8, 3v-c3 − 3v-c10 153.2~meV (132.6, 139.0); lowest configuration unchanged \\
\end{longtable}

\subsection{\texorpdfstring{Table S4. Cell-size check with the potentials}{Table S4. Cell-size check with the potentials}}\label{table-s4.-cell-size-check-with-the-potentials}

$K$ in GPa as multiplicity-weighted mean ± spread over the valid tensors. Spread ratio = spread in 2 × 2 × 1 / spread in 2 × 1 × 1, with a 95~\% bootstrap interval over the 2 × 2 × 1 sample. Shift = change of the mean $K$.

\begin{enumerate}
\def\labelenumi{(\alph{enumi})}
\tightlist
\item
  The set used in the main text, all eight 2 × 1 × 1 configurations against a 30-configuration subset of the 2 × 2 × 1 sample.
\end{enumerate}

\begin{longtable}[]{@{}
  >{\raggedright\arraybackslash}p{(\linewidth - 14\tabcolsep) * \real{0.1250}}
  >{\centering\arraybackslash}p{(\linewidth - 14\tabcolsep) * \real{0.1250}}
  >{\centering\arraybackslash}p{(\linewidth - 14\tabcolsep) * \real{0.1250}}
  >{\centering\arraybackslash}p{(\linewidth - 14\tabcolsep) * \real{0.1250}}
  >{\centering\arraybackslash}p{(\linewidth - 14\tabcolsep) * \real{0.1250}}
  >{\centering\arraybackslash}p{(\linewidth - 14\tabcolsep) * \real{0.1250}}
  >{\centering\arraybackslash}p{(\linewidth - 14\tabcolsep) * \real{0.1250}}
  >{\centering\arraybackslash}p{(\linewidth - 14\tabcolsep) * \real{0.1250}}@{}}
\toprule\noalign{}
\begin{minipage}[b]{\linewidth}\centering
Potential
\end{minipage} & \begin{minipage}[b]{\linewidth}\centering
2 × 1 × 1 (118 atoms): valid / total
\end{minipage} & \begin{minipage}[b]{\linewidth}\centering
$K$
\end{minipage} & \begin{minipage}[b]{\linewidth}\centering
2 × 2 × 1 (236 atoms): valid / 30
\end{minipage} & \begin{minipage}[b]{\linewidth}\centering
$K$
\end{minipage} & \begin{minipage}[b]{\linewidth}\centering
Spread change
\end{minipage} & \begin{minipage}[b]{\linewidth}\centering
Spread ratio {[}95~\%{]}
\end{minipage} & \begin{minipage}[b]{\linewidth}\centering
Shift of mean $K$
\end{minipage} \\
\midrule\noalign{}
\endhead
\bottomrule\noalign{}
\endlastfoot
ORB+D3 & 8 / 8 & 61.50 ± 3.82 & 23 / 30 & 64.24 ± 2.14 & −44~\% & 0.56 {[}0.36--0.75{]} & +2.7 \\
MACE+D3 & 7 / 8 & 60.86 ± 3.17 & 27 / 30 & 62.46 ± 1.67 & −47~\% & 0.53 {[}0.40--0.62{]} & +1.6 \\
BAM+D3 & 8 / 8 & 60.98 ± 4.91 & 24 / 30 & 63.74 ± 2.26 & −54~\% & 0.46 {[}0.30--0.60{]} & +2.8 \\
CSH-MLP & 8 / 8 & 64.85 ± 2.60 & 28 / 30 & 66.12 ± 2.33 & −10~\% & 0.90 {[}0.67--1.09{]} & +1.3 \\
\end{longtable}

With MACE+D3 the spread of $G$ is 1.15~GPa in both cells.

\begin{enumerate}
\def\labelenumi{(\alph{enumi})}
\setcounter{enumi}{1}
\tightlist
\item
  The full sample of 94 unique 2 × 2 × 1 configurations (120 drawn from 1820 combinations, seed 0), ORB+D3 and CSH-MLP only.
\end{enumerate}

\begin{longtable}[]{@{}
  >{\raggedright\arraybackslash}p{(\linewidth - 12\tabcolsep) * \real{0.1429}}
  >{\centering\arraybackslash}p{(\linewidth - 12\tabcolsep) * \real{0.1429}}
  >{\centering\arraybackslash}p{(\linewidth - 12\tabcolsep) * \real{0.1429}}
  >{\centering\arraybackslash}p{(\linewidth - 12\tabcolsep) * \real{0.1429}}
  >{\centering\arraybackslash}p{(\linewidth - 12\tabcolsep) * \real{0.1429}}
  >{\centering\arraybackslash}p{(\linewidth - 12\tabcolsep) * \real{0.1429}}
  >{\centering\arraybackslash}p{(\linewidth - 12\tabcolsep) * \real{0.1429}}@{}}
\toprule\noalign{}
\begin{minipage}[b]{\linewidth}\centering
Potential
\end{minipage} & \begin{minipage}[b]{\linewidth}\centering
2 × 1 × 1: valid / total
\end{minipage} & \begin{minipage}[b]{\linewidth}\centering
$K$
\end{minipage} & \begin{minipage}[b]{\linewidth}\centering
2 × 2 × 1: valid / 94
\end{minipage} & \begin{minipage}[b]{\linewidth}\centering
$K$
\end{minipage} & \begin{minipage}[b]{\linewidth}\centering
Spread change
\end{minipage} & \begin{minipage}[b]{\linewidth}\centering
Shift of mean $K$
\end{minipage} \\
\midrule\noalign{}
\endhead
\bottomrule\noalign{}
\endlastfoot
ORB+D3 & 8 / 8 & 61.50 ± 3.82 & 78 / 94 & 65.10 ± 2.06 (range 57.0--70.4) & −46~\% & +3.6 \\
CSH-MLP & 8 / 8 & 64.85 ± 2.60 & 86 / 94 & 66.52 ± 2.63 & +1~\% & +1.7 \\
\end{longtable}

With ORB+D3 the unweighted standard deviation of $G$ is 1.62~GPa in the smaller cell and 1.27~GPa in the larger one.

\subsection{\texorpdfstring{Table S5. Tipping-point analysis at $T_\mathrm{f} = 300$~K (PBE-D3)}{Table S5. Tipping-point analysis at Tf = 300 K (PBE-D3)}}\label{table-s5.-tipping-point-analysis-at-t-300-k-pbe-d3}

The 1 × 3 × 3 energy of one competing configuration was shifted by $\delta_E$ (negative = competitor more stable) at fixed configuration moduli, and the weight of the original lowest configuration and $\langle K\rangle$ ± spread (GPa) were recomputed without vibrational terms. Gaps before the shift are 110.9 (2v-c4 − 2v-c2), 395.0 (2v-c0 − 2v-c2), 132.6 (3v-c12 − 3v-c10) and 139.0~meV (3v-c3 − 3v-c10). Selected rows of 61 (5~meV steps); thresholds in the main text were interpolated between rows.

\begin{longtable}[]{@{}
  >{\raggedright\arraybackslash}p{(\linewidth - 12\tabcolsep) * \real{0.1429}}
  >{\centering\arraybackslash}p{(\linewidth - 12\tabcolsep) * \real{0.1429}}
  >{\centering\arraybackslash}p{(\linewidth - 12\tabcolsep) * \real{0.1429}}
  >{\centering\arraybackslash}p{(\linewidth - 12\tabcolsep) * \real{0.1429}}
  >{\centering\arraybackslash}p{(\linewidth - 12\tabcolsep) * \real{0.1429}}
  >{\centering\arraybackslash}p{(\linewidth - 12\tabcolsep) * \real{0.1429}}
  >{\centering\arraybackslash}p{(\linewidth - 12\tabcolsep) * \real{0.1429}}@{}}
\toprule\noalign{}
\begin{minipage}[b]{\linewidth}\centering
$\delta_E$ (meV)
\end{minipage} & \begin{minipage}[b]{\linewidth}\centering
2v-c4 shifted: $w$(2v-c2)
\end{minipage} & \begin{minipage}[b]{\linewidth}\centering
$\langle K\rangle$
\end{minipage} & \begin{minipage}[b]{\linewidth}\centering
3v-c12 shifted: $w$(3v-c10)
\end{minipage} & \begin{minipage}[b]{\linewidth}\centering
$\langle K\rangle$
\end{minipage} & \begin{minipage}[b]{\linewidth}\centering
3v-c3 shifted: $w$(3v-c10)
\end{minipage} & \begin{minipage}[b]{\linewidth}\centering
$\langle K\rangle$
\end{minipage} \\
\midrule\noalign{}
\endhead
\bottomrule\noalign{}
\endlastfoot
−150 & 0.181 & 62.91 ± 0.37 & 0.337 & 62.10 ± 1.21 & 0.394 & 61.82 ± 1.60 \\
−140 & 0.245 & 62.97 ± 0.41 & 0.428 & 62.33 ± 1.27 & 0.488 & 62.13 ± 1.64 \\
−135 & 0.283 & 63.01 ± 0.43 & 0.475 & 62.46 ± 1.28 & 0.536 & 62.29 ± 1.63 \\
−130 & 0.323 & 63.05 ± 0.45 & 0.523 & 62.58 ± 1.28 & 0.583 & 62.44 ± 1.61 \\
−125 & 0.367 & 63.09 ± 0.46 & 0.571 & 62.70 ± 1.27 & 0.629 & 62.59 ± 1.58 \\
−115 & 0.461 & 63.18 ± 0.48 & 0.661 & 62.93 ± 1.22 & 0.713 & 62.87 ± 1.48 \\
−110 & 0.509 & 63.23 ± 0.48 & 0.702 & 63.04 ± 1.17 & 0.750 & 62.99 ± 1.41 \\
−100 & 0.604 & 63.32 ± 0.47 & 0.775 & 63.23 ± 1.07 & 0.813 & 63.20 ± 1.27 \\
−75 & 0.800 & 63.51 ± 0.38 & 0.897 & 63.54 ± 0.78 & 0.915 & 63.53 ± 0.89 \\
−50 & 0.913 & 63.61 ± 0.27 & 0.954 & 63.69 ± 0.54 & 0.961 & 63.69 ± 0.60 \\
−25 & 0.965 & 63.66 ± 0.18 & 0.978 & 63.75 ± 0.38 & 0.980 & 63.75 ± 0.41 \\
0 & 0.986 & 63.68 ± 0.11 & 0.987 & 63.77 ± 0.30 & 0.987 & 63.77 ± 0.30 \\
+25 & 0.995 & 63.69 ± 0.07 & 0.991 & 63.78 ± 0.25 & 0.990 & 63.78 ± 0.24 \\
+50 & 0.998 & 63.69 ± 0.04 & 0.992 & 63.78 ± 0.24 & 0.991 & 63.78 ± 0.22 \\
+100 & 1.000 & 63.70 ± 0.02 & 0.993 & 63.79 ± 0.23 & 0.992 & 63.78 ± 0.20 \\
+150 & 1.000 & 63.70 ± 0.01 & 0.993 & 63.79 ± 0.22 & 0.992 & 63.79 ± 0.20 \\
\end{longtable}

\begin{longtable}[]{@{}
  >{\raggedright\arraybackslash}p{(\linewidth - 8\tabcolsep) * \real{0.2000}}
  >{\centering\arraybackslash}p{(\linewidth - 8\tabcolsep) * \real{0.2000}}
  >{\centering\arraybackslash}p{(\linewidth - 8\tabcolsep) * \real{0.2000}}
  >{\centering\arraybackslash}p{(\linewidth - 8\tabcolsep) * \real{0.2000}}
  >{\centering\arraybackslash}p{(\linewidth - 8\tabcolsep) * \real{0.2000}}@{}}
\toprule\noalign{}
\begin{minipage}[b]{\linewidth}\centering
Summary
\end{minipage} & \begin{minipage}[b]{\linewidth}\centering
2v-c4 shifted
\end{minipage} & \begin{minipage}[b]{\linewidth}\centering
2v-c0 shifted
\end{minipage} & \begin{minipage}[b]{\linewidth}\centering
3v-c12 shifted
\end{minipage} & \begin{minipage}[b]{\linewidth}\centering
3v-c3 shifted
\end{minipage} \\
\midrule\noalign{}
\endhead
\bottomrule\noalign{}
\endlastfoot
$\delta_E$ at which the lowest configuration falls below 0.5 & −111~meV & none in ±150~meV & −132.4~meV & −138.8~meV \\
Range of $\langle K\rangle$ over −150 to +150~meV (GPa) & 62.91--63.70 & 63.68 & 62.10--63.79 & 61.82--63.79 \\
\end{longtable}

\section{\texorpdfstring{Supplementary Figures}{Supplementary Figures}}\label{supplementary-figures}

\begin{figure}[H]\centering
\includegraphics[width=0.82\textwidth]{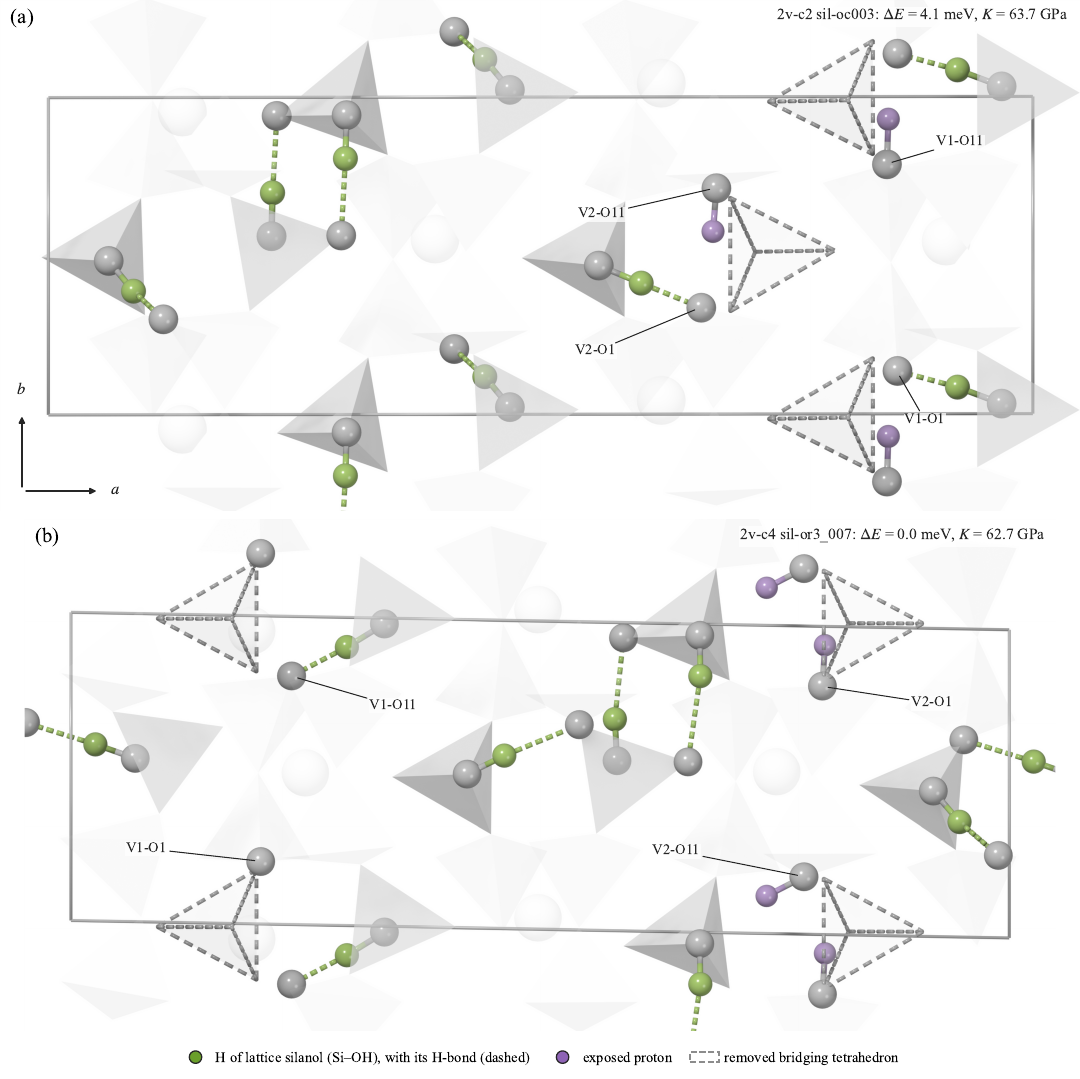}
\par\vspace{0.4em}{\small\raggedright\textbf{Fig. S1.} Configuration ground states of (a) 2v-c2 (sil-oc003) and (b) 2v-c4 (sil-or3\_\allowbreak{}007) with two bridging vacancies in the 2 × 1 × 1 supercell of tobermorite 9~Å. View along $c^*$ onto the interlayer, with $a$ to the right and $b$ upwards; only the tetrahedra of the two silicate surfaces that face the interlayer are drawn. Dashed tetrahedra, removed bridging tetrahedra; labels, exposed oxygens by vacancy (V1, V2) and Merlino site (O1, O11). Purple spheres, the two exposed protons; green spheres, hydrogens of the six lattice silanols, with their hydrogen bonds dashed (H···O ≤ 2.6~Å). $\Delta E$ is the Γ-point energy relative to 2v-c4 sil-or3\_\allowbreak{}007 (Data S1); with the 1 × 3 × 3 energies of Data S7a, 2v-c2 sil-oc003 is the lowest structure. $K$ is the PBE-D3 Hill bulk modulus at the Γ point.\par}
\end{figure}
\begin{figure}[H]\centering
\includegraphics[width=0.8\textwidth]{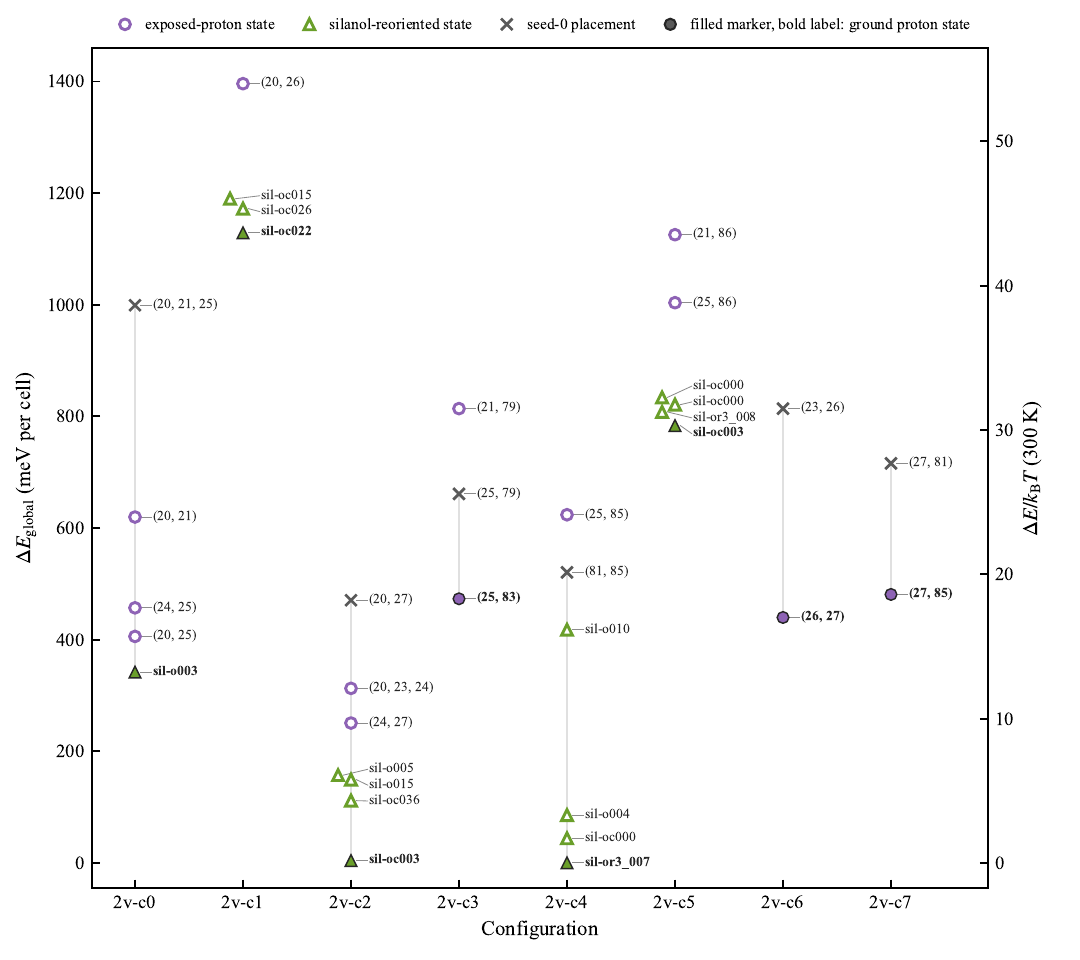}
\par\vspace{0.4em}{\small\raggedright\textbf{Fig. S2.} Γ-point energy of all 35 converged PBE-D3 structures with two vacancies, grouped by configuration and labelled with their state as in Data S1. Circles, exposed-proton states (label = protonated exposed oxygens); triangles, silanol-reoriented states (label = sil- tag); crosses, seed-0 placements; filled markers and bold labels, configuration ground states. $\Delta E_\mathrm{global}$ is relative to the structure of lowest Γ-point energy (2v-c4 sil-or3\_\allowbreak{}007); the right axis gives it in units of $k_\mathrm{B}T$ at 300~K. Grey vertical lines join the seed-0 structure and the configuration ground state of each configuration. In 2v-c5 the upper sil-oc000 belongs to the parent (21, 86) and the lower one to (25, 86) (Supplementary Note 2).\par}
\end{figure}
\begin{figure}[H]\centering
\includegraphics[width=1.0\textwidth]{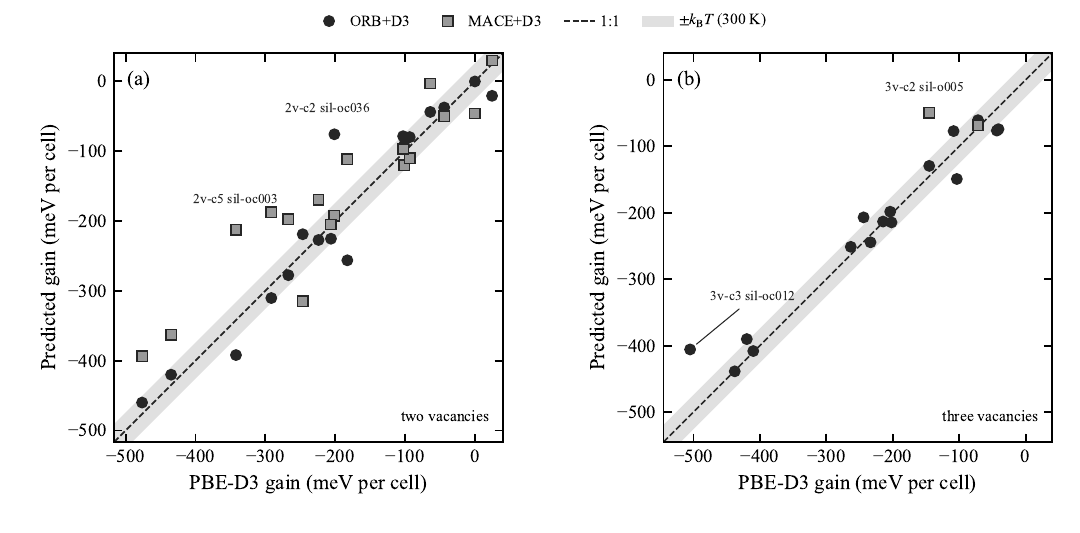}
\par\vspace{0.4em}{\small\raggedright\textbf{Fig. S3.} Energy gain of lattice-silanol reorientation predicted by the screen against the PBE-D3 gain, (a) two vacancies and (b) three vacancies. Gain = energy of the reoriented structure minus that of its parent (meV per cell; negative = lower). Filled circles, ORB+D3; grey squares, MACE+D3. The dashed line is 1:1 and the grey band $\pm k_\mathrm{B}T$ at 300~K about it. Labels identify the largest deviation for each screen in each panel. Panel (a) includes the later 2v-c1 and 2v-c5 candidates with gains relative to their own parents. In (b) the stage-2 combinations were screened with ORB+D3 only. The largest ORB+D3 deviations are 125.2~meV for 2v-c2 sil-oc036 in (a) and 99.3~meV for 3v-c3 sil-oc012 in (b).\par}
\end{figure}
\begin{figure}[H]\centering
\includegraphics[width=1.0\textwidth]{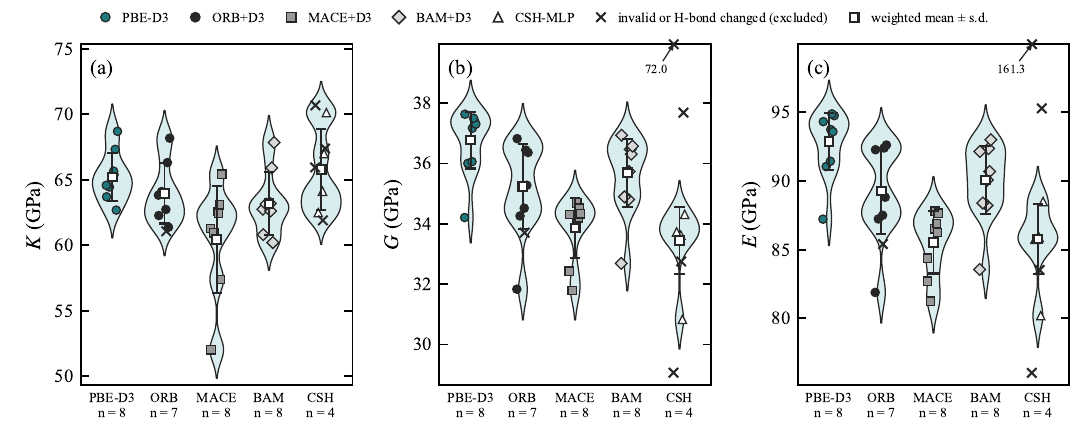}
\par\vspace{0.4em}{\small\raggedright\textbf{Fig. S4.} Bulk (a), shear (b) and Young\textquotesingle s (c) moduli of the eight configuration ground states with two vacancies, from PBE-D3 and from the four potentials relaxed from the same PBE-D3 structures. Violins, kernel densities weighted by configuration multiplicity; squares with bars, weighted mean ± spread; $n$, number of structures in each violin. Crosses are structures left out because the tensor failed the quality checks or a hydrogen bond changed (2v-c0 for ORB+D3; 2v-c0, 2v-c2, 2v-c3 and 2v-c4 for CSH-MLP). Arrows mark CSH-MLP values for 2v-c2 sil-oc003 beyond the axis ($G = 72.0$~GPa, $E = 161.3$~GPa; invalid tensor). Weighted $K$ over the configuration ground states is PBE-D3 65.21 ± 1.85, ORB+D3 63.94 ± 2.29, MACE+D3 60.42 ± 4.10, BAM+D3 63.15 ± 2.40 and CSH-MLP 65.77 ± 3.08~GPa.\par}
\end{figure}
\begin{figure}[H]\centering
\includegraphics[width=1.0\textwidth]{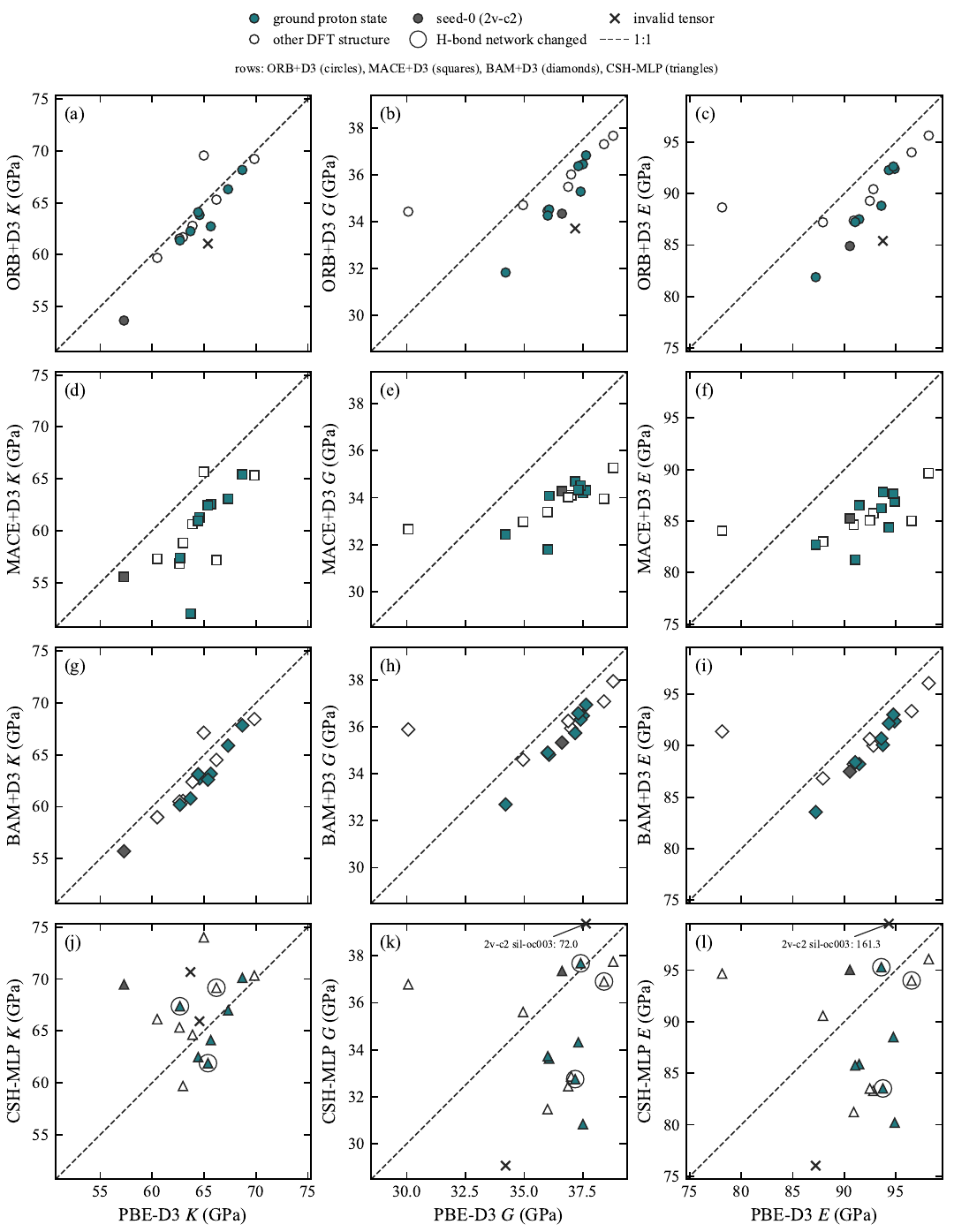}
\par\vspace{0.4em}{\small\raggedright\textbf{Fig. S5.} $K$, $G$ and $E$ from each potential against PBE-D3 on the same 16 structures with two vacancies, ORB+D3 (a--c, circles), MACE+D3 (d--f, squares), BAM+D3 (g--i, diamonds) and CSH-MLP (j--l, triangles). Each potential was relaxed from the final PBE-D3 structure. Teal fill, configuration ground state; white fill, other DFT structures; dark grey fill, 2v-c2 seed-0. Crosses are invalid tensors (2v-c0 sil-o003 for ORB+D3; 2v-c3 (25, 83) and 2v-c2 sil-oc003 for CSH-MLP, the latter beyond the axis in (k) and (l) with its value given); open rings mark structures whose hydrogen-bond network changed during the relaxation (CSH-MLP, 2v-c0 sil-o003, 2v-c2 (24, 27) and 2v-c4 sil-or3\_\allowbreak{}007). The dashed line is 1:1.\par}
\end{figure}
\begin{figure}[H]\centering
\includegraphics[width=1.0\textwidth]{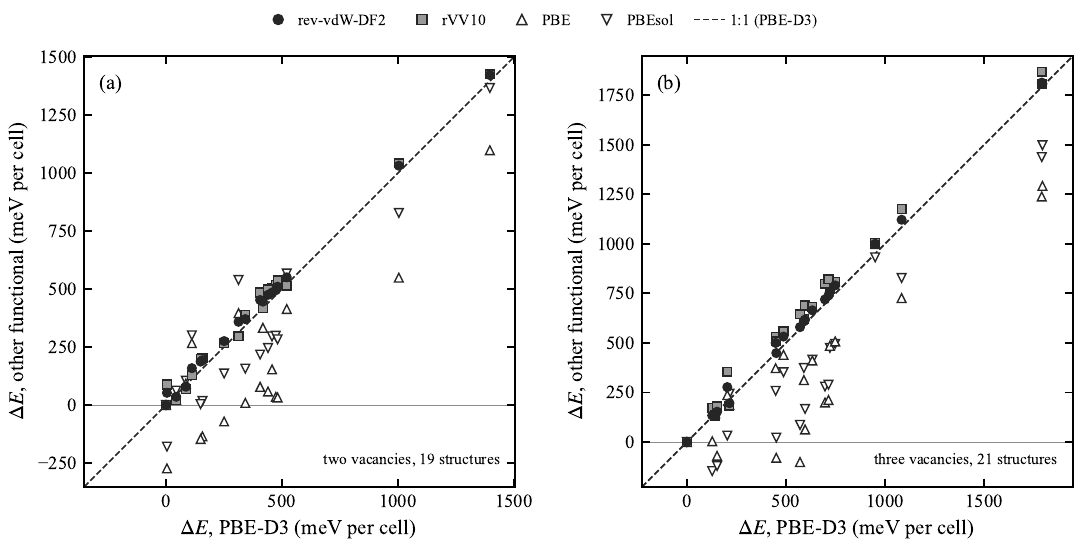}
\par\vspace{0.4em}{\small\raggedright\textbf{Fig. S6.} Relative energies with four other exchange-correlation functionals against PBE-D3, all as Γ-point single points on the PBE-D3 geometries. (a) Two vacancies, 19 structures, relative to 2v-c4 sil-or3\_\allowbreak{}007; (b) three vacancies, 21 structures, relative to 3v-c10 sil-oc000. Filled markers are the functionals with a van der Waals term (rev-vdW-DF2, rVV10), open markers those without (PBE, PBEsol). The dashed line is 1:1. Spearman rank correlation with PBE-D3, (a) rev-vdW-DF2 +1.00, rVV10 +0.99, PBEsol +0.81, PBE +0.64; (b) +0.99, +0.99, +0.91, +0.77. The two-vacancy panel includes the 2v-c1 and 2v-c5 parents tested before the later search. Data S7c gives the comparison with the 1 × 3 × 3 k-point mesh on the tested subset.\par}
\end{figure}
\begin{figure}[H]\centering
\includegraphics[width=0.75\textwidth]{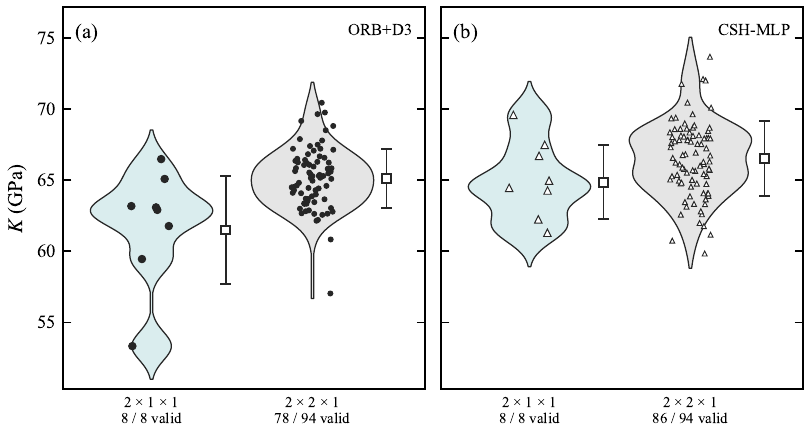}
\par\vspace{0.4em}{\small\raggedright\textbf{Fig. S7.} Earlier version of the cell-size check, $K$ with the seed-0 proton placement in the 2 × 1 × 1 supercell with two vacancies (118 atoms, all eight configurations, teal) and in the 2 × 2 × 1 supercell with four vacancies (236 atoms, 94 unique configurations from a random sample of 120 of the 1820 combinations, grey), for (a) ORB+D3 and (b) CSH-MLP. Violins, multiplicity-weighted kernel densities of the valid tensors; squares with bars, weighted mean ± spread (values in Table S4(b)). Fig. 10 of the main text gives the four-potential comparison on a 30-configuration subset.\par}
\end{figure}
\begin{figure}[H]\centering
\includegraphics[width=1.0\textwidth]{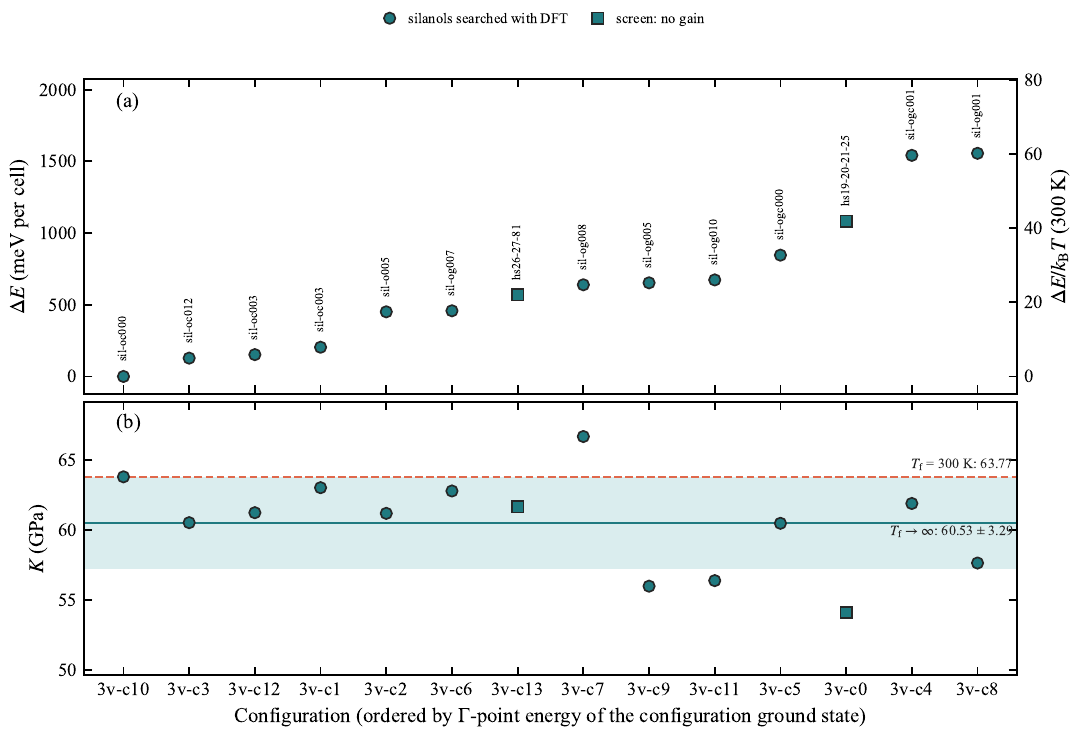}
\par\vspace{0.4em}{\small\raggedright\textbf{Fig. S8.} Three vacancies (Ca₂₀Si₂₁O₆₆H₈, 115 atoms). (a) Γ-point PBE-D3 energy of the configuration ground state of each of the 14 configurations, relative to 3v-c10 sil-oc000, with the structure named above each marker and the right axis in units of $k_\mathrm{B}T$ at 300~K; (b) $K$ of the same structures. Configurations are ordered by Γ-point energy. Circles, lattice silanols searched with DFT; squares, the ORB+D3 screen found no lower orientation (3v-c13, 3v-c0). In (b) the solid line and band are the reference-case mean ± spread ($T_\mathrm{f} \to \infty$) and the dashed line the mean at $T_\mathrm{f} = 300$~K. Data S7a gives the 1 × 3 × 3 energies.\par}
\end{figure}
\begin{figure}[H]\centering
\includegraphics[width=0.9\textwidth]{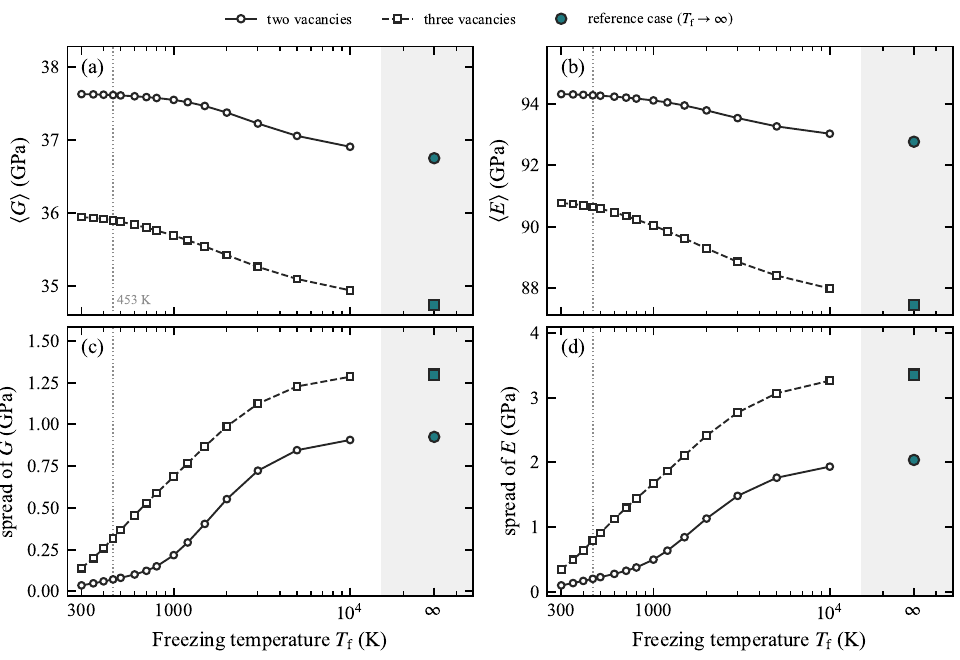}
\par\vspace{0.4em}{\small\raggedright\textbf{Fig. S9.} Mean (a, b) and spread (c, d) of $G$ and $E$ against the freezing temperature $T_\mathrm{f}$ of the vacancy distribution, for two vacancies (circles, solid line) and three vacancies (squares, dashed line). Energies only (1 × 3 × 3 grid), no vibrational terms; with two vacancies each configuration is first averaged over its proton states at 300~K. Filled markers in the shaded column are the reference case ($T_\mathrm{f} \to \infty$); the dotted line marks 453~K. Data S9 lists the values, and Fig. 7 of the main text shows $K$.\par}
\end{figure}
\begin{figure}[H]\centering
\includegraphics[width=1.0\textwidth]{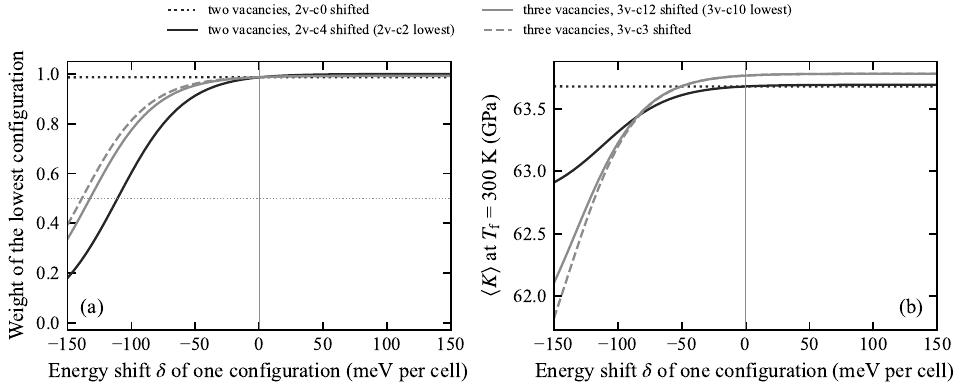}
\par\vspace{0.4em}{\small\raggedright\textbf{Fig. S10.} Tipping-point analysis at $T_\mathrm{f} = 300$~K. The 1 × 3 × 3 energy of one of the next-lowest configurations was shifted by $\delta_E$, and (a) the weight of the lowest configuration and (b) $\langle K\rangle$ were recomputed without vibrational terms. Black lines, two vacancies (2v-c4 or 2v-c0 shifted; 2v-c2 lowest); grey lines, three vacancies (3v-c12 or 3v-c3 shifted; 3v-c10 lowest). The weight of the lowest configuration falls below 0.5 only when the gap (110.9~meV for 2v-c4, 132.6~meV for 3v-c12, 139.0~meV for 3v-c3) is almost closed; shifting 2v-c0 (395.0~meV above 2v-c2) changes nothing on this range. Over the whole range $\langle K\rangle$ stays within 62.91--63.70~GPa (2v-c4 shifted), 62.10--63.79~GPa (3v-c12) and 61.82--63.79~GPa (3v-c3).\par}
\end{figure}
\begin{figure}[H]\centering
\includegraphics[width=0.5\textwidth]{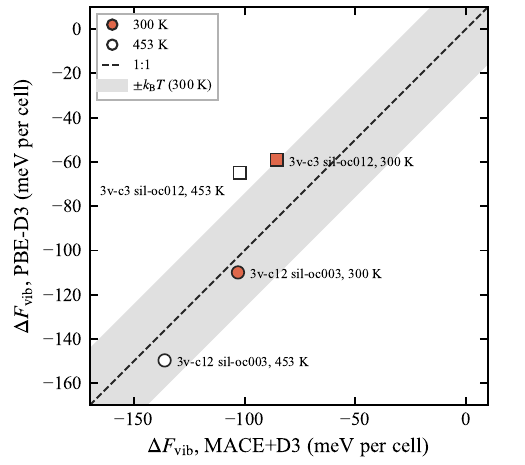}
\par\vspace{0.4em}{\small\raggedright\textbf{Fig. S11.} Harmonic vibrational free energy relative to 3v-c10 sil-oc000, $\Delta F_\mathrm{vib}$, from PBE-D3 Γ-point phonons (finite displacements) against MACE+D3 (Γ-point Hessian), for the three-vacancy configuration ground states 3v-c12 sil-oc003 (circles) and 3v-c3 sil-oc012 (squares) at 300~K (filled) and 453~K (open). The dashed line is 1:1 and the band $\pm k_\mathrm{B}T$ at 300~K. MACE+D3 agrees with DFT to 6.9~meV for 3v-c12 at 300~K and overestimates the vibrational advantage of 3v-c3 by 26.4~meV (37.2~meV at 453~K). Differences use unrounded free energies. Supplementary Note 7 gives the computed two-vacancy pair.\par}
\end{figure}
\section{\texorpdfstring{Data availability}{Data availability}}\label{data-availability}

The structures, the configuration and proton-state indices with their multiplicities, and the DFT and potential outputs are available from the corresponding author upon reasonable request until publication. During peer review, the data underlying every figure and table are provided to the editors and referees as Supplementary Data. On publication, all data will be made public on Zenodo (https://doi.org/10.5281/zenodo.24758319) under CC BY 4.0. The analysis and workflow scripts are provided to the editors and referees as Supplementary Software and will be released under the GNU General Public License v3.0 or later (GPL-3.0-or-later) at https://github.com/stellies/tobermorite9A-configurational-spread, with an archived copy on Zenodo, on publication. Every random choice uses a recorded seed.

\subsection{\texorpdfstring{Supplementary data files}{Supplementary data files}}\label{supplementary-data-files}

The tables below are provided as comma-separated files with the manuscript and in the data repository. Units are given in the column headers or in the descriptions.

\textbf{Data S1.} All converged PBE-D3 structures with two vacancies. Tobermorite 9~Å ([\cl{merlino2000}{30}]; COD 9005447), 2 × 1 × 1 supercell, Ca₂₀Si₂₂O₆₈H₈. (\texttt{Data\_\allowbreak{}S1\_\allowbreak{}All\_\allowbreak{}converged\_\allowbreak{}PBE\_\allowbreak{}D3\_\allowbreak{}structures\_\allowbreak{}with\_\allowbreak{}two\_\allowbreak{}vacancies.csv})

\textbf{Data S2a.} Same-structure potential error for each structure and potential. Each potential was relaxed from the final PBE-D3 geometry. (\texttt{Data\_\allowbreak{}S2a\_\allowbreak{}Same\_\allowbreak{}structure\_\allowbreak{}potential\_\allowbreak{}error\_\allowbreak{}for\_\allowbreak{}each\_\allowbreak{}structure.csv})

\textbf{Data S2b.} Same-structure potential error for each structure and potential. Energy along a linear interpolation of the cell and fractional coordinates from the final DFT structure ($\lambda = 0$) to the structure relaxed by the potential ($\lambda = 1$), relative to $\lambda = 1$ (meV per cell); MACE+D3 for 2v-c2 sil-oc003, and BAM+D3 for 2v-c2 sil-oc003 and 2v-c6. (\texttt{Data\_\allowbreak{}S2b\_\allowbreak{}Same\_\allowbreak{}structure\_\allowbreak{}potential\_\allowbreak{}error\_\allowbreak{}for\_\allowbreak{}each\_\allowbreak{}structure.csv})

\textbf{Data S3a.} Vibrational free energies and equilibrium weights (two vacancies, Γ-point energies). Γ-point energies and harmonic $\Delta F_\mathrm{vib}$ from MACE+D3; the configuration energies and weights of the main text use the 1 × 3 × 3 grid (Data S7). (\texttt{Data\_\allowbreak{}S3a\_\allowbreak{}Vibrational\_\allowbreak{}free\_\allowbreak{}energies\_\allowbreak{}and\_\allowbreak{}equilibrium\_\allowbreak{}weights.csv})

\textbf{Data S3b.} Vibrational free energies and equilibrium weights (two vacancies, Γ-point energies). Weights of the two low configurations, summed over all their converged states (\texttt{Data\_\allowbreak{}S3b\_\allowbreak{}Vibrational\_\allowbreak{}free\_\allowbreak{}energies\_\allowbreak{}and\_\allowbreak{}equilibrium\_\allowbreak{}weights.csv})

\textbf{Data S4a.} Single-point energies with five functionals (Γ point). Two vacancies, 19 structures, relative to 2v-c4 sil-or3\_\allowbreak{}007 with the same functional. (\texttt{Data\_\allowbreak{}S4a\_\allowbreak{}Single\_\allowbreak{}point\_\allowbreak{}energies\_\allowbreak{}with\_\allowbreak{}five\_\allowbreak{}functionals\_\allowbreak{}Gamma\_\allowbreak{}point.csv})

\textbf{Data S4a2.} Summary of Data S4a by functional (Γ point, two vacancies): lowest structure, gap between 2v-c2 and 2v-c4, weights of 2v-c4 and 2v-c2 at 300~K, and Spearman $\rho$ against PBE-D3 ($n = 19$). (\texttt{Data\_\allowbreak{}S4a2\_\allowbreak{}Single\_\allowbreak{}point\_\allowbreak{}energies\_\allowbreak{}with\_\allowbreak{}five\_\allowbreak{}functionals\_\allowbreak{}Gamma\_\allowbreak{}point.csv})

\textbf{Data S4b.} Single-point energies with five functionals (Γ point). Three vacancies, 21 structures, relative to 3v-c10 sil-oc000 with the same functional. (\texttt{Data\_\allowbreak{}S4b\_\allowbreak{}Single\_\allowbreak{}point\_\allowbreak{}energies\_\allowbreak{}with\_\allowbreak{}five\_\allowbreak{}functionals\_\allowbreak{}Gamma\_\allowbreak{}point.csv})

\textbf{Data S4b2.} Summary of Data S4b by functional (Γ point, three vacancies): lowest structure, gap to the next configuration, weights at 300~K, and Spearman $\rho$ against PBE-D3 ($n = 21$). (\texttt{Data\_\allowbreak{}S4b2\_\allowbreak{}Single\_\allowbreak{}point\_\allowbreak{}energies\_\allowbreak{}with\_\allowbreak{}five\_\allowbreak{}functionals\_\allowbreak{}Gamma\_\allowbreak{}point.csv})

\textbf{Data S5a.} Configuration energies and elastic constants with three vacancies (PBE-D3). Configuration ground state of each of the 14 configurations. (\texttt{Data\_\allowbreak{}S5a\_\allowbreak{}Three\_\allowbreak{}vacancies\_\allowbreak{}configuration\_\allowbreak{}energies\_\allowbreak{}and\_\allowbreak{}elastic.csv})

\textbf{Data S5b.} Configuration energies and elastic constants with three vacancies (PBE-D3). Statistics over the configurations (GPa; linear compressibilities $\beta$ in TPa⁻¹, $\beta_i = \sum_j S_{ij}$ with $\symbfsfup{S}$ the inverse of the symmetrised tensor). (\texttt{Data\_\allowbreak{}S5b\_\allowbreak{}Three\_\allowbreak{}vacancies\_\allowbreak{}configuration\_\allowbreak{}energies\_\allowbreak{}and\_\allowbreak{}elastic.csv})

\textbf{Data S5c.} Configuration energies and elastic constants with three vacancies (PBE-D3). Other three-vacancy tensors, namely superseded or flagged tensors, populated alternatives to a configuration ground state, proton states computed before the silanol search and other converged states; $\Delta E$ at the Γ point relative to 3v-c10 sil-oc000 (meV per cell) except where stated in the column. (\texttt{Data\_\allowbreak{}S5c\_\allowbreak{}Three\_\allowbreak{}vacancies\_\allowbreak{}configuration\_\allowbreak{}energies\_\allowbreak{}and\_\allowbreak{}elastic.csv})

\textbf{Data S6a.} Accuracy of the silanol screen, predicted gain against PBE-D3 gain. Two vacancies. (\texttt{Data\_\allowbreak{}S6a\_\allowbreak{}Accuracy\_\allowbreak{}of\_\allowbreak{}the\_\allowbreak{}silanol\_\allowbreak{}screen\_\allowbreak{}predicted\_\allowbreak{}gain\_\allowbreak{}against\_\allowbreak{}PBE\_\allowbreak{}D3.csv})

\textbf{Data S6b.} Accuracy of the silanol screen, predicted gain against PBE-D3 gain. Three vacancies. (\texttt{Data\_\allowbreak{}S6b\_\allowbreak{}Accuracy\_\allowbreak{}of\_\allowbreak{}the\_\allowbreak{}silanol\_\allowbreak{}screen\_\allowbreak{}predicted\_\allowbreak{}gain\_\allowbreak{}against\_\allowbreak{}PBE\_\allowbreak{}D3.csv})

\textbf{Data S7a.} Configuration energies with a 1 × 3 × 3 k-point grid. Single points (PBE-D3, 60/480~Ry) on the Γ-relaxed geometries of the configuration ground states, relative to the lowest structure of the same vacancy content (meV per cell); $k_\mathrm{B}T = 25.85$~meV at 300~K. (\texttt{Data\_\allowbreak{}S7a\_\allowbreak{}Configuration\_\allowbreak{}energies\_\allowbreak{}with\_\allowbreak{}a\_\allowbreak{}1\_\allowbreak{}3\_\allowbreak{}3\_\allowbreak{}k\_\allowbreak{}point\_\allowbreak{}grid.csv})

\textbf{Data S7b.} Configuration energies with a 1 × 3 × 3 k-point grid. Grid convergence (meV per cell, relative to 2v-c2 sil-oc003 or 3v-c10 sil-oc000). (\texttt{Data\_\allowbreak{}S7b\_\allowbreak{}Configuration\_\allowbreak{}energies\_\allowbreak{}with\_\allowbreak{}a\_\allowbreak{}1\_\allowbreak{}3\_\allowbreak{}3\_\allowbreak{}k\_\allowbreak{}point\_\allowbreak{}grid.csv})

\textbf{Data S7c.} Configuration energies with a 1 × 3 × 3 k-point grid. Five functionals at the 1 × 3 × 3 grid (PBE-D3 geometries). (\texttt{Data\_\allowbreak{}S7c\_\allowbreak{}Configuration\_\allowbreak{}energies\_\allowbreak{}with\_\allowbreak{}a\_\allowbreak{}1\_\allowbreak{}3\_\allowbreak{}3\_\allowbreak{}k\_\allowbreak{}point\_\allowbreak{}grid.csv})

\textbf{Data S8a.} Same-structure potential error with three vacancies. Fourteen configuration ground states; each potential relaxed from the DFT final structure; validity as for two vacancies plus an unchanged Si--O bond list (kept in 56 of 56 relaxations); $n$ and exclusions as in Section 4.5 of the main text. (\texttt{Data\_\allowbreak{}S8a\_\allowbreak{}Same\_\allowbreak{}structure\_\allowbreak{}potential\_\allowbreak{}error\_\allowbreak{}with\_\allowbreak{}three\_\allowbreak{}vacancies.csv})

\textbf{Data S8b.} Same-structure potential error with three vacancies. Own-weight comparison (Table 2). (\texttt{Data\_\allowbreak{}S8b\_\allowbreak{}Same\_\allowbreak{}structure\_\allowbreak{}potential\_\allowbreak{}error\_\allowbreak{}with\_\allowbreak{}three\_\allowbreak{}vacancies.csv})

\textbf{Data S8c.} Same-structure potential error with three vacancies. Errors in $K$, $G$ and $E$ (GPa) of each potential on each configuration ground state, with the three validity checks and whether the structure enters the error statistics (Accepted). (\texttt{Data\_\allowbreak{}S8c\_\allowbreak{}Same\_\allowbreak{}structure\_\allowbreak{}potential\_\allowbreak{}error\_\allowbreak{}with\_\allowbreak{}three\_\allowbreak{}vacancies.csv})

\textbf{Data S8d.} Bootstrap intervals of the spread-to-error ratio (two and three vacancies). 95~\% intervals of the ratio of the spread of $K$ to the bias-removed RMS error, with the spread taken over all configurations or over the accepted structures of each potential (10\,000 resamples of the configurations with replacement, seed 20261123). (\texttt{Data\_\allowbreak{}S8d\_\allowbreak{}Same\_\allowbreak{}structure\_\allowbreak{}potential\_\allowbreak{}error\_\allowbreak{}with\_\allowbreak{}three\_\allowbreak{}vacancies.csv})

\textbf{Data S9.} Freezing-temperature curve (PBE-D3). Mean ± spread (GPa) of the configuration values as a function of the freezing temperature $T_\mathrm{f}$ of the vacancy distribution; $w$ = weight of the lowest configuration (2v-c2 with two vacancies, 3v-c10 with three); $n_\mathrm{eff} = 1/\sum_c w_c^2$. (\texttt{Data\_\allowbreak{}S9\_\allowbreak{}Freezing\_\allowbreak{}temperature\_\allowbreak{}curve\_\allowbreak{}PBE\_\allowbreak{}D3.csv})

\textbf{Data S10.} Common-geometry decomposition of the same-structure error. For each potential and structure, the total error in $K$, $G$ and $E$ (GPa), its stress-response, internal-relaxation and cell parts, and the clamped-ion error; a flag column marks the structures in the two-vacancy error statistics. (\texttt{Data\_\allowbreak{}S10\_\allowbreak{}Common\_\allowbreak{}geometry\_\allowbreak{}decomposition\_\allowbreak{}of\_\allowbreak{}the\_\allowbreak{}same\_\allowbreak{}structure\_\allowbreak{}error.csv})

\textbf{Data S11.} Cell-size check with the potentials. Hill moduli (GPa) of every 2 × 1 × 1 (two vacancies, 118 atoms) and 2 × 2 × 1 (four vacancies, 236 atoms) structure with each potential, seed-0 hydrogen placement, with the multiplicity, the validity of the tensor and membership of the 30-configuration subset (Table S4). (\texttt{Data\_\allowbreak{}S11\_\allowbreak{}Cell\_\allowbreak{}size\_\allowbreak{}check\_\allowbreak{}with\_\allowbreak{}the\_\allowbreak{}potentials.csv})

\end{document}